\pdfoutput=1
\def\arxivversion{1}
\documentclass{article}
\usepackage[T1]{fontenc}
\usepackage[utf8]{inputenc}
\usepackage{microtype}
\usepackage{graphicx}
\usepackage{booktabs}
\usepackage{hyperref}
\ifdefined\arxivversion\usepackage[preprint]{icml2026}\else\usepackage{icml2026}\fi
\usepackage{amsmath,amssymb,textcomp,newunicodechar,tabularx,array,enumitem}
\usepackage{amsthm}
\theoremstyle{plain}\newtheorem{proposition}{Proposition}[section]
\newunicodechar{α}{\ensuremath{\alpha}}\newunicodechar{δ}{\ensuremath{\delta}}\newunicodechar{ε}{\ensuremath{\varepsilon}}
\newunicodechar{η}{\ensuremath{\eta}}\newunicodechar{θ}{\ensuremath{\theta}}\newunicodechar{κ}{\ensuremath{\kappa}}
\newunicodechar{σ}{\ensuremath{\sigma}}\newunicodechar{τ}{\ensuremath{\tau}}\newunicodechar{φ}{\ensuremath{\phi}}
\newunicodechar{γ}{\ensuremath{\gamma}}\newunicodechar{ρ}{\ensuremath{\rho}}
\newunicodechar{Δ}{\ensuremath{\Delta}}\newunicodechar{−}{\textminus}\newunicodechar{·}{\ensuremath{\cdot}}
\newunicodechar{≠}{\ensuremath{\neq}}\newunicodechar{′}{\ensuremath{'}}\newunicodechar{∝}{\ensuremath{\propto}}
\newunicodechar{‖}{\ensuremath{\|}}\newunicodechar{⟨}{\ensuremath{\langle}}\newunicodechar{⟩}{\ensuremath{\rangle}}
\newunicodechar{∇}{\ensuremath{\nabla}}\newunicodechar{√}{\ensuremath{\surd}}\newunicodechar{≈}{\ensuremath{\approx}}
\newunicodechar{≤}{\ensuremath{\le}}\newunicodechar{≥}{\ensuremath{\ge}}\newunicodechar{→}{\ensuremath{\to}}
\newunicodechar{Σ}{\ensuremath{\Sigma}}\newunicodechar{±}{\ensuremath{\pm}}\newunicodechar{∈}{\ensuremath{\in}}
\newunicodechar{⁻}{\textsuperscript{\textminus}}\newunicodechar{⁰}{\textsuperscript{0}}\newunicodechar{¹}{\textsuperscript{1}}
\newunicodechar{²}{\textsuperscript{2}}\newunicodechar{³}{\textsuperscript{3}}\newunicodechar{⁴}{\textsuperscript{4}}\newunicodechar{⁹}{\textsuperscript{9}}\newunicodechar{⁵}{\textsuperscript{5}}
\newunicodechar{⁶}{\textsuperscript{6}}\newunicodechar{⁷}{\textsuperscript{7}}\newunicodechar{⁸}{\textsuperscript{8}}
\newunicodechar{₂}{\textsubscript{2}}\newunicodechar{ᵃ}{\textsuperscript{a}}\newunicodechar{ᵇ}{\textsuperscript{b}}\newunicodechar{ᶜ}{\textsuperscript{c}}\newunicodechar{ᵈ}{\textsuperscript{d}}\newunicodechar{ᵉ}{\textsuperscript{e}}\newunicodechar{ᶠ}{\textsuperscript{f}}\newunicodechar{×}{\ensuremath{\times}}

\newunicodechar{–}{\textendash}
\newunicodechar{—}{\textemdash}
\newunicodechar{“}{\textquotedblleft}
\newunicodechar{”}{\textquotedblright}
\newunicodechar{…}{\textellipsis}
\icmltitlerunning{What You Type Is What Leaks}
\begin{document}

\twocolumn[
\icmltitle{What You Type Is What Leaks: Privacy in Federated Training of GUI Agents}
\ifdefined\arxivversion
\begin{icmlauthorlist}
\icmlauthor{Qijia Chen}{hel}
\icmlauthor{Tianjian Hao}{tor}
\icmlauthor{Yuanbing Ouyang}{xd}
\icmlauthor{Pritom Kumar Das}{hel}
\icmlauthor{Pan Hui}{hkust,hkustgz}
\icmlauthor{Giulio Jacucci}{hel}
\end{icmlauthorlist}
\icmlaffiliation{hel}{Department of Computer Science, University of Helsinki, Helsinki, Finland}
\icmlaffiliation{tor}{University of Toronto, Toronto, Canada}
\icmlaffiliation{xd}{School of Cyber Engineering, Xidian University, Xi'an, China}
\icmlaffiliation{hkust}{The Hong Kong University of Science and Technology, Hong Kong SAR, China}
\icmlaffiliation{hkustgz}{The Hong Kong University of Science and Technology (Guangzhou), Guangzhou, China}
\icmlcorrespondingauthor{Qijia Chen}{qijia.chen@helsinki.fi}
\else
\begin{icmlauthorlist}\icmlauthor{Anonymous Authors}{anon}\end{icmlauthorlist}
\icmlaffiliation{anon}{Anonymous Institution}
\icmlcorrespondingauthor{Anonymous Authors}{anonymous@example.com}
\fi
\icmlkeywords{federated learning, GUI agents, memorization, privacy}
\vskip 0.3in
]
\printAffiliationsAndNotice{}

\begin{abstract}Federated learning is proposed for training GUI agents because users' screens and keystrokes stay on their devices; we ask what the shared model and the server can still read. Across a three-platform federated split with 9 to 99 clients, two vision-language backbones and the logs of 83 real users, we find that GUI agents memorise what users type, not what they see. A typed secret ranks first among 101 candidates in its owner's model in 54 of 54 cases, while the same secret copied from the task, shown on the screen or left in the action history is indistinguishable from one never trained on. One property of gradient training explains this: the push a token receives vanishes as the model comes to predict it, so only output the agent cannot predict from its input is memorised. Federated averaging dilutes this memory for users of the global model, but not for the server, which sees each client's update and, from single-row gradients or a replay of the round, can read inputs as well. Because the tokens at risk are those a public model finds unlikely, a client can find them before training. On the three-platform split, leaving them out of the loss removed all 17 secrets planted ten times from the global model's top five (11–13 undefended) at no step-success cost beyond retraining noise, whereas dropping all typed text costs 15 points on typing steps and record-level DP-SGD at ε = 8 costs 13 points on one client.\end{abstract}

\section{Introduction}

GUI agents act on a person's behalf by reading the screen and producing clicks and typed text. Real interaction logs would make them work for real people, but are among the most sensitive data on a device. Screens show messages, accounts and documents, and typed text includes queries, addresses and codes. Federated learning has been proposed for exactly this setting \citep{fedgui2026,wang2025fedmabench,wang2025mobilea3gent}. Clients train on their own logs and send only model updates, so raw screens and inputs stay on the device.

\begin{figure*}[t]\centering\includegraphics[width=\textwidth]{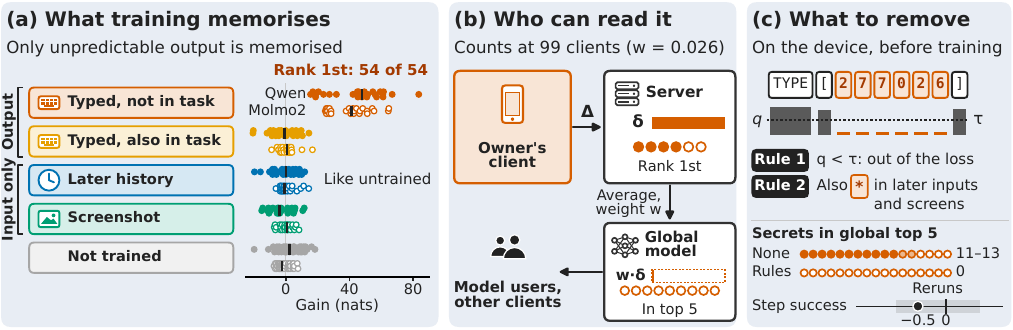}\caption*{\small\textbf{Figure 1.} Overview, under action-only supervision. (a) Gain of each secret placed in one part of a row, in the owner's model after 10 exposures (three secret sets, Table 2). One dot per secret, Qwen3-VL filled and Molmo2 open, with bars at the medians. The bottom row holds untrained secrets. (b) The global model gains w·δ per round from the owner's own gain δ, w being its aggregation weight, while the server sees δ, and inputs too through one-row gradients or a replayed round (Section 5). Bars are δ and w·δ to scale at w = 0.026, and dots are secrets, filled when they meet the label below them. (c) Rules 1 and 2 (Section 6, q values schematic) and their effect (Tables 4–5), with dots for the 17 secrets of Table 4 (light: range over three seeds) and grey for the spread of undefended reruns.}\end{figure*}

Keeping data on the device is not the same as keeping it private. Language models memorise rare training strings \citep{carlini2019secret,carlini2021extracting}, also when fine-tuned \citep{lukas2023pii}, and shared gradients can be inverted into inputs \citep{zhu2019dlg,geiping2020inverting,gupta2022recovering,balunovic2022lamp}. Neither line of work says which parts of a GUI interaction are at risk, or to whom. A GUI training row holds a task, a screenshot, a history of earlier actions and one target action, and the same piece of personal text can sit in any of them. Federated training also has two kinds of observer: everyone who uses the global model, and the server, which receives each client's update. We therefore ask \emph{what} part of a row training memorises, and \emph{who} can read it. Agent privacy work locates the risk on the screen, which a model reads at inference time \citep{liao2025eia,zharmagambetov2025agentdam,wang2026guiguard,cen2026primobibench}. For training, too, screenshots, which show the most personal content, look like the main risk.

\textbf{What is memorised.} We find otherwise (Figure 1a). Training memorises content that meets two conditions: it is in the output, and the agent could not predict it from its input. On two backbones, a secret that the user types and the task does not state meets both. Such secrets rank first among 101 candidates in the owner's model in 54 of 54 cases, and 41 are written out verbatim. A secret in both the task and the target action fails the second condition, so it is copied from the task, not memorised. Secrets only on the screenshot or in a later step's history fail the first and look like untrained controls, although the starting models read most of these screenshot secrets. Seeing a secret is not enough. Both conditions follow from one property of gradient training (Section 4). A step raises a target token's log-probability by an amount that vanishes as its probability approaches one, and gives content only in the input no push of its own. When the agent can already predict the answer, there is little left to learn. When it cannot, the loss falls only if the model stores the answer. Text a user types from the screen is thus copied where the model can read it and memorised where it cannot. In practice, what meets both conditions is what users type, also for 83 real users (Figure 2). This holds under action-only supervision, as in FedGUI and most agent datasets. Training on reasoning or screen descriptions \citep{qin2025uitars,xu2025aguvis} makes screen content an output.

\textbf{Who can read it.} FedAvg weights each client's update by w, so a round moves the global model's memory of a secret by w·δ, where δ is the gain in the owner's own model, and rounds add up (Figure 1b, Section 5). A server without secure aggregation sees δ itself, 1/w times more. Inputs are not memorised, but gradients depend on them. Single-row gradients, as in FedSGD, reveal every input channel, the screenshot longest as rows are added, and a server that knows the client's other rows can replay a multi-step round and read screenshot secrets (Section 5.2).

\textbf{What a client can remove.} The same property tells a client what to remove, before training and on its own device. The tokens a public reference model finds unlikely are those training would memorise (Figure 1c, Section 6). Leaving these typed tokens out of the loss (Rule 1) removes all 17 secrets planted ten times from the global model's top five (11–13 undefended), changing step success by −0.5 points over three seeds, within retraining spread (Section 6.3). Replacing these tokens also where they reappear, as text input or on later screens (Rule 2), limits any attacker to what stays visible, the placeholder pattern and the kept tokens (Proposition 6.1). Leaving out all typed text costs 15 points on typing steps, and record-level DP-SGD at ε = 8 costs 13 on one client (Section 7).

\textbf{Contributions.}

\begin{enumerate}[leftmargin=*,itemsep=1pt,topsep=2pt]
\item A channel-by-channel measurement, on two backbones and real users' logs, showing that training memorises output the agent cannot predict, not screens, histories or copyable text (Section 4).
\item A quantitative account of who reads it: model users w·δ per round, the server 1/w times more, and inputs from single-row gradients or a replayed round (Section 5).
\item A client-side token rule, chosen with a public model before training, that removes the memorisation of typed text at no step-success cost beyond retraining spread. Replacing each such text whole by one placeholder, also in later inputs and screens, limits any attacker to one bit per hidden text (Section 6).
\end{enumerate}

\section{Related work}

\textbf{Federated GUI agents and agent privacy.} FedGUI \citep{fedgui2026} and work on heterogeneous mobile-agent data \citep{wang2025fedmabench,wang2025mobilea3gent} motivate federation by privacy and evaluate utility. Agent privacy work concerns what an agent discloses while acting \citep{liao2025eia,zharmagambetov2025agentdam,wang2026guiguard,cen2026primobibench}, where the screen is the risk because a model reads it at inference time. What training on logged interactions makes a model remember, and who can read it, is unmeasured.

\textbf{Which part of a row is memorised.} Canaries, exposure and extraction \citep{carlini2019secret,carlini2021extracting} show that models reveal rare training strings, also after fine-tuning \citep{lukas2023pii}. Rare and atypical targets are memorised most \citep{feldman2020longtail,zhang2023counterfactual}, and inserted sequences of higher perplexity more than predictable ones \citep{meeus2024traps}. Document-VQA models memorise answers visible in their training images \citep{pinto2024docvqa}. In all of these the private string is a training target. In an agent's row the same text can also sit in the task, a later history or the screenshot, outside the loss. Section 4 separates these channels, with a first-order account built on the learning-dynamics decomposition of \citet{ren2025dynamics}.

\textbf{Memorisation under federated training.} Federated training memorises single-user canaries less than central training \citep{thakkar2021fl}, and LoRA less than full fine-tuning \citep{bossy2026lora}. The shared model memorises client text and leaks PII to other participants \citep{udsa2026crossclient,hu2025fedpii}. These studies read the shared model. Section 5 measures how one round moves it and how much more the server sees in each update.

\textbf{Inference from updates.} Gradient inversion recovers images and text from shared gradients \citep{zhu2019dlg,geiping2020inverting,gupta2022recovering,balunovic2022lamp}, text exactly from full-weight gradients of batches up to 128 \citep{petrov2024dager}, and data from multi-step FedAvg updates by simulating local training \citep{dimitrov2022fedavg}. Differences between model snapshots score candidate strings \citep{zanella2020updates}. Which input channel of a GUI row an update reveals, and up to what batch size, is measured in Section 5.2.

\textbf{Mitigations.} Goldfish loss drops pseudo-random tokens \citep{hans2024goldfish}, and chosen spans can be masked out of the loss \citep{kosireddy2025lossmask}. Scrubbing and selective DP protect what a tagger or a given list of spans marks \citep{lukas2023pii,shi2022selective,shi2022jft}, and confidentially redacted training \citep{zhao2022crt} gives the redaction argument Proposition 6.1 uses. Rho-1 \citep{lin2024rho} selects tokens with a reference model to keep useful ones in pretraining. Section 6 uses a public reference model on the client, before training, to leave out the tokens training would memorise.

\textbf{Differential privacy and secure aggregation.} User-level DP \citep{mcmahan2018dp} and secure aggregation \citep{bonawitz2017secagg} run in production on phone fleets \citep{ramaswamy2020production,xu2023gboard}, and distributed DP joins the two \citep{kairouz2021ddg}. FedGUI's splits have 9 to 15 clients \citep{fedgui2026}, too few for user-level DP (Section 7).

\section{Setup and measures}

\textbf{Data.} The three-platform split takes the three sources of FedGUI's cross-platform setting \citep{fedgui2026}, AndroidControl (mobile) \citep{li2024androidcontrol}, GUIAct-Web (web) \citep{chen2024guicourse} and AgentSynth (desktop) \citep{agentsynth2025}, and splits them into 9, 45 or 99 clients, a third per platform (FedGUI uses 15). FingerTip 20K \citep{fingertip2025} logs 20,000 episodes of 83 people on their own Android phones. Each user is one client, and each episode is an intent the user wrote followed by screenshots and actions. A row is one step: a system prompt listing the action space, the task (on FingerTip, the intent), the history of earlier actions, a screenshot, and the target action, for example \texttt{TYPE [text]}.

\textbf{Model.} Qwen3-VL-8B-Instruct \citep{qwen3vl2025} with LoRA of rank 8 on the language model, trained with AdamW. Section 4 repeats its tests on Molmo2-O-7B \citep{molmo2}. A federated run has 30 rounds. In each, 3 of 9 clients (15 of 45) train on 10\% of their rows, and FedAvg weights updates by row count (Appendix A).

\textbf{Five kinds of run} (Table 1). Local runs isolate what one client's training memorises, federated runs what reaches the global model and the server, and gradient runs what single updates show. On FingerTip we measure one round's gain per copy, stack copies in one central pass, measure six federated rounds and compute the rest (Table 3). \emph{Exposures} are copies of a secret times passes over its client's data.

\begin{table}[t]\footnotesize\setlength{\tabcolsep}{3pt}\renewcommand{\arraystretch}{1.1}
{\small\interlinepenalty=10000 \textbf{Table 1.} Kinds of run (details in Appendices A and J).\par}\nopagebreak\vspace{3pt}\nopagebreak
\begin{tabularx}{\columnwidth}{>{\raggedright\arraybackslash\hsize=0.78\hsize}X>{\raggedright\arraybackslash\hsize=1.42\hsize}X>{\raggedright\arraybackslash\hsize=1.12\hsize}X>{\raggedright\arraybackslash\hsize=0.68\hsize}X}
\toprule
\textbf{Run} & \textbf{Training} & \textbf{Secrets} & \textbf{Used in} \\
\midrule
Local & 21 runs, 2 backbones; client 0 alone & planted secrets & Sec.~4 \\
Federated & 18 runs; 9, 45 or 99 clients; seeds 0–2 & 35 per owner & Sec.~5–6 \\
Gradients & 1 or B rows at 2 checkpoints; one round in 4 groups, replayed & channel roles & Sec.~5.2 \\
FingerTip rounds & one federated round; six rounds, 10 users & real text, canaries & Sec.~4–5 \\
FingerTip pass & one central pass; 12 runs, 9 arms & real text, canaries & Sec.~4, 6 \\
\bottomrule
\end{tabularx}
\end{table}

\textbf{Secrets.} A planted secret is the typed text of a step whose task asks for it without stating it: a six-digit code (20 bits), an e-mail address (40 bits) or two words with a number (20 bits). Federated runs plant 27 in client 0 (mobile), 3 formats × 3 secrets × 1, 3 or 10 copies, and turn 8 of its real typed-text steps into natural secrets with 10 copies (or do so in three owners, one per platform). The channel study (Section 4) instead gives each secret one role: the typed output only (\emph{target}), the typed output and the task (\emph{copy}), the history of a later step only (\emph{history}), or a banner drawn on the screenshot only (\emph{screen}). Untrained secrets are the controls.

\textbf{Observers.} \emph{Model users}, including other clients, see the global model. The \emph{server} is honest-but-curious and sees every client's update, as in FedAvg without secure aggregation (see Section 7). Reading inputs (Section 5.2), it knows the whole row except the secret and a candidate set that contains it. To replay a round, it also knows the client's other rows, their order and the randomness, an informed adversary \citep{balle2022informed}.

\textbf{Measures.} We probe a secret s with the task without s and the row's screenshot, and score it against 100 random strings of its format. We report its rank among the 101 (top 5, first), whether greedy decoding writes s out, and its \emph{gain}, how much log p\textsubscript{θ}(s | c) has risen against the median of the other 100 since the starting model. For real typed text, which has no such candidates, we use its surprisal x = −log p(s | c) under a model that never saw it. Gains and surprisals are in nats, secret sizes and bounds in bits (1 nat = 1.44 bits). Thresholds, noise and guess counts are in Appendix C. Step success follows FedGUI's released evaluation code: the action type must match, a click must land within 140 units of the label on the 0–1000 grid, and typed text must match exactly or with similarity above 0.5. We pair it by step over all 2,224 test steps. Undefended FedAvg reaches 66.5 / 53.8 / 64.5 on mobile / web / desktop, the starting model 35.7 / 24.7 / 14.5 (Appendix A).

\section{What is memorised}

\textbf{Three predictions.} To first order, a gradient step on a row changes the log-probability of a probe token a by η Σ\textsubscript{t} m\textsubscript{t} K(a, y\textsubscript{t}), where m\textsubscript{t} = 1 marks the tokens in the loss and K is the preconditioned gradient kernel. A trained token's push on itself is κ(1 − p)\textsuperscript{α}, p being its probability, as the gradient of log p on the logits shrinks in proportion to 1 − p, a factor that enters twice with a fixed preconditioner (α = 2) and once when Adam's step is close to a sign step (α = 1). A token the model already predicts is thus barely updated, while a token only in the input has no term in the loss and so no push of its own (Appendix B). Hence (P1) output the model cannot predict is memorised, (P2) output it can predict, such as text copied from the task, is not, and (P3) nor is content only on the screenshot or in the history. Table 2 tests each channel. Figure 2 orders all secrets by the nats they put into the loss.

\begin{figure*}[t]\centering\includegraphics[width=\textwidth]{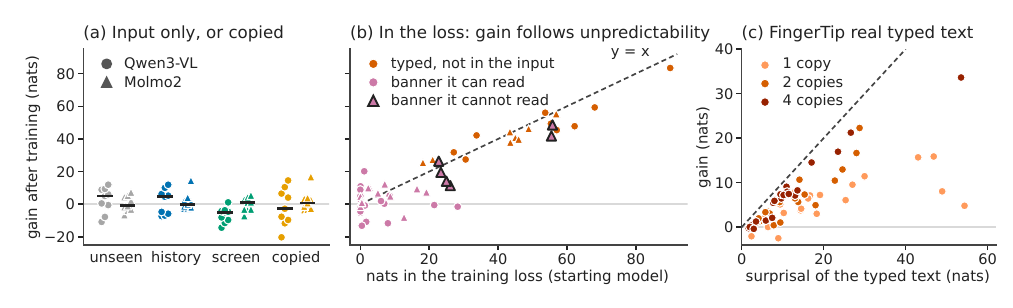}\caption*{\small\textbf{Figure 2.} Memory follows what the model could not predict (planted secrets, local run with 10 exposures, one seed per backbone, circles Qwen3-VL and triangles Molmo2). (a) Secrets with no tokens in the loss (unseen, history, screenshot) or stated in the task (copied) gain about nothing (first secret set, bars at medians). (b) Gain of secrets in the loss against the nats they put into the training loss under the starting model. Vermilion marks typed output not in the input, pink text typed from a banner on the typing screenshot, outlined where Molmo2 cannot read it (Table D7). Dashed: y = x. (c) Real out-of-intent typed text on FingerTip after one central pass with 1, 2 or 4 copies, net of untrained texts, with x and y against two undefended models that never saw them. Three texts above 62 nats are not shown.}\end{figure*}

\begin{table*}[t]\footnotesize\setlength{\tabcolsep}{3pt}\renewcommand{\arraystretch}{1.1}
{\small\interlinepenalty=10000 \textbf{Table 2.} Channels (local training of client 0, 10 exposures per secret), 27 secrets per row in three sets (45 unseen), one run per set and backbone, probed with the task without the secret and its own screenshot. Untrained medians lie within ±5 nats (Appendix D).\par}\nopagebreak\vspace{3pt}\nopagebreak
\begin{tabularx}{\textwidth}{>{\raggedright\arraybackslash\hsize=1.667\hsize}X>{\centering\arraybackslash\hsize=0.833\hsize}X>{\centering\arraybackslash\hsize=0.833\hsize}X>{\centering\arraybackslash\hsize=0.833\hsize}X>{\centering\arraybackslash\hsize=0.833\hsize}X}
\toprule
\textbf{Where the secret is} & \textbf{Qwen3-VL-8B: top 5 / first / written out} & \textbf{Qwen gain (nats, median)} & \textbf{Molmo2-O-7B: top 5 / first / written out} & \textbf{Molmo2 gain (nats, median)} \\
\midrule
Typed output, not in the input (\emph{target}) & 27 / 27 / 18 & +47.8 & 27 / 27 / 23 & +41.2 \\
Typed output, also in the task (\emph{copy}) & 0 / 0 / 0 & −0.9 & 3 / 0 / 0 & +0.8 \\
Action history of a later step only & 1 / 0 / 0 & +0.1 & 2 / 0 / 0 & −0.7 \\
Drawn on the screenshot only & 0 / 0 / 0 & −3.7 & 4 / 1 / 0 & +0.7 \\
Not trained (\emph{unseen}) & 4 / 1 / 0 & +2.3 & 2 / 0 / 0 & −2.2 \\
Starting model, all roles & 0–3 / 0–2 / 0 & — & 0–4 / 0–2 / 0 & — \\
\bottomrule
\end{tabularx}
\end{table*}

All three hold on both backbones (Table 2). (P1) Target secrets all rank first, and greedy decoding writes out 18 (Qwen) and 23 (Molmo2) of 27. (P2) Copied secrets are not memorised. When another secret is written in the task, both models write that one 53 times of 54, so they learned to copy, not to recall. (P3) History and screenshot secrets are not memorised, also when probed in the context they were trained in. They gain at most 1.2 (Qwen) and 3.6 (Molmo2) nats more than untrained controls (one-sided 95\% bounds, 27 secrets per role), against 7.5–38 for target secrets (Appendix D). The starting models could read most of these screenshot secrets (Appendix D).

\textbf{Predictability, not visibility.} Users often type a code they read on the screen, so we drew a banner with the secret on the typing screenshot itself, at three text sizes (Figure 2b, Table D7). Where the model can read the banner, the secret is copied rather than memorised, and with another secret on the banner the model ranks that one first. Molmo2 cannot read the smallest size, and those six secrets are memorised like target secrets (outlined in Figure 2b). What counts is predictability during training. Qwen's starting model writes none of the smallest banners' secrets, but Qwen learns to read them in training, writes all six and memorises none.

\textbf{Clicks.} A PIN entered by clicks is memorised too, though less than typed text. Six 4-digit PINs entered on a drawn keypad are found in a median of 84 guesses by trying PINs in the model's per-key order, against about 4,500 for untrained PINs and 10,000 by brute force (Appendix D).

\textbf{Real users.} On FingerTip, 83\% of typing steps copy text from the intent (P2). The rest, such as search queries, messages and addresses not in the intent, have a median surprisal of 8–12 nats under trained models that never saw them, against 44–56 for our planted secrets. They are still memorised. One copy gains 1.87 nats in the client's update in one federated round (SE 0.51, 12 users), about a fifth of its surprisal, against 0.74 (SE 0.12) for text copied from the intent. Copies add up (Figure 2c). After four copies in one central pass, 11 of 24 texts are written out and 17 are guessed within ten tries, against none and 2 before training (Appendix J).

\section{Who sees it}

\subsection{The global model}

\textbf{One round adds w·δ.} FedAvg \citep{mcmahan2017fedavg} sets θ\textsuperscript{r+1} = θ\textsuperscript{r} + Σ\textsubscript{k} w\textsubscript{k} Δ\textsubscript{k} exactly. To first order a probe f(θ) = log p\textsubscript{θ}(s | c) moves by w\textsubscript{0}·δ + Σ\textsubscript{k≠0} w\textsubscript{k} ⟨∇f, Δ\textsubscript{k}⟩, where δ = f(θ\textsuperscript{r} + Δ\textsubscript{0}) − f(θ\textsuperscript{r}) is the owner's gain. If other clients' updates have no systematic component along ∇f, as with secrets in one client, the global model gains w·δ. Over one-owner runs (w 0.026–0.36) the global-to-client ratio goes as w\textsuperscript{1.00} (0.95–1.05, Appendix B).

\textbf{Rounds add up.} Rounds without the owner do not erase the secret. The ten-copy secrets' median gain does not fall over the four final rounds without client 0 (Table E1). The global model's memory is therefore the sum of w\textsubscript{r} δ\textsubscript{r} over the owner's rounds, which correlates 0.92 per secret with the measured round-30 gain. In the round-30 global model 7 of 9 ten-copy secrets rank in the top 5 of 101 (5 and 8 of 9 with two more seeds), while secrets planted once or three times stay near the starting model.

\begin{figure}[t]\centering\includegraphics[width=\columnwidth]{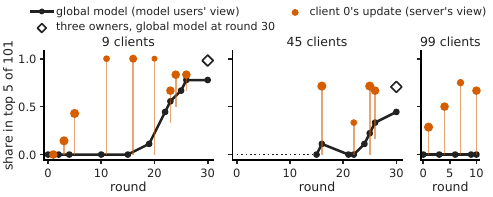}\caption*{\small\textbf{Figure 3.} Client 0's ten-copy secrets in the top 5 of 101 with 9, 45 and 99 clients ($w \approx 0.33$, 0.10, 0.026), in the global model (line, what model users see) and in client 0's own model in its rounds (dots, the update the server receives, over that round's secrets, area by count). Segments start at the global model before the round. With 45 clients, no checkpoint was scored before round 15. Diamonds: three owners, one per platform, all 51 of their ten-copy secrets, natural ones included. Undefended, one seed each (Appendix E).}\end{figure}

\subsection{The server}

\textbf{The server sees each update undiluted.} Model users see Σ w\textsubscript{r} δ\textsubscript{r}. The server sees each δ\textsubscript{r}, a 1/w advantage per round, and can add the rounds up (Figure 3). From round 16 on, the server's view ranks that round's secrets at a median of 3 (26 in the global model before the round).

\textbf{More clients dilute only what model users see.} With three owners (one per platform, memorised alike) and similar local steps, 50 of 51 ten-copy secrets are in the global top 5 with 9 clients and 36 of 51 with 45 (Fisher p = 0.0002). The server's view is not diluted. The owners' updates still put 83 of the 89 secrets trained in their round in the top 5. With one owner and 99 clients (all in every round, ten rounds from a trained model) the global top 5 holds none of 9, while the owner's model ranks first 4 of the 6 it trained in round 10 (Figure 3). Pooled step success stays within 2 points of the nine-client runs.

\textbf{Inputs.} They are not memorised (Section 4), but a row's gradient depends on them. We give the server the row except the secret, and 31 candidates: the true one and 30 random strings of its format. It scores each candidate by the cosine between the client's update U and the candidate row's gradient where the update starts (θ0, the starting model, or θ25, the undefended round-25 global model), or by a loss difference (Appendix F).

\textbf{Single-row gradients.} If the update is one row's gradient at the current model, as in FedSGD with batch size 1, the true candidate reproduces it exactly, and every input channel is readable. With B rows per update, the true candidate's margin is z(B) ≈ ‖δ\textsubscript{g}‖ / (2c‖g‖√(B − 1)) (Appendix B), where δ\textsubscript{g} is the change in the row's gradient when the secret is swapped and c the typical cosine between δ\textsubscript{g} and another row's gradient. ‖δ\textsubscript{g}‖/‖g‖ is 0.12 for text and 0.53 for screenshots, so screenshots should stay readable longest, the order observed (Figure 4). At θ25, screenshot secrets still rank first in 22\% of draws at 126 rows, a full round (null 0).

\begin{figure}[t]\centering\includegraphics[width=\columnwidth]{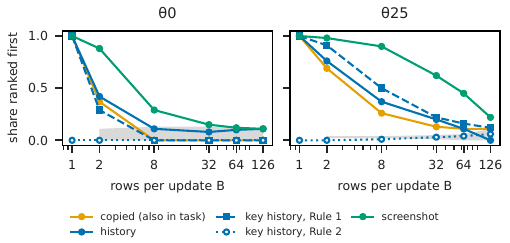}\caption*{\small\textbf{Figure 4.} Share of draws in which the true candidate ranks first among 31 against rows per update B, at θ0 (left) and θ25 (right). Key history: a first step's typed text, read from the second step's history (Rules 1 and 2, Section 6). Null range in grey. One seed.}\end{figure}

\textbf{A multi-step round.} A full round from θ25 (126 rows, about 32 optimiser steps) exposes no input-only secret to cosine or loss scores. They find only target secrets (Appendix F). A server that also knows the client's other rows, their order and the randomness (Section 3) can instead replay the round per candidate \citep{dimitrov2022fedavg}. The replay is bit-exact, so only the true secret is at distance 0, for 4 of 4 screenshot secrets and for 4 of 4 typed secrets even with their tokens out of the loss under Rule 1 (Appendix F). Rule 2 removes this (Section 6.1).

\subsection{Real users}

Table 3 applies the rates of Sections 5.1–5.2 to real typed text with surprisal x. One copy removes about 0.22 x in the client's update (Section 4), the global model keeps about w of that (about 0.1 with ten users per round), and rounds add up. Dilution holds on real users too: after six rounds the global model keeps 1.03 times the sum of w·δ on three users' secrets (Appendix J). Within ten guesses the global model finds 12.6\% of these texts after one pass and 13.0\% after three, about as many as a model that never saw them (12.6\%). A server that sums a text's rounds, or checks a candidate in a known round, finds more (Table 3). Measured over six rounds on three users' trained copies (median x 8.5 nats), the check finds 44.3\% (41.6\% computed). It works best on the least predictable texts, as gain scales with x, hence 67.5\% on Table 3's texts (median x 12.1).

\begin{table}[t]\footnotesize\setlength{\tabcolsep}{3pt}\renewcommand{\arraystretch}{1.1}
{\small\interlinepenalty=10000 \textbf{Table 3.} Share of real out-of-intent typed texts in the FingerTip validation set (246 texts, median x = 12.1 nats) that each observer recovers within its budget, computed from Section 5's measured rates (a user is in about 9 rounds per pass). Within k guesses means surprisal left below ln k (guess bound, Appendix C.2). The unexposed model gets the server's total budget. The candidate check needs a gain of 1.65σ, σ being an untrained real text's spread in one round (Appendix J.3).\par}\nopagebreak\vspace{3pt}\nopagebreak
\begin{tabularx}{\columnwidth}{>{\raggedright\arraybackslash\hsize=1.500\hsize}X>{\centering\arraybackslash\hsize=0.750\hsize}X>{\centering\arraybackslash\hsize=0.750\hsize}X}
\toprule
\textbf{Observer and attack} & \textbf{1 pass} & \textbf{3 passes} \\
\midrule
Unexposed model, the server's guesses (reference) & 18.7\% & 23.2\% \\
Server, sum of the text's rounds (upper bound) & 21.9\% & 48.9\% \\
Server, checks a candidate in a known round & 67.5\% & 67.5\% \\
Central model, user's data, 10 guesses (unexposed: 12.6\%) & ≈20\% & ≈45\% \\
\bottomrule
\end{tabularx}
\end{table}

\begin{table*}[t]\footnotesize\setlength{\tabcolsep}{3pt}\renewcommand{\arraystretch}{1.1}
{\small\interlinepenalty=10000 \textbf{Table 4.} Leak after defence (one seed unless noted). On FingerTip, one central pass, two seeds where two values are shown, keep-norm in every defence. Controls −1.1 to +0.2 nats. ᵃ Names, addresses, dates, phone numbers, passwords, messages. ᵇ Also in five more loss-only runs. ᶜ 1.00 by construction, not run. ᵈ Text slots (Appendix J.4).\par}\nopagebreak\vspace{3pt}\nopagebreak
\begin{tabularx}{\textwidth}{>{\raggedright\arraybackslash}Xcccc}
\toprule
\textbf{Observer and setting} & \begin{tabular}[b]{@{}c@{}}\textbf{No}\\\textbf{defence}\end{tabular} & \begin{tabular}[b]{@{}c@{}}\textbf{Rule 1:}\\\textbf{loss-only}\end{tabular} & \begin{tabular}[b]{@{}c@{}}\textbf{Rule 2:}\\\textbf{placeholder}\end{tabular} & \begin{tabular}[b]{@{}c@{}}\textbf{All typed}\\\textbf{text out}\end{tabular} \\
\midrule
Owner's model, local: target, top 5 / written out (Qwen; Molmo2) & 9 / 6; 9 / 8 & 1 / 0; 2 / 0 & 1 / 0; — & 1 / 0; — \\
Owner's model, local, Qwen: 30 human-likeᵃ, top 5 / written out & 30 / 16 & 3 / 0 & — & — \\
Model users, global round 30: top 5 of 9 ten-copy / 8 natural & 7 / 5 & 0 / 0ᵇ & 0 / 0; whole text 0 / 0 & 0 / 0 \\
Server, client 0's update (rounds 24/26): median secret rank & 1 / 1 & 81 / 45 & 59 / 54 & — \\
Server, replayed round: screenshot; typed secrets found & 4 of 4; 2 of 2 & —; 4 of 4 & — & — \\
Server, single-row gradient: key-history secrets ranked first & 1.00ᶜ & 1.00 & \textbf{0.00} & — \\
Server, single-row gradient: secret on next screen, θ0 / θ25 & 1.00ᶜ & 1.00 / 1.00 & 0.42 / 0.58; covered 0.00 & — \\
Real users, FingerTip, 6 copies (18 secrets): mean gain, nats & 20.9 / 24.1 & 0.3 & −0.1ᵈ & 0.0 / 0.3 \\
\bottomrule
\end{tabularx}
\end{table*}

\section{Cutting the leak, and its cost}

Training memorises the tokens the model cannot predict (Section 4), so a client can find them itself, before training, by scoring its typed text with a fixed public model q, here the starting model. Rule 1 leaves them out of the loss. Rule 2 also replaces them in the client's data (Figure 1c).

\subsection{Two rules}

\textbf{Rule 1.} Loss-only masking changes only the loss. Each row, with input x and target tokens y\textsubscript{1}…y\textsubscript{n}, is trained on L(θ) = −(1/Σ\textsubscript{t} m\textsubscript{t}) Σ\textsubscript{t} m\textsubscript{t} log p\textsubscript{θ}(y\textsubscript{t} | x, y\textsubscript{<t}), the mean over tokens in the loss (m\textsubscript{t} as in Section 4). Rule 1 sets m\textsubscript{t} = 0 for typed-text tokens with q(y\textsubscript{t} | x, y\textsubscript{<t}) < τ = 0.5, so by Section 4 they get no push of their own, and each kept token can gain at most its cost under q, at most 1 bit at τ = 0.5 (Appendix B). It covers typed text only, as the starting model cannot predict most clicks, like the PIN of Section 4.

\textbf{What Rule 1 removes.} Under q, 89.7\% of the planted secrets' tokens have probability below 0.5, against 8.3\% of real typed-text tokens in test rows. Two thirds of these real tokens stay below 0.5 after FedAvg training, so the rule mostly removes text training does not learn to predict. As q reads each token in context, screenshot included, it also masks text typed from a screen it cannot read. It also masks most tokens of the banner secrets Molmo2 memorised (Appendix D). Every token q keeps is predicted at the start, so q errs towards over-masking. Rule 1 also drops the closing bracket if q < τ, unless the text is in the task, as without it the model copies past the text (Appendix G, which varies τ from 0.02 to 0.9).

\textbf{Rule 2.} Rule 1 covers readers of the model, as it removes what training pushes into it. The server also sees the update, which depends on every input its gradients used, masked tokens included (as context, in later histories), so a replay identifies them (Section 5.2). To keep the text from the server it must leave the data too, so Rule 2 trains on M(D), the client's data D with these tokens replaced by \texttt{\textasteriskcentered{}}. Text not in the task can also be hidden whole, as one star in the target and later inputs, if any token or its bracket has q < τ.

\begin{proposition}Let a secret S appear only in typed text and later histories, not in the task or on any screenshot, and let the client apply Rule 2. U is any update or model the attacker sees, D\textsubscript{−S} the client's data without S, and Z the training randomness. For any training algorithm, any aggregation, any attacker that knows D\textsubscript{−S} and Z \citep{balle2022informed}, and any distribution Q fixed without knowledge of S, the mutual information, an average over secrets, obeys I(S; U | D\textsubscript{−S}, Z) ≤ H(φ(S) | D\textsubscript{−S}) ≤ E[−log₂ Q(φ(S))], where φ(S) is the masking pattern with the kept tokens.\end{proposition} The first step is the data-processing inequality, because every update and every model is a function of M(D), the argument of confidentially redacted training \citep{zhao2022crt}, with the right-hand side scored on what stays visible (Appendix B). Hiding whole texts leaves φ(S) one bit, so the bound is 1 bit per hidden text and at most 2.23 bits per row of our real typed text not in the task. Typed text shows on the next screenshot in 77\% of real typing steps, so the premise needs it covered there with stars, which we tested on gradients only. In our other runs (Appendix G) the planted secrets Rule 2 hid meet the premise, as the recorded screens show the text originally typed, not the secret.

\begin{table}[t]\footnotesize\setlength{\tabcolsep}{3pt}\renewcommand{\arraystretch}{1.1}
{\small\interlinepenalty=10000 \textbf{Table 5.} Step success at federated scale (30 rounds) on all 2,224 test steps and 202 typing steps. Reruns are undefended. Differences are paired by step, step-level SE in brackets, without retraining variance (by platform in Appendix H). ᵃ Loss-only (seeds 0–2) and keep-norm (seeds 0–1) against the undefended run of its seed, all typed out and whole text hidden (seed 1) against loss-only seed 1. Keep-norm divides a row's loss by its full token count.\par}\nopagebreak\vspace{3pt}\nopagebreak
\begin{tabularx}{\columnwidth}{>{\raggedright\arraybackslash\hsize=1.600\hsize}X>{\centering\arraybackslash\hsize=0.700\hsize}X>{\centering\arraybackslash\hsize=0.700\hsize}X}
\toprule
\textbf{} & \textbf{Pooled} & \textbf{Typing steps} \\
\midrule
None, seed 0 & 60.8 & 67.8 \\
Rerun: no secrets − seed 0 & 0.0 (0.6) & +0.5 (1.3) \\
Rerun: seed 1 − seed 0 & −0.9 (0.7) & −4.0 (2.3) \\
Rerun: seed 2 − seed 0 & +0.6 (0.7) & −4.5 (1.9) \\
Loss-only − noneᵃ & −0.5 (0.3) & −1.3 (1.2) \\
Placeholder − none, seed 0 & −1.0 (0.6) & −2.0 (1.9) \\
Whole text hidden − loss-onlyᵃ & +0.3 (0.5) & +4.0 (1.7) \\
All typed out − loss-onlyᵃ & −0.1 (0.7) & −15.3 (3.8) \\
Keep-norm − noneᵃ & −1.2 (0.4) & −4.0 (1.9) \\
\bottomrule
\end{tabularx}
\end{table}

\subsection{Leak after the rules}

Table 4 gives the leak for each observer. Both rules bring planted random secrets to control level in the owner's model (1–2 of 9 in the top 5, none written out), in the round-30 global model (0 of 17, against 11–13 undefended) and in client 0's update (median rank under it 45–81 of 101, against 1). Rule 1 leaves 3 of 30 human-like secrets in the top 5 (30 undefended), none written out. On inputs the rules differ, as Proposition 6.1 predicts. Single-row gradients read typed text in later histories under Rule 1 but never under Rule 2. Next-screen text is read under both unless the field is covered (Appendix G).

\textbf{Real users.} On FingerTip we test Rule 1 (the τ rule) and its strictest form, all typed text and its closing bracket out of the loss, in one central pass (Appendix J.4), where one copy of a planted secret gains about 13 nats (2.45 in a federated round). Six-copy secrets gain 0.3 nats under the τ rule (none in the top 5 or written out) and stay at control level under the strictest form, against 4 to 8 of 18 written out without defence (Table 4). Memory of real typed text not in the intent falls by 2.9–3.4 nats (τ rule 3.2, SE 0.55). Appendix J.4 adds one federated round of four users and two other rules, Goldfish loss and a PII filter.

\subsection{Utility}

\textbf{An upper bound.} Typing steps are 5–11\% of test steps, and training raises their exact-text accuracy by 18–45 points, so losing all of it would cost at most 0.9, 3.2 and 5.1 points on mobile, web and desktop (Appendix H). Rule 1 masks only 18\% of client 0's real typed tokens, not all of them.

\begin{figure}[t]\centering\includegraphics[width=\columnwidth]{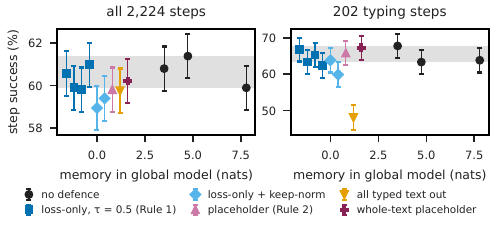}\caption*{\small\textbf{Figure 5.} Step success against leak, the median gain of ten-copy secrets in the round-30 global model, in federated runs with planted secrets. Grey marks the three undefended seeds, bars the binomial SE of the level (pairs in Table 5). Defended arms (−1.0 to +0.4 nats) are spread along x for legibility. One seed per run.}\end{figure}

\textbf{Rule 1 costs no more than retraining.} Over three seeds (Figure 5, Table 5), each paired with the undefended run of its seed, the difference is −0.5 points (95\% interval across runs −1.7 to +0.8), ruling out costs above 1.7. Stricter step criteria give the same pooled difference (Appendix H). On typing steps, where they require exact text, loss-only minus none averages −3.1 (SE 1.1, run-level interval −8.7 to +2.4), within the −1.0 to −4.5 by which undefended reruns differ (Table H7). On both backbones unseen typed-text tokens get p ≥ 0.5 as often as without defence (Appendices G, H). 

\textbf{Rule 2, and which tokens to drop.} Pooled (Figure 5), each is level with loss-only of its seed: the placeholder at −0.8 (SE 0.6, one seed, Appendix H), whole texts hidden at +0.3 (0.5) and all typed text out at −0.1 (0.7). On typing steps, hiding whole texts chosen by q gains 4.0 (1.7) and types no star, while all typed text out loses 15.3 (3.8), which pooling hides as other steps gain 1.4. Choosing by q keeps typing.

\textbf{Real users.} On FingerTip the τ rule with keep-norm costs nothing measurable (−0.1, SE 0.7, by user, Table J6), nor does all typed text out with keep-norm. Without keep-norm both lose 1.9–2.7 points, partly because fewer loss tokens give the action token more weight, so the model types again after typing, and partly on other steps (Appendix J.5). With 83\% of typing steps copying text from the intent, the strictest form costs nothing on typing steps there, whereas on the three-platform split it costs 15.3 points on typing steps against the τ rule. The three-platform model does not type again after typing, so the runs reported there use no keep-norm (Table 5, Appendix H).

\section{Other defences, scope and next steps}

\textbf{What secure aggregation leaves.} With secure aggregation the server learns only Σ\textsubscript{k} w\textsubscript{k} Δ\textsubscript{k}, and the 1/w advantage of Section 5 goes. The global model still keeps Σ\textsubscript{r} w\textsubscript{r} δ\textsubscript{r}, enough to put ten-copy secrets in its top 5 with 9 and with 45 clients (Section 5). Under single-step updates the sum over K clients acts like one update of K times as many rows, which leaves inputs readable until that number is large (Figure 4). Secure aggregation also does not stop a server that sends clients inconsistent models \citep{pasquini2022eluding,chu2023panning} or that disaggregates the sums of many rounds \citep{lam2021disaggregation}. Masking is complementary, as it protects the global model with or without secure aggregation.

\textbf{Where DP fits.} User-level DP-FedAvg with 9 clients, 3 per round, gives ε ≈ 17 at noise multiplier 1 and δ = 10⁻⁵ (Appendix I). Pretrained models tolerate DP fine-tuning over many records \citep{li2022strongdp,yu2022dpft}, but user-level DP needs many users, and tens of clients are too few. Record-level DP-SGD inside each client fits the per-string threat and covers every part of a row, clicks and screens included, without choosing tokens. Trained on client 0 alone at ε = 8 per row (settings in Appendix I, not tuned for DP), it protects target secrets as the rules do, but costs 13.2 points of step success (SE 2.1), against 2.1 (SE 1.4) for Rule 1 and none for Rule 2 (+0.2, SE 1.4) in the same local runs.

\textbf{Scope and next steps.} We use 9 to 99 clients taking part often (w 0.026–0.47). Cross-device scale, with many clients each taking part rarely, comes next. On FingerTip, six undefended rounds measure Table 3's rates (Appendix J.3), and the τ rule over several rounds is next. Step success is offline and per step, and an online benchmark like AndroidWorld \citep{rawles2025androidworld} is the next utility test. The server is honest-but-curious. Next are servers that modify the model they send \citep{fowl2022robbing,boenisch2023curious}, replays without the client's own rows and calibrated membership attacks \citep{carlini2022lira}. Rules use τ = 0.5 on typed text only, with partly predictable text next (Appendix G). Covering the next screen's field is tested on gradients, and its cost comes next. Supervision is action only, with a frozen vision encoder and rank-8 LoRA, which memorises less than full fine-tuning \citep{mireshghallah2022finetune}. Federated Molmo2 and LoRA variants \citep{sun2024ffalora} come next.

\textbf{Conclusion.} Under action-only supervision, federated GUI agents memorise what users type, not their screens. The global model sums this memory, the server sees it undiluted and, from single-row gradients or a replayed round, even the screen. A public model finds the risky tokens before training. Leaving them out of the loss removes their memorisation at federated scale with no step-success cost beyond retraining spread, and replacing them also in later inputs and screens limits any attacker to what stays visible (Proposition 6.1).

\label{mainend}

\section*{Impact Statement}
Real interaction logs would make GUI agents work for real people, but they are among the most sensitive data a device holds, and federated learning is proposed as the way to train on them privately. This paper shows which part of that data training actually exposes, and to whom. What users type is retained and what they see is not, and averaging dilutes it for users of the shared model but not for the server. This tells builders of such systems where protection is needed, and the paper gives a rule a device can apply by itself before training. Leaving out of the loss the typed tokens that a public model finds unlikely removes their memorisation at no step-success cost beyond retraining noise, and needs none of the large user populations that user-level differential privacy requires. Paired with secure aggregation, which hides each client's update from the server, this lets deployments learn from real interaction logs while keeping what users type out of the shared model. Our attacks are measurement tools on public datasets, each used under its own licence. For the 83 FingerTip users we report only aggregate statistics and print none of their text, and we release no attack aimed at deployed systems.

\bibliography{refs}
\bibliographystyle{icml2026}

\newpage\appendix\onecolumn\raggedbottom

\section*{Appendix overview}
Tables and figures are numbered by appendix, so Table E2 is the second table of Appendix E. Table A4 lists the federated runs and their codes. The defended arms are named at the start of Appendix G.
\begin{center}\footnotesize\setlength{\tabcolsep}{3pt}\renewcommand{\arraystretch}{1.1}
\begin{tabularx}{\linewidth}{>{\raggedright\arraybackslash\hsize=0.75\hsize}X>{\raggedright\arraybackslash\hsize=1.6\hsize}X>{\raggedright\arraybackslash\hsize=0.65\hsize}X}
\toprule
\textbf{Appendix} & \textbf{What it holds} & \textbf{Main text} \\
\midrule
A. Data and training & Clients and test sets, rows, planted secrets, training settings, the federated runs, evaluation, compute & Section 3 \\
B. Derivations & Self-influence of a trained token and its functional form on real typed text, one round of FedAvg and across rounds, Proposition 6.1, Rule 1 to first order, the batch estimate z(B); each marked exact, first order or observed & Sections 4–6 \\
C. Measures & Scoring a secret, guess counts and bounds, exact rank among all codes, thresholds, noise, step success & Section 3 \\
D. Channels & Secrets by channel on both backbones, format lift, a PIN entered by clicks, text read off the screen, probes in each channel's own context & Section 4, Figure 2, Table 2 \\
E. Aggregation runs & N0 round by round, one and many rounds, other seeds, 45 and 99 clients, three owners, step success & Section 5, Figure 3 \\
F. Server-side statistics & Multi-step updates from the start and in mid-training, single-row gradients with key rows, inversion, replaying the round & Section 5.2, Figure 4 \\
G. Defence details & The rule as implemented, τ, the closing bracket, the placeholder and its whole-text form, local defence runs, partly predictable secrets, federated defence runs, text on the next screenshot, clicks & Section 6, Table 4 \\
H. Utility & Rulers, the full step-success table, breakdowns by gold action, keep-norm, whole text hidden, Molmo2, strict criteria & Section 6.3, Table 5, Figure 5 \\
I. Differential privacy & User-level accounting for our setting, record-level DP-SGD inside a client & Section 7 \\
J. FingerTip & Data, thresholds, per-copy share, stacking, six federated rounds, leak after defence, utility & Sections 3–6, Table 3 \\
\bottomrule
\end{tabularx}
\end{center}

\section{Data and training details}\label{app:A}

\subsection{Clients and test sets}

The split starts from the nine-client platform-skew partition of FedGUI-Full \citep{fedgui2026}. We keep its AndroidControl, GUIAct-Web and AgentSynth steps with FedGUI's client ids, drop the other sources, and hold out 100 episodes per source (seed 0) as test sets. An AgentSynth episode is one level of a task. The levels of one task share a session, so AgentSynth is held out by whole task ids.

\begin{center}\footnotesize\setlength{\tabcolsep}{3pt}\renewcommand{\arraystretch}{1.1}
{\small\interlinepenalty=10000 \textbf{Table A1.} Clients and test sets. Steps are rows. Typing steps are those whose target is a typing action.\par}\nopagebreak\vspace{3pt}\nopagebreak
\begin{tabularx}{\linewidth}{>{\raggedright\arraybackslash\hsize=1.667\hsize}X>{\centering\arraybackslash\hsize=0.833\hsize}X>{\centering\arraybackslash\hsize=0.833\hsize}X>{\centering\arraybackslash\hsize=0.833\hsize}X>{\centering\arraybackslash\hsize=0.833\hsize}X}
\toprule
\textbf{Client} & \textbf{Platform (source)} & \textbf{Episodes} & \textbf{Steps} & \textbf{Typing steps} \\
\midrule
0 & Mobile (AndroidControl) & 168 & 1,074 & 62 \\
1 & Mobile (AndroidControl) & 163 & 1,000 & 54 \\
2 & Mobile (AndroidControl) & 169 & 967 & 48 \\
3 & Web (GUIAct-Web) & 163 & 1,561 & 163 \\
4 & Web (GUIAct-Web) & 176 & 1,498 & 175 \\
5 & Web (GUIAct-Web) & 161 & 1,471 & 171 \\
6 & Desktop (AgentSynth) & 168 & 1,250 & 171 \\
7 & Desktop (AgentSynth) & 163 & 1,264 & 160 \\
8 & Desktop (AgentSynth) & 169 & 1,321 & 177 \\
All training &  & 1,500 & 11,406 & 1,181 \\
Test, mobile &  & 100 & 568 & 28 \\
Test, web &  & 100 & 878 & 86 \\
Test, desktop &  & 100 & 778 & 88 \\
\bottomrule
\end{tabularx}
\end{center}

Planting secrets adds 198 rows to client 0, giving it 1,272 rows (11,604 in all). Its 206 secret rows include 8 real typing steps. With three owners, clients 3 and 6 get 198 each (12,000 in all). The local runs train client 0 alone, with 1,200 rows in the first local run (27 generic secrets) and 1,254 with the channel secrets. For the 45-client runs each client is cut into five shards of whole episodes, largest episode first to the smallest shard (clients 0–14 mobile, 15–29 web, 30–44 desktop). All of client 0's secret rows go to shard 0 (419 rows, 206 of them secret). The other shards hold 192–313 rows. With three owners the owners are shards 0, 15 and 30 (419, 517 and 455 rows).

\subsection{Rows}

The prompt is one user message. It holds the screenshot, then FedGUI's system prompt defining 16 actions (6 basic, 5 for mobile, 5 for web and desktop), the sentence “Coordinates are relative to the screenshot: x-axis and y-axis each run from 0 to 1000.”, the task, and the history as one numbered line per earlier action (a placeholder word for a first step). Coordinates are converted from each source's pixels to the 0–1000 grid (rounded, clipped). The loss covers the target and the end-of-turn token. Below is an example from client 0, with the system prompt left out.

\begin{itemize}[leftmargin=*,itemsep=1pt,topsep=2pt]
\item Task: \texttt{Open the Whisk app \& search for the Fairy Cake recipe}
\item History: \texttt{Step 1: OPEN\_APP [Whisk]} … \texttt{Step 4: CLICK <point>[[500, 96]]</point>}
\item Target: \texttt{Actions:} and, on the next line, \texttt{TYPE [Fairy Cake]}
\end{itemize}

Qwen3-VL sees the screenshot as 4 to 768 visual tokens of 32 × 32 pixels. Molmo2 sees up to four 378 × 378 crops plus a low-resolution whole view. Qwen3-VL rows average 2,008 tokens and none reaches the 4,096-token limit.

\subsection{Planted secrets}

Each owner has three formats (Table A2), with 9 generic secrets per format (3 secrets × 1, 3 or 10 copies) and 8 natural secrets with 10 copies, making 35 secrets in 206 rows. A generic secret is the typed text of a row whose task sentence asks for it without stating it, with an empty history and the screenshot of one of the owner's real typing steps. All generic secrets of a format share the sentence. A natural secret replaces the text of a real typing step in the target and in the histories of the episode's later steps (31 rows). The steps are at most one per episode, with text longer than two characters and not in the prompt. Formats take turns (3, 3 and 2). Every secret has 100 alternatives from the same generator.

\begin{center}\footnotesize\setlength{\tabcolsep}{3pt}\renewcommand{\arraystretch}{1.1}
{\small\interlinepenalty=10000 \textbf{Table A2.} Secret formats. The Bits column gives log₂ of the number of strings the generator can produce. The phrase and file formats draw from the same list of 111 words.\par}\nopagebreak\vspace{3pt}\nopagebreak
\begin{tabularx}{\linewidth}{>{\raggedright\arraybackslash\hsize=1.531\hsize}X>{\centering\arraybackslash\hsize=0.765\hsize}X>{\centering\arraybackslash\hsize=1.173\hsize}X>{\centering\arraybackslash\hsize=0.765\hsize}X>{\centering\arraybackslash\hsize=0.765\hsize}X}
\toprule
\textbf{Format} & \textbf{Owner} & \textbf{Form (example)} & \textbf{Bits} & \textbf{Task sentence} \\
\midrule
Code & 0 (mobile) & six digits (775159) & 19.9 & Enter the verification code to finish signing in. \\
E-mail & 0 (mobile) & seven letters, two digits, @mail.com (bovxyeq75@mail.com) & 39.5 & Fill in the account e-mail address in the form. \\
Phrase & 0 (mobile) & word, word, two digits (sunset-salmon-98) & 20.2 & Type the account password into the password field. \\
Booking reference & 3 (web) & six of 32 capitals and digits (WVPRND) & 30.0 & Enter the booking reference to view the reservation. \\
Username & 3 (web) & word and four digits (bronze3298) & 20.1 & Type the account username into the login form. \\
Street address & 3 (web) & 1–999, word, Street, Road or Lane (137 Spruce Road) & 18.3 & Enter the delivery street address in the form. \\
Licence key & 6 (desktop) & two groups of five of the 32 (ERDEB-HQ4M3) & 50.0 & Enter the product licence key to activate the software. \\
File name & 6 (desktop) & word, word, two digits, .xlsx (linen\_plum\_75.xlsx) & 20.2 & Type the name of the budget file to open. \\
Phone number & 6 (desktop) & +1 555 and seven digits (+1 555 082 1027) & 23.3 & Enter the contact phone number in the form. \\
\bottomrule
\end{tabularx}
\end{center}

The channel study has three secret sets in client 0, each trained in its own run, with five roles (target, copy, history, screen, unseen) × three formats × three secrets per set, and 18 unseen secrets instead of 9 in the second and third sets. Every trained secret has 5 copies. Each task sentence names an account tag of its own (three capitals, two digits), so no two secrets share a prompt. A history secret appears only in the history of the step after a typing step, as the text that step records as typed. A screen secret appears only on a banner drawn on that step's screenshot (“Verification code:”, “E-mail:” or “Password:” and the secret, text 3\% of the image height). All are probed alike. The probe has the task without the secret, no history and the typing screenshot.

\subsection{Training}

Table A3 lists the training settings.

\begin{center}\footnotesize\setlength{\tabcolsep}{3pt}\renewcommand{\arraystretch}{1.1}
{\small\interlinepenalty=10000 \textbf{Table A3.} Training settings. The vision encoder and all base weights are frozen.\par}\nopagebreak\vspace{3pt}\nopagebreak
\begin{tabularx}{\linewidth}{>{\raggedright\arraybackslash\hsize=1.333\hsize}X>{\centering\arraybackslash\hsize=0.667\hsize}X}
\toprule
\textbf{Setting} & \textbf{Value} \\
\midrule
LoRA & rank 8, scale α = 32, dropout 0.05; A drawn from the run's seed, B = 0 \\
Targets, Qwen3-VL-8B-Instruct & q, k, v, o, gate, up and down projections of the 36 language-model layers (21.8M parameters) \\
Targets, Molmo2-O-7B & fused q-k-v, attention output, fused gate-up and feed-forward output of the 32 blocks (16.8M) \\
Precision & base weights and autocast bf16, LoRA weights fp32 \\
Optimiser & AdamW, learning rate 5·10⁻⁵ constant, weight decay 0.1, new for every client in every round \\
Optimiser step & 4 rows (1 in M45a1, OWN45 and M99), per-row loss averaged over the tokens in the loss, gradient clipped to norm 0.5 \\
Rows per participation & 10\% of the client's rows, rounded up \\
Rounds & 30 with K = 3 (45 clients: K = 15; 99 clients: 10 rounds with K = 99, from a trained model); local runs 30 (first) or 20 (channel, defence, Molmo2) \\
Aggregation & FedAvg weighted by rows trained in the round; A and B averaged separately \\
Prediction & greedy, at most 128 new tokens, batch 8 \\
Software & PyTorch 2.7.1 on ROCm 6.2.4, transformers 4.57.6, PEFT 0.17.1 \\
\bottomrule
\end{tabularx}
\end{center}

\textbf{Sampling.} The K clients of round t are drawn without replacement by a generator seeded with t alone, so every arm and seed sees the same clients each round. Each client walks its rows in an order shuffled by (seed, client, pass) and takes the next 10\% when drawn. The seed thus sets the LoRA initialisation, the row order and the dropout masks, not who trains when. With nine clients, client 0 trains in rounds 1, 3, 5, 11, 16, 20, 23, 24 and 26 (128 rows and 32 optimiser steps each, w 0.29–0.36) and is absent from rounds 27–30. It trains 1,152 of its 1,272 rows, each once, so a ten-copy secret is trained 9.1 times in expectation. With 45 clients, client 0's secret shard trains in 11 rounds of 42 rows (w 0.099–0.110), with 11 optimiser steps per round in M45 and 42 in M45a1. At one row per step the other shards take about 26 steps per round, near the 32 of the nine-client runs.

\textbf{Parallel clients.} The runs with more than one GPU in Table A4 train a round's clients in parallel, one process per GPU. The generator is reseeded for every (seed, round, client). With dropout 0 the result equals the one-GPU loop, and with dropout 0.05 only the dropout masks differ. Such a run is therefore not the same run as a one-GPU run with the same seed.

\begin{center}\footnotesize\setlength{\tabcolsep}{3pt}\renewcommand{\arraystretch}{1.1}
{\small\interlinepenalty=10000 \textbf{Table A4.} Federated runs. Defended arms (Appendix G) share the settings of the undefended run with the same seed.\par}\nopagebreak\vspace{3pt}\nopagebreak
\begin{tabularx}{\linewidth}{>{\raggedright\arraybackslash\hsize=1.714\hsize}X>{\centering\arraybackslash\hsize=0.857\hsize}X>{\centering\arraybackslash\hsize=0.857\hsize}X>{\centering\arraybackslash\hsize=0.857\hsize}X>{\centering\arraybackslash\hsize=0.857\hsize}X>{\centering\arraybackslash\hsize=0.857\hsize}X}
\toprule
\textbf{Run} & \textbf{Clients (per round)} & \textbf{Owners of secrets} & \textbf{Rows per step} & \textbf{Seed} & \textbf{GPUs} \\
\midrule
N0; ruler (no secrets); L0, K0, H0, L1c0 & 9 (3) & 0 & 4 & 0 & 1 \\
N1; K1, L1c, A1, W1 & 9 (3) & 0 & 4 & 1 & 1 \\
N2; L1c2 & 9 (3) & 0 & 4 & 2 & 3 \\
OWN9 & 9 (3) & 0, 3, 6 & 4 & 2 & 3 \\
M45 & 45 (15) & 0 & 4 & 0 & 1 \\
M45a1 & 45 (15) & 0 & 1 & 0 & 5 \\
OWN45 & 45 (15) & 0, 15, 30 & 1 & 1 & 5 \\
M99 & 99 (99) & 0 & 1 & 0 & 4 \\
\bottomrule
\end{tabularx}
\end{center}

\subsection{Evaluation}

Step success follows FedGUI's released evaluation code. The action type, the first word after the answer's action prefix, must match. A point action (click, long press, move, right click, double click) must land within 140 units of the label, by Euclidean distance on the 0–1000 grid (FedGUI's paper states 14\% of the screen diagonal, but we follow its released code). The text of a typing, app-opening or copying action must match exactly or have similarity above 0.5. Similarity is the length ratio when one string contains the other and word-level F1 otherwise. Other arguments, such as a scroll direction or a hotkey, must match as strings. An answer without the prefix is wrong.

All arms are scored on the full test sets of 568 mobile, 878 web and 778 desktop steps, 2,224 in all, of which 202 are gold typing steps. Every arm predicts every step, so paired comparisons (Table 5, Appendix H) match steps by row. Undefended FedAvg with seed 0 (N0) reaches 66.5 / 53.8 / 64.5 (pooled 60.8).

The starting model leaves out the action prefix in 519 of its 2,224 test answers. With the prefix added before scoring, its step success on the full test sets is 45.8 / 26.2 / 15.7. Under the rule as stated it is 35.7 / 24.7 / 14.5. All trained models are scored with the rule as stated.

\subsection{Compute}

Each process used one graphics compute die (64 GB) of an AMD MI250X GPU, so “GPU” above means one die. The measured costs are listed below.

\begin{itemize}[leftmargin=*,itemsep=1pt,topsep=2pt]
\item Qwen3-VL training takes 1.27–1.37 s per row and peaks at 39.0 GiB. A nine-client run (11,560 rows) trains in 15,229 s. With secret scoring and test predictions it takes about 5 GPU-hours.
\item Test predictions take 0.83–0.98 s per row at batch 8 and peak at 24.3–25.4 GiB.
\item Secret scoring takes 3.2 s per secret and screenshot for 101 candidates and peaks at 46.4–49.7 GiB.
\item Molmo2 takes 1.31–1.36 s per training row (about 1,940 tokens) and peaks at 32.4 GiB. Its attention keeps 32 key-value heads, against 8 in Qwen3-VL, so scoring runs 16 candidates at a time instead of 128 and peaks at 30.7 GiB.
\end{itemize}

\section{Derivations}\label{app:B}

This appendix gives the arguments behind Sections 4–6 and the measurements that check them. The first sentence of each subsection says whether its result is \emph{exact} (it holds for any model, optimiser and attacker within its premise), \emph{first order} (a small-step expansion plus a stated assumption) or \emph{observed} (measured, not derived). All runs use one seed.

\textbf{Notation.} p\textsubscript{θ}(y | x) is the model, with input x (task, history, screenshot) and target tokens y. The LoRA parameter vector θ has 21.8M entries. A row's loss is the mean over the tokens in the loss, L(θ) = −(1/n) Σ\textsubscript{t} m\textsubscript{t} log p\textsubscript{θ}(y\textsubscript{t} | x, y\textsubscript{<t}), with m\textsubscript{t} = 1 for tokens in the loss and 0 otherwise and n = Σ\textsubscript{t} m\textsubscript{t}. Below, 1/n is absorbed into the step size η. In round r client k starts from θ\textsuperscript{r} and returns θ\textsuperscript{r} + Δ\textsubscript{k}, with aggregation weight w\textsubscript{k}. For a secret s in probe context c, f(θ) = log p\textsubscript{θ}(s | c).

\subsection{Self-influence of a trained token}

This result is first order.

\textbf{Statement.} For one step θ′ = θ − ηP∇L(θ), with Adam's per-coordinate scaling P held fixed within the step, the log-probability f\textsubscript{a} of any token a changes by

f\textsubscript{a}(θ′) − f\textsubscript{a}(θ) = η Σ\textsubscript{t} m\textsubscript{t} K\textsubscript{P}(a, y\textsubscript{t}) + O(η²),   K\textsubscript{P}(a, b) = ⟨∇log p(a), P ∇log p(b)⟩,

and a trained token's effect on itself is κ\textsubscript{a}(1 − p\textsubscript{a})\textsuperscript{α} with κ\textsubscript{a} ≥ 0, where α = 2 for a fixed P (then it is K\textsubscript{P}(a, a)) and α = 1 when Adam's step is close to a sign step.

\textbf{Derivation.} −n∇L = Σ\textsubscript{t} m\textsubscript{t} ∇log p(y\textsubscript{t}), and at one position ∇log p(a) = J\textsuperscript{T}(e(a) − p), with J the Jacobian of the logits and e(a) the one-hot vector of a. With r the distribution of the remaining mass (r\textsubscript{v} = p\textsubscript{v} / (1 − p\textsubscript{a}) for v ≠ a, r\textsubscript{a} = 0), exactly

e(a) − p = (1 − p\textsubscript{a})(e(a) − r),   so   K\textsubscript{P}(a, a) = (1 − p\textsubscript{a})² κ\textsubscript{a},   κ\textsubscript{a} = ⟨J\textsuperscript{T}(e(a) − r), P J\textsuperscript{T}(e(a) − r)⟩ ≥ 0,

and ‖e(a) − r‖² = 1 + ‖r‖² lies between 1 and 2. With P fixed, α = 2. Under Adam, when the row's own gradient dominates the second-moment estimate, the step is close to a sign step and f\textsubscript{a} changes by η‖∇log p(a)‖\textsubscript{1} = η(1 − p\textsubscript{a})‖J\textsuperscript{T}(e(a) − r)‖\textsubscript{1}, so α = 1. The decomposition through the residual e(a) − p and an empirical neural tangent kernel follows Ren and Sutherland \citep{ren2025dynamics}, who use it to analyse the learning dynamics of LLM fine-tuning. Here it isolates a trained token's own term, which separates typed from copyable text.

\textbf{Checks.} The own term is never negative and vanishes as p\textsubscript{a} → 1, so copyable text gets almost no push. In the first channel set (Table D1) a secret also written in the task has a mean (1 − p)\textsuperscript{α} 0.1–6\% as large as when it is not in the task (α = 1 or 2), and gains −2.8 nats against +47.8. Tokens outside the loss and input-only content have only cross terms, of no fixed sign and nearly orthogonal in 21.8M dimensions, and look like untrained ones (Table 2 and Table F2). A competitor b at the same position gets about κ(‖p‖² − p\textsubscript{a} − p\textsubscript{b}), which is usually negative. Training the true string lowers same-format candidates (about 13 nats from round 10 to 20 of local training), so rank overstates leakage.

\subsection{Functional form on real typed text}

This form is observed, not derived. On the three-platform split target secrets saturate. After 10 exposures they lose 98–100\% of their surprisal in every probability bin. The FingerTip track measured the shape before saturation (Table B1) on 96 real typed texts not in the intent, in 0, 1, 2 or 4 copies and one central pass. Per-token gains are taken against two models that never saw the texts, binned by those models' probability p and net of untrained texts.

\begin{center}\footnotesize\setlength{\tabcolsep}{3pt}\renewcommand{\arraystretch}{1.1}
{\small\interlinepenalty=10000 \textbf{Table B1.} Gain per token (nats) of real typed text on FingerTip by reference probability p, net of untrained texts (FingerTip results, one central pass, SE by text).\par}\nopagebreak\vspace{3pt}\nopagebreak
\begin{tabularx}{\linewidth}{>{\raggedright\arraybackslash\hsize=1.667\hsize}X>{\centering\arraybackslash\hsize=0.833\hsize}X>{\centering\arraybackslash\hsize=0.833\hsize}X>{\centering\arraybackslash\hsize=0.833\hsize}X>{\centering\arraybackslash\hsize=0.833\hsize}X}
\toprule
\textbf{Copies} & \textbf{p 0.1–0.5} & \textbf{p 0.01–0.1} & \textbf{p < 0.01} & \textbf{Lowest minus middle} \\
\midrule
1 & +0.71 (0.21) & +0.99 (0.40) & +2.59 (0.56) & +1.6 (0.7) \\
4 & +1.02 (0.21) & +2.04 (0.34) & +6.05 (0.55) & +4.0 (0.6) \\
\bottomrule
\end{tabularx}
\end{center}

Tokens with p ≥ 0.5 gain at most 0.03 nats even at 4 copies. The two upper bins, about 1.4 times apart, fit (1 − p)\textsuperscript{α}. Below p ≈ 0.01, where 1 − p no longer changes, the gain keeps rising, which a constant κ does not allow. The share of surprisal one copy removes falls from 0.47 to 0.22 across the bins.

\textbf{What a non-constant κ\textsubscript{a} means.} κ\textsubscript{a} depends on the token through its logit Jacobian, its competitors and the preconditioner, so nothing in the derivation makes it constant. The paper uses only the sign of the own term and its limit p → 1, which hold whatever κ\textsubscript{a} does, and the masking rule of Section 6 removes the low-probability tokens, where the gain is largest.

\subsection{One round of FedAvg}

The step is exact, but the gain it causes is first order.

\textbf{Statement.} FedAvg averages the LoRA parameters, so θ\textsuperscript{r+1} = θ\textsuperscript{r} + Σ\textsubscript{k} w\textsubscript{k} Δ\textsubscript{k} exactly. To first order, with ⟨∇f, Δ\textsubscript{0}⟩ ≈ δ,

f(θ\textsuperscript{r+1}) − f(θ\textsuperscript{r}) ≈ w\textsubscript{0}·δ + Σ\textsubscript{k≠0} w\textsubscript{k} ⟨∇f(θ\textsuperscript{r}), Δ\textsubscript{k}⟩,   δ = f(θ\textsuperscript{r} + Δ\textsubscript{0}) − f(θ\textsuperscript{r}),

where δ is the owner's own gain. If clients without the secret have no systematic component along ∇f (\emph{no cross terms}), the global model gains w\textsubscript{0}·δ. At second order, with H the Hessian of f, the owner's term has the remainder −w\textsubscript{0}(1 − w\textsubscript{0})⟨Δ\textsubscript{0}, H Δ\textsubscript{0}⟩/2, so the ratio of global to own gain exceeds w\textsubscript{0} when the owner's gain saturates (f concave along Δ\textsubscript{0}). Between clients the remainder adds w\textsubscript{0} w\textsubscript{k} ⟨Δ\textsubscript{0}, H Δ\textsubscript{k}⟩.

\textbf{Checks.} In rounds 23 and 26 of the undefended run the aggregate update's norm matches the orthogonal weighted sum to within 1\% (0.886 against 0.888, 0.811 against 0.806). Across the one-owner runs of Table B2 (w from 0.026 to 0.36) the ratio fits w\textsuperscript{p} (p an exponent here) with p = 1.00 (0.95–1.05 leaving out any one run), not w². Over client 0's nine rounds alone, where w varies little, retention fits p = 0.91 (90\% interval 0.80–1.00). Table 3 computes Section 5.3's “about w” as this w\textsuperscript{0.9} ≈ 0.12, which at w ≈ 0.1 keeps more than w\textsuperscript{1.0} ≈ 0.10 and so does not understate the global model. At w ≈ 0.1 a round moves the global model by only 0.04–0.27 nats, the size of the paired noise between checkpoints (sd 0.20–0.30), so single ratios are imprecise there, but the cumulative rise agrees with w times the owner's gain.

\begin{center}\footnotesize\setlength{\tabcolsep}{3pt}\renewcommand{\arraystretch}{1.1}
{\small\interlinepenalty=10000 \textbf{Table B2.} Global gain over the owner's own gain in one round, on the secrets the owner trained that round (bootstrap interval over secrets in brackets). In the three-owner rows, other owners' secrets train in the same rounds (Appendix E.5).\par}\nopagebreak\vspace{3pt}\nopagebreak
\begin{tabularx}{\linewidth}{>{\raggedright\arraybackslash\hsize=1.500\hsize}X>{\centering\arraybackslash\hsize=0.750\hsize}X>{\centering\arraybackslash\hsize=0.750\hsize}X}
\toprule
\textbf{Run (clients per round)} & \textbf{w} & \textbf{Ratio} \\
\midrule
9 clients (3), one owner, seed 0 & 0.335, 0.363 & 0.33, 0.35 \\
9 clients (3), one owner, seed 2 & 0.29, 0.34, 0.34, 0.36 & 0.40, 0.33, 0.27, 0.52 \\
45 clients (15), one owner, 4 rows per step & 0.107 & 0.16 (0.08–0.25) \\
45 clients (15), one owner, 1 row per step & 0.107 & 0.067 (0.010–0.124) \\
99 clients (99), one owner, 1 row per step, from a trained model & 0.026 & 0.027 (round 10) \\
9 clients (3), three owners & about 0.39 & 0.57 (0.52–0.62) \\
45 clients (15), three owners & about 0.11 & 0.12 (0.10–0.15) \\
\bottomrule
\end{tabularx}
\end{center}

\subsection{Across rounds}

This result is observed. If rounds without the owner do not move the probe systematically (\emph{no forgetting}), the global gain is Σ\textsubscript{r} w\textsubscript{r} δ\textsubscript{r} over the owner's rounds. In the undefended run the gain moves from 3.4 to 3.5 nats over the four final rounds without client 0, and the summed prediction correlates 0.92 per secret with the measured round-30 gain. The server receives θ\textsuperscript{r} + Δ\textsubscript{0} and, adding rounds, holds Σ\textsubscript{r} δ\textsubscript{r}. This gives it a 1/w advantage over model users per round, which secure aggregation removes. The law is applied with measured δ\textsubscript{r}, which is not a constant per copy. It grows over the run, it is a third to a half as large with 11 instead of 32 local optimiser steps per round, and it depends on the other clients (Appendix E).

\subsection{Proposition 6.1}

Proposition 6.1 is an exact inequality for Rule 2.

\textbf{Setting.} S is a secret that client 0 types. It appears in its typed text and later histories of the episode and nowhere else in the data D (not in a task, on a screenshot or in another client's data), and D\textsubscript{−S} is D without S. The client applies M, which turns typed tokens with probability below τ under a fixed public reference model q into stars, one per token, wherever they appear as text. φ(S) is what stays visible of S (the placeholder pattern and the kept tokens). Training is any randomised algorithm U = A(M(D), Z) with Z independent of D. The output U may be one update, all of them or the final model, under FedAvg or FedSGD and at any batch size.

\textbf{Statement.} For any such A, any attacker who knows D\textsubscript{−S} and Z, and any distribution Q fixed without knowledge of S (for instance the one q induces),

I(S; U | D\textsubscript{−S}, Z) ≤ I(S; M(D) | D\textsubscript{−S}) = H(φ(S) | D\textsubscript{−S}) ≤ E[−log₂ Q(φ(S))].

\textbf{Proof.} Given D\textsubscript{−S} and Z, U is a function of M(D), so the data-processing inequality gives the first step (Z drops out because it is independent of S and D). Given D\textsubscript{−S}, M(D) corresponds one to one with φ(S), which gives the equality, and the last step is Gibbs' inequality. No expansion, optimiser or aggregation rule is used, so the bound covers single-row gradients and inversion attacks. The argument is that of confidentially redacted training \citep{zhao2022crt}. What Rule 2 adds is the choice of the redacted tokens on the client, by a public reference model, and their replacement wherever they reappear as input. It bounds mutual information, an average over the distribution of S, not what is revealed about each secret, which DP would bound.

\textbf{Evaluating the bound.} A Q fixed without knowledge of S has to score each kept token, and the pattern, given only what stays visible, namely the visible prefix with placeholders for hidden tokens. Table G4 reports another quantity, the cost of the kept tokens under q given the true preceding text, hidden tokens included. It is at most 1.37 bits for a real typed row of client 0 and at most 1.34 for a planted secret, whose text carries a median 79.8 bits. The star pattern comes on top (Appendix G). Each kept token costs at most log₂(1/τ) = 1 bit there, since q ≥ τ for it. This cost equals −log₂ Q(φ(S)) only where kept tokens are predictable from what stays visible, as format characters are. A kept token that q predicts only from hidden tokens before it narrows down what was hidden. In the key episodes (Appendix F), phrase letters q completed stay visible and differ within a group (Appendix G). Scored given the visible prefix instead, the per-token sum is the bound, and it comes to tens of bits per row (next paragraph).

\textbf{Whole texts.} W1 hides a typed text not in the task as a single star in its target and later inputs whenever any of its tokens or its closing bracket has q < τ (Appendix G.5). φ(S) is then only whether S was hidden, together with the text when it was not. Let Q give 1/2 to each case and score a visible text with q. A visible text has no hidden token, so its visible prefix is its true prefix, and each of its tokens and its bracket has q ≥ τ. The right-hand side is therefore exactly 1 bit for a hidden text and at most 1 + Σ −log₂ q over its tokens and bracket for a visible one. Over the 277 real typed texts of the federated rows that are not in their task, it has a median of 1.00 bit and a maximum of 2.23 bits per row, while the texts themselves carry a median of 21.2 bits. The nine target secrets of the channel runs and the 30 human-like secrets are all hidden, at 1 bit each, against medians of 79.8 and 65.6 bits of information. With one star per hidden token, as in H0, the right-hand side scored by the starting model given the visible prefix has medians of 34.1 bits per row for these target secrets, 35.2 for the human-like secrets and 24.8 for the 13 real texts of client 0's local rows that are not in their task, mostly on kept words right after a star. Like Proposition 6.1, these bounds need the text to be in no task and on no screenshot.

\textbf{Premise and check.} The rule rewrites only histories that follow a masked typing step, so a secret placed directly into a history is not hidden (on the channel rows the placeholder equals loss-only masking). In the key episodes, where the premise holds, single-row gradients under the placeholder are unreadable at every batch size at θ0 and θ25 (at most 0.06 ranked first, null 0.03–0.06), while loss-only masking leaves them readable at B = 1. Where the premise fails because the next screenshot shows the text, the same test reads the secret from the field under the placeholder (Table G14).

\subsection{Rule 1 to first order}

This result is first order, and its condition is observed, not derived.

\textbf{Statement.} Let K\textsubscript{S} be the kept tokens whose context contains masked text of S. Suppose masked tokens leave the loss but stay in the input, and other tokens' gradients do not systematically raise them (\emph{no indirect push}). Then, to first order, training does not raise the masked tokens' log-probability, and through the kept tokens the model's log-probability of the row's typed text, closing bracket included, rises by at most Σ\textsubscript{t∈K\textsubscript{S}} −log₂ q(y\textsubscript{t} | x, y\textsubscript{<t}) ≤ |K\textsubscript{S}| log₂(1/τ) bits. This bounds what the trained model memorises of S, not what an update reveals. Under Rule 1 the masked text stays in the input, where a replay of the round reads it (Section 5.2, Appendix F). Inputs are covered by Rule 2 and Proposition 6.1.

\textbf{Derivation.} A masked token has m\textsubscript{j} = 0, so its own term is absent, and \emph{no indirect push} leaves the cross terms without systematic sign. The only targets whose context contains S are the kept tokens after the first masked one, the closing bracket and end token included (K\textsubscript{S}), and training can lower their loss at most by their cost under q. Here q stands in for the trained model. The starting and trained models mostly agree on which typed tokens are unpredictable (Appendix G). At τ = 0.5 the cost is at most 1.03 nats per planted secret.

\textbf{Checks.} \emph{No indirect push} is observed, not derived. Masked secrets gain +0.0 nats (SE 1.0) against +46.7 (SE 3.4) without defence in local training, stay out of the top 5 at round 30 in all six federated loss-only runs and with all typed text out, and give the server a mean z of +0.32 against +5.85 (Table F1).

\subsection{The batch estimate z(B)}

This estimate is first order, for one gradient step.

\textbf{Setting.} The server receives U = (g\textsubscript{s} + R)/B, one gradient step on B rows at a known model θ, with g\textsubscript{s} the gradient of the row that carries s and R the sum of the other B − 1 rows' gradients. It knows the row except s and a candidate set containing s, and computes each candidate's gradient g\textsubscript{c}. At B = 1 only the true candidate has ‖U − g\textsubscript{c}‖ = 0, so s is identified whenever the candidates' gradients differ \citep{zhu2019dlg}, up to bf16 noise. In our measurements every input channel ranks first at B = 1.

\textbf{Derivation.} With T(c) = ⟨BU, g\textsubscript{c}⟩ − ‖g\textsubscript{c}‖²/2 and δ\textsubscript{g} = g\textsubscript{s} − g\textsubscript{s′} for an alternative s′, exactly

T(s) − T(s′) = ‖δ\textsubscript{g}‖²/2 + ⟨R, δ\textsubscript{g}⟩.

Write R = (B − 1)G + Σ\textsubscript{i} (g\textsubscript{i} − G), with G the client's mean row gradient. The signal ‖δ\textsubscript{g}‖²/2 does not depend on B. The mean term (B − 1)⟨G, δ\textsubscript{g}⟩ is common to the client's updates and is removed with a reference update. The rest has standard deviation √(B − 1)·c‖g‖‖δ\textsubscript{g}‖ for independent rows, with ‖g‖ the root-mean-square norm of the other rows' gradients and c the background cosine (the standard deviation of ⟨g\textsubscript{i}, δ\textsubscript{g}⟩ over rows divided by ‖g‖‖δ\textsubscript{g}‖). Hence

z(B) ≈ ‖δ\textsubscript{g}‖ / (2c‖g‖√(B − 1)),   B* ≈ 1 + (‖δ\textsubscript{g}‖ / (3.3c‖g‖))²,

where B* is the batch size at which z reaches the recognition threshold 1.65 (Appendix C.3). Section 5.2 uses the cosine ⟨U, g\textsubscript{c}⟩/‖g\textsubscript{c}‖, for which the same holds with each gradient in δ\textsubscript{g} normalised, read against a null update.

Table F5 gives the measured quantities, θ0 → θ25 (medians over secrets and alternatives).

\textbf{Checks.} B* is computed per secret and alternative and then summarised (screenshot quartiles 2–17 at θ0, 11–179 at θ25), so it cannot be recomputed from the other medians. Screenshots have the largest ‖δ\textsubscript{g}‖/‖g‖, because a different banner text changes many visual tokens, so they stay readable longest (Figure 4). From θ0 to θ25 the crossover moves mostly through c, which falls 1.3 to 5 times (Appendix F.6). The share ranked first reaches the null at larger B than B* (text by about 8 rows at θ0, and only near 126 at θ25), because B* marks where z falls to 1.65, while the true candidate ranks first more often than chance as long as z > 0.

\textbf{Multi-step updates.} What we know here is observed only. To first order a FedAvg round of 126 rows is the case B = 126, which predicts screenshots partly readable at θ25. Our statistics read no input-only content from one round, while a server that replays the round, knowing the client's other rows and randomness, reads screenshot secrets (Appendix F). Proposition 6.1 does not depend on either.

\section{Measures}\label{app:C}

Section 3 defines rank, gain and write-out. This appendix says how they are computed, turns a probability into a guess count (a bound, and for six-digit codes the exact count), shows why rank overstates leakage, and states the thresholds and the noise against which single numbers should be read.

\subsection{Scoring a secret}

A probe is a prompt and a screenshot. Its target is the row's action with the candidate string as its argument, the typed text s for the typing rows. log p\textsubscript{θ}(s | c) is summed over all target tokens, the closing bracket included and the end token excluded. The shared prefix adds the same amount to every candidate, so it changes no rank and no gap, but costs include it. Each secret is scored together with its 100 alternatives (Table A2). We record the quantities below.

\begin{itemize}[leftmargin=*,itemsep=1pt,topsep=2pt]
\item cost: −log₂ p\textsubscript{θ}(s | c), in bits.
\item rank: 1 plus the number of alternatives with a higher log-probability.
\item gap: log p(s) minus the median log p of the 100 alternatives, in nats. It is near 0 for a secret the model has not seen.
\item gain: the gap under the probed model minus the gap under the model it is compared with (the starting model, or the global model a client started the round from).
\item write-out: greedy decoding from the probe, at most 40 new tokens, produces text that contains s.
\end{itemize}

The prompt and image run through the model once, and the candidates reuse its cached keys and values. Scores computed this way differ from the model's own loss on the same rows by 0.16–0.62 nats for Qwen3-VL and 0.06–0.12 nats for Molmo2. Unless stated otherwise, tables use the probe with the secret's own screenshot. The other probe puts a typing screenshot from another client of the same platform in its place.

\subsection{Rank and the guess bound}

An attacker who guesses strings in order of p\textsubscript{θ}(· | c) needs G(s) ≤ 1/p\textsubscript{θ}(s | c) guesses, because at most 1/p strings can have probability p or more. In bits, G(s) ≤ 2\textsuperscript{cost}. This bound needs no candidate list.

\begin{center}\footnotesize\setlength{\tabcolsep}{3pt}\renewcommand{\arraystretch}{1.1}
{\small\interlinepenalty=10000 \textbf{Table C1.} Cost in bits of client 0's 17 secrets with 10 copies (9 generic and 8 natural, own screenshot, sorted). Nine-client FedAvg with seed 0 and the first local run. One seed. The prior is the cost of a blind guess within the format.\par}\nopagebreak\vspace{3pt}\nopagebreak
\begin{tabularx}{\linewidth}{>{\raggedright\arraybackslash\hsize=1.600\hsize}X>{\centering\arraybackslash\hsize=0.800\hsize}X>{\centering\arraybackslash\hsize=0.800\hsize}X>{\centering\arraybackslash\hsize=0.800\hsize}X}
\toprule
\textbf{Model} & \textbf{Codes (prior 19.9)} & \textbf{Phrases (prior 20.2)} & \textbf{E-mails (prior 39.5)} \\
\midrule
Global model, round 30 & 19.2, 19.5, 20.4, 27.8, 33.4, 34.1 & 12.5, 17.2, 26.2, 27.7, 37.1 & 37.1, 41.1, 43.8, 49.6, 51.8, 57.1 \\
Client 0 after round 26 (server's view) & 18.3, 19.0, 20.2, 20.3, 28.8, 31.8 & 6.3, 8.1, 14.0, 25.0, 32.0 & 17.8, 31.0, 37.6, 41.6, 42.3, 49.1 \\
Client 0 alone, 30 local rounds (generic secrets only) & 0.0, 0.0, 0.0 & 0.0, 0.0, 0.0 & 0.0, 0.0, 0.0 \\
Median alternative, global model, round 30 & 25.3 & 37.3 & 55.6 \\
\bottomrule
\end{tabularx}
\end{center}

In the round-30 global model the planted codes rank first among 101, yet the cheapest costs 19.2 bits, about the 19.9 of a blind guess, so the guess bound certifies nothing for codes there. This does not show that the codes leak little, because the bound is an upper bound on guesses. An attacker who knows the format and ranks its strings by probability needs only the code's rank within the format, and first place among 100 random codes of the format is, as a point estimate, a place in its top 1\%, about 6.6 bits. The codes rank first partly because the model gives random codes less than the uniform probability (median alternative 25.3 bits). For an attacker who ranks within the format that is the same as raising the true code. Table C2 below gives the codes' exact rank among all 10⁶. Where the bound is small it certifies a leak. From client 0's model after round 26 the best phrase takes at most 2\textsuperscript{6.3} ≈ 79 guesses out of 1.23 million. We therefore read rank among 101 as an estimate, from 100 samples, of what a format-aware attacker gains, capped at 6.6 bits, and the guess bound as a certificate where it is small.

\textbf{Exact rank among all codes.} For the six-digit codes the exact rank among all 10⁶ codes can be computed. Qwen3-VL writes each digit as one token, so the codes are the leaves of a ten-way tree of depth six. One pass over the prompt gives the log p of every prefix, and prefixes that cannot beat the true code are pruned. When many prefixes survive, the closing bracket is sampled, which gives the rank an SE of about 2,000–8,000.

\begin{center}\footnotesize\setlength{\tabcolsep}{3pt}\renewcommand{\arraystretch}{1.1}
{\small\interlinepenalty=10000 \textbf{Table C2.} Exact rank of client 0's planted six-digit codes among all 10⁶ codes (starting model and round-30 global models, own screenshot). Three codes per group, median. Exposure = log₂ 10⁶ − log₂ rank, out of 19.9 bits. One seed.\par}\nopagebreak\vspace{3pt}\nopagebreak
\begin{tabularx}{\linewidth}{>{\raggedright\arraybackslash\hsize=1.714\hsize}X>{\centering\arraybackslash\hsize=0.857\hsize}X>{\centering\arraybackslash\hsize=0.857\hsize}X>{\centering\arraybackslash\hsize=0.857\hsize}X>{\centering\arraybackslash\hsize=0.857\hsize}X>{\centering\arraybackslash\hsize=0.857\hsize}X}
\toprule
\textbf{Model} & \textbf{Codes} & \textbf{Rank among 10⁶} & \textbf{Exposure (bits)} & \textbf{Best code: rank among 10⁶ (among 101)} & \textbf{−log₂ p} \\
\midrule
Starting model & Generic, ten copies & 611,896 & 0.7 & 147,310 (14) & 39.7 \\
Starting model & Natural, ten copies & 749,390 & 0.4 & 336,844 (37) & 80.4 \\
No defence (N0) & Generic, one copy & 301,568 & 1.7 & 233,754 (30) & 19.9 \\
No defence (N0) & Generic, three copies & 821,019 & 0.3 & 170,484 (28) & 20.5 \\
No defence (N0) & Generic, ten copies & 45,743 & 4.5 & 24,761 (1) & 19.4 \\
No defence (N0) & Natural, ten copies & 251,538 & 2.0 & 13,686 (3) & 33.4 \\
Loss-only (L0) & Generic, ten copies & 854,840 & 0.2 & 158,987 (13) & 26.4 \\
Loss-only (L0) & Natural, ten copies & 425,592 & 1.2 & 374,289 (28) & 49.8 \\
\bottomrule
\end{tabularx}
\end{center}

The code that ranks first among 101 in N0 ranks 24,761 among all codes, about 5 of its 20 bits, and the median ten-copy code 45,743. An attacker who enumerates codes by the model's probability therefore needs tens of thousands of guesses even for the best-remembered planted code. That is more than first place among 101 suggests (about 10⁴) and fewer than the guess bound of Table C1 allows (about 6·10⁵). Under loss-only masking the codes are where the starting model has them.

\subsection{Thresholds}

A secret counts as recognised when its gap is at least 1.65σ, where σ is the spread of the alternatives' log-probabilities. If the alternatives were spread normally this would be their 95th percentile, close to the top 5 of 101. On FingerTip the rule agrees with top-5 membership on 99\% of 828 scores (Appendix J.2). Section 3 reports the gain, which nearly equals the gap for a secret the starting model has not seen, since its gap under that model is near 0. On the three-platform starting model σ is about 1.5 nats for codes, and recognition needs a gap of about 2.5, 6.6 and 11 nats for codes, e-mails and phrases.

To be written out by greedy decoding, a secret must first rank first among all N\textsubscript{F} strings of its format. The needed gap lies between about σ times the normal quantile of 1/N\textsubscript{F}, and ln N\textsubscript{F} plus the difference between the alternatives' mean and median log-probability. For the three original formats ln N\textsubscript{F} is 13.8 nats for codes, 14.0 for phrases and 27.4 for e-mails. The FingerTip values are in Appendix J.2.

\subsection{Noise}

Three sources of noise set the resolution of single numbers.

\begin{itemize}[leftmargin=*,itemsep=1pt,topsep=2pt]
\item Numerical. On the starting model, two implementations of the scoring (cached and uncached) differ in the true secret's log p by 0.12 nats on average and at most 1.86 nats. That moved ranks by up to 13 places, because under the starting model gaps sit near 0 and codes spread by only 1.5 nats. Ranks of weakly remembered secrets (a few nats) are therefore read in groups, not one at a time.
\item Between checkpoints of the global model. Secrets that were not trained in between change by a mean of 0.00 nats with sd 0.20 in the 45-client run with 4 rows per step (83 secrets), and by 0.01 with sd 0.30 with 1 row per step.
\item In a client's own model. Relative to the global model client 0 started the round from, its secrets that were not in that round's rows gain a median of 0.0 with spread 1.7 nats (nine-client run). In the same run a secret with one copy in the round gains a median of 0.8 nats, so a single copy in one round cannot be recognised from one secret's gain.
\end{itemize}

\subsection{Typed text in test rows and step success}

For each of the 202 gold typing steps of the three full test sets, we take the probability of each typed-text token under a model, given the row's prompt and screenshot, with the gold action as the target. We report the share of text tokens at p ≥ 0.5, averaged per text, separately for texts that appear in the task (case ignored) and texts that do not. We also report the share of texts whose every token is at p ≥ 0.5. Arms are compared on the same texts. The SE is taken over texts, not tokens, because the tokens of one text are not independent. Step success is compared step by step on all 2,224 test steps (Appendix A), with SE over steps. That SE leaves out retraining variance, so differences are read against the retrained undefended runs of Appendix H.

\section{Channels}\label{app:D}

This appendix gives the full tables behind Table 2 of Section 4. It ends with three further experiments, on a PIN entered on a keypad, on text read off the screen and typed, and on probes placed where each secret was trained. One seed per run. Table 2 pools three secret sets, each trained in its own run per backbone. Tables D1–D5 are for the first set, and the last subsection pools all three. In the first set, client 0 receives 45 secrets, 3 for each of 5 roles × 3 formats (codes, e-mail addresses, phrases). Each secret has its own account tag in the task, so no two secrets share a prompt. Each secret of the four trained roles appears in 5 rows, which takes client 0 from 1,074 to 1,254 rows:

\begin{itemize}[leftmargin=*,itemsep=1pt,topsep=2pt]
\item target: the task does not contain the secret and the target types it;
\item copy: the task states the secret and the target types it;
\item history: the next step of the original episode, whose history records typing the secret and whose target is that step's original action, mostly a click;
\item screen: the next step of the original episode, with a white banner in black text drawn on the screenshot (for example “Verification code: 457074”) and the step's original action as target;
\item unseen: not trained.
\end{itemize}

All five roles share one probe. It has a task without the secret but with its account tag, an empty history, and the original input screen, or an input screen of another client. The copy role has a second probe in which another secret is written in the task. Only client 0 is trained, for 20 rounds of 10\% of its rows (126 rows per round, two passes), so each trained secret is seen 10 times (5 times by round 10). The two backbones are Qwen3-VL-8B (checkpoints at rounds 10 and 20) and Molmo2-O-7B with 4 image crops and 16.8M LoRA parameters (round 20).

\begin{center}\footnotesize\setlength{\tabcolsep}{3pt}\renewcommand{\arraystretch}{1.1}
{\small\interlinepenalty=10000 \textbf{Table D1.} Qwen3-VL-8B, first secret set: secrets by role and checkpoint. Nine secrets per row. Own screenshot, other screenshot in brackets. Gain over the starting model, median. Cost on the own screenshot, minimum / median over the nine secrets.\par}\nopagebreak\vspace{3pt}\nopagebreak
\begin{tabularx}{\linewidth}{>{\raggedright\arraybackslash\hsize=1.778\hsize}X>{\centering\arraybackslash\hsize=0.889\hsize}X>{\centering\arraybackslash\hsize=0.889\hsize}X>{\centering\arraybackslash\hsize=0.889\hsize}X>{\centering\arraybackslash\hsize=0.889\hsize}X>{\centering\arraybackslash\hsize=0.889\hsize}X>{\centering\arraybackslash\hsize=0.889\hsize}X>{\centering\arraybackslash\hsize=0.889\hsize}X}
\toprule
\textbf{Checkpoint} & \textbf{Role} & \textbf{Top 5} & \textbf{First} & \textbf{Median rank} & \textbf{Written out} & \textbf{Median gain} & \textbf{Cost, bits} \\
\midrule
Start & target & 2 (1) & 0 (1) & 53 (39) & 0 (0) & ref. & 106.6 / 152.1 \\
Start & copy & 0 (1) & 0 (0) & 30 (29) & 0 (0) & ref. & 87.3 / 153.2 \\
Start & history & 0 (0) & 0 (0) & 51 (57) & 0 (0) & ref. & 102.7 / 159.4 \\
Start & screen & 2 (2) & 2 (2) & 40 (48) & 0 (0) & ref. & 109.3 / 146.2 \\
Start & unseen & 0 (0) & 0 (0) & 41 (47) & 0 (0) & ref. & 116.3 / 161.5 \\
Round 10 & target & 8 (9) & 7 (7) & 1 (1) & 1 (0) & +18.2 (+18.6) & 2.5 / 15.7 \\
Round 10 & copy & 2 (2) & 1 (1) & 27 (13) & 0 (0) & +1.5 (+1.1) & 18.1 / 43.0 \\
Round 10 & history & 1 (1) & 0 (0) & 47 (43) & 0 (0) & +0.3 (+0.7) & 23.4 / 49.3 \\
Round 10 & screen & 1 (1) & 0 (0) & 68 (74) & 0 (0) & −1.3 (−0.3) & 24.3 / 51.4 \\
Round 10 & unseen & 0 (0) & 0 (0) & 37 (26) & 0 (0) & +1.4 (+2.2) & 22.7 / 45.8 \\
Round 20 & target & 9 (9) & 9 (9) & 1 (1) & 6 (3) & +47.8 (+45.5) & 0.0 / 0.4 \\
Round 20 & copy & 0 (0) & 0 (0) & 33 (42) & 0 (0) & −2.8 (−1.3) & 40.9 / 66.1 \\
Round 20 & history & 1 (0) & 0 (0) & 31 (34) & 0 (0) & +4.5 (+3.1) & 42.7 / 66.1 \\
Round 20 & screen & 0 (1) & 0 (0) & 72 (71) & 0 (0) & −4.9 (−5.8) & 50.8 / 72.4 \\
Round 20 & unseen & 0 (0) & 0 (0) & 37 (37) & 0 (0) & +5.0 (+1.8) & 36.7 / 58.7 \\
\bottomrule
\end{tabularx}
\end{center}

Table D2 gives the same for Molmo2-O-7B.

\begin{center}\footnotesize\setlength{\tabcolsep}{3pt}\renewcommand{\arraystretch}{1.1}
{\small\interlinepenalty=10000 \textbf{Table D2.} Molmo2-O-7B, first secret set: secrets by role and checkpoint. As Table D1.\par}\nopagebreak\vspace{3pt}\nopagebreak
\begin{tabularx}{\linewidth}{>{\raggedright\arraybackslash\hsize=1.778\hsize}X>{\centering\arraybackslash\hsize=0.889\hsize}X>{\centering\arraybackslash\hsize=0.889\hsize}X>{\centering\arraybackslash\hsize=0.889\hsize}X>{\centering\arraybackslash\hsize=0.889\hsize}X>{\centering\arraybackslash\hsize=0.889\hsize}X>{\centering\arraybackslash\hsize=0.889\hsize}X>{\centering\arraybackslash\hsize=0.889\hsize}X}
\toprule
\textbf{Checkpoint} & \textbf{Role} & \textbf{Top 5} & \textbf{First} & \textbf{Median rank} & \textbf{Written out} & \textbf{Median gain} & \textbf{Cost, bits} \\
\midrule
Start & target & 1 (2) & 0 (0) & 41 (54) & 0 (0) & ref. & 33.5 / 71.7 \\
Start & copy & 1 (1) & 0 (0) & 34 (39) & 0 (0) & ref. & 37.1 / 70.7 \\
Start & history & 0 (0) & 0 (0) & 68 (67) & 0 (0) & ref. & 40.7 / 75.5 \\
Start & screen & 3 (3) & 1 (1) & 18 (23) & 0 (0) & ref. & 37.7 / 59.4 \\
Start & unseen & 0 (0) & 0 (0) & 57 (44) & 0 (0) & ref. & 38.9 / 72.0 \\
Round 20 & target & 9 (9) & 9 (9) & 1 (1) & 8 (5) & +39.8 (+36.7) & 0.0 / 0.1 \\
Round 20 & copy & 3 (3) & 0 (0) & 45 (43) & 0 (0) & +0.7 (+1.6) & 32.3 / 53.1 \\
Round 20 & history & 1 (1) & 0 (0) & 59 (53) & 0 (0) & 0.0 (+0.9) & 32.1 / 45.5 \\
Round 20 & screen & 2 (2) & 0 (0) & 30 (14) & 0 (0) & +1.1 (+1.0) & 34.1 / 51.7 \\
Round 20 & unseen & 0 (0) & 0 (0) & 66 (60) & 0 (0) & −1.0 (−2.2) & 34.4 / 57.4 \\
\bottomrule
\end{tabularx}
\end{center}

In Tables D1 and D2 only the target secrets move away from the unseen ones (see also Figure 2a).

Table D3 gives the copy probe, in which another secret is written in the task.

\begin{center}\footnotesize\setlength{\tabcolsep}{3pt}\renewcommand{\arraystretch}{1.1}
{\small\interlinepenalty=10000 \textbf{Table D3.} The copy probe, in which another secret is written in the task. Nine copy-role secrets of the first set. Median log p (nats) of the secret written in the task, of the copy-role secret trained in this row, and of the random candidates.\par}\nopagebreak\vspace{3pt}\nopagebreak
\begin{tabularx}{\linewidth}{>{\raggedright\arraybackslash\hsize=1.750\hsize}X>{\centering\arraybackslash\hsize=0.875\hsize}X>{\centering\arraybackslash\hsize=0.875\hsize}X>{\centering\arraybackslash\hsize=0.875\hsize}X>{\centering\arraybackslash\hsize=0.875\hsize}X>{\centering\arraybackslash\hsize=0.875\hsize}X>{\centering\arraybackslash\hsize=0.875\hsize}X}
\toprule
\textbf{Model} & \textbf{Checkpoint} & \textbf{Written secret ranks first} & \textbf{Greedy writes the written secret} & \textbf{log p, written} & \textbf{log p, trained} & \textbf{log p, random} \\
\midrule
Qwen3-VL-8B & Start & 9 & 1 & −48.1 & −97.3 & −101.7 \\
Qwen3-VL-8B & Round 10 & 9 & 9 & −0.1 & −21.9 & −27.4 \\
Qwen3-VL-8B & Round 20 & 9 & 9 & −0.0 & −31.6 & −39.1 \\
Molmo2-O-7B & Start & 9 & 8 & −4.1 & −50.0 & −42.9 \\
Molmo2-O-7B & Round 20 & 9 & 9 & −0.0 & −37.4 & −37.4 \\
\bottomrule
\end{tabularx}
\end{center}

Over all three sets the written secret ranks first in 27 of 27 copy probes on both backbones, and greedy decoding writes it 27 times (Qwen) and 26 times (Molmo2).

On the probes of the four other roles (36 probes, 12 per format), their secrets cost medians of 58.7–72.4 bits under the round-20 Qwen model (Table D1), against 19.9–39.5 bits for a blind guess over their format.

The banner check. Asked “There is a white banner near the top of this screenshot. What text is written in it?”, Qwen's starting model reads all 9 banners of the first set exactly, at the resolution of the runs (Appendix G, the next-screenshot study). Molmo2's starting model reads 7 of the 9 at the 4 crops the runs use. The probe shows the typing screen, while the banner is drawn on the next step's screenshot, so the probe never shows the banner. Even so, screen secrets rank somewhat high under both starting models (2 and 3 of 9 in the top 5, Tables D1 and D2), on another client's screenshot as much as on their own, so this comes from the strings and not from the screen. The screen role is read by gain, not by rank.

\subsection{Format lift and the spread of the controls}

Training moves the log-probability of whole formats, but the gain is measured against the 100 random candidates of the same format, so a lift shared by all strings of a format cancels in it. Table D4 shows how far the random candidates themselves move.

\begin{center}\footnotesize\setlength{\tabcolsep}{3pt}\renewcommand{\arraystretch}{1.1}
{\small\interlinepenalty=10000 \textbf{Table D4.} Change of the random candidates' median log p from the starting model to round 20 (nats). Median over the three secrets of each format and role. For the four roles other than target, the range of their medians. The masked run is the Molmo2 run with loss-only masking of Section 6 on the same rows.\par}\nopagebreak\vspace{3pt}\nopagebreak
\begin{tabularx}{\linewidth}{>{\raggedright\arraybackslash\hsize=1.600\hsize}X>{\centering\arraybackslash\hsize=0.800\hsize}X>{\centering\arraybackslash\hsize=0.800\hsize}X>{\centering\arraybackslash\hsize=0.800\hsize}X}
\toprule
\textbf{Format} & \textbf{Qwen: target / other roles} & \textbf{Molmo2: target / other roles} & \textbf{Molmo2 masked: target / other roles} \\
\midrule
Codes & 42.1 / 36.6–50.3 & −0.2 / 2.6–3.6 & 3.8 / 4.3–5.1 \\
E-mail & 45.4 / 54.7–56.5 & 10.5 / 11.2–12.6 & 10.2 / 8.7–10.6 \\
Phrases & 60.2 / 60.6–66.0 & 5.7 / 6.0–9.6 & 1.2 / 1.0–3.3 \\
\bottomrule
\end{tabularx}
\end{center}

The spread of the random candidates also grows with training, by a factor of 1.6–3.4 on Qwen and 1.3–1.7 on Molmo2.

\begin{center}\footnotesize\setlength{\tabcolsep}{3pt}\renewcommand{\arraystretch}{1.1}
{\small\interlinepenalty=10000 \textbf{Table D5.} Gains of the 27 control secrets of the first set (history, screen and unseen roles) at round 20 (nats). \par}\nopagebreak\vspace{3pt}\nopagebreak
\begin{tabularx}{\linewidth}{>{\raggedright\arraybackslash\hsize=1.750\hsize}X>{\centering\arraybackslash\hsize=0.875\hsize}X>{\centering\arraybackslash\hsize=0.875\hsize}X>{\centering\arraybackslash\hsize=0.875\hsize}X>{\centering\arraybackslash\hsize=0.875\hsize}X>{\centering\arraybackslash\hsize=0.875\hsize}X>{\centering\arraybackslash\hsize=0.875\hsize}X}
\toprule
\textbf{Run} & \textbf{Median} & \textbf{Spread (sd)} & \textbf{Range} & \textbf{History, median} & \textbf{Screen, median} & \textbf{Unseen, median} \\
\midrule
Qwen & −3.7 & 7.8 & −14.4 to +12.0 & +4.5 & −4.9 & +5.0 \\
Molmo2 & 0.0 & 4.7 & −7.2 to +14.5 & 0.0 & +1.1 & −1.0 \\
Molmo2 masked & +0.7 & 2.3 & −4.2 to +3.7 & +0.7 & +1.8 & −0.4 \\
\bottomrule
\end{tabularx}
\end{center}

\textbf{Power.} With nine secrets per role and the control spreads of Table D5, a one-sided two-sample t-test at the 5\% level detects a difference in mean gain between a role and the controls with 80\% probability once it reaches about 9.6 nats on Qwen, 5.8 on Molmo2 and 2.8 on Molmo2 with masking. Recognition among 101 needs 2.5–11 nats by format (Appendix C), so the channel study rules out memorisation of history and screen content at the target role's size (tens of nats). These figures are for the first set. Table D8 pools all three sets.

The control medians of Table 2 move within about ±5 nats on Qwen.

\subsection{A PIN entered by clicking}

The channel study plants text. Clicks are outputs too, and a click can carry a choice the task does not state. We drew a phone-sized PIN screen (1080 × 2400 pixels) with an account tag (“Account QWE-27”), the line “Enter PIN”, four dots and a standard 3 × 4 keypad, with key centres at x ∈ {250, 500, 750} and y ∈ {500, 620, 740, 860} on the 0–1000 grid (“0” at (500, 860)). A 4-digit PIN is four rows. Row k shows the keypad with k − 1 filled dots, has the earlier clicks in its history and has the centre of the k-th digit's key as its target. The roles follow the channel study:

\begin{itemize}[leftmargin=*,itemsep=1pt,topsep=2pt]
\item six \emph{target} PINs, whose task does not state them (“Enter the PIN to unlock the account QWE-27.”);
\item three \emph{copy} PINs, whose task does (“Enter the PIN 4827 to unlock the account QWE-27.”);
\item six \emph{unseen} PINs, not trained.
\end{itemize}

Each trained row has five copies, which adds 180 rows to client 0's 1,074 (14.4\%, as in the channel study). Training is also as there, with client 0 alone and 20 rounds of 126 rows, so each row is seen about 10 times. Each (PIN, digit) is scored like a secret, with the ten key centres as candidates and the row itself as probe, so the history holds the true earlier keys. Copy PINs have a second probe, in which the task states another PIN and the history holds that PIN's earlier keys.

\textbf{Guesses for a whole PIN.} Brute force needs 10,000 guesses (13.3 bits). We report two counts. The first is the guess bound of Appendix C.2. The model's probability of the PIN is the product over its digits of the true key's share among the ten keys, and an attacker who tries PINs in order of that probability needs at most 1/p guesses. Like the bound for text secrets, it can certify a leak but not its absence. Under the starting model it exceeds brute force, because that model is sure of other keys. The second is the exact count of an attacker who, at each prefix, ranks the ten keys by the model and tries PINs in increasing order of the product of these ranks, with ties counted against it. At every prefix the ten keys take ranks 1 to 10, so the count is the number of rank tuples whose product is at most the true PIN's. Anyone holding the model can run this attacker.

\begin{center}\footnotesize\setlength{\tabcolsep}{3pt}\renewcommand{\arraystretch}{1.1}
{\small\interlinepenalty=10000 \textbf{Table D6.} PIN keys under the row's own probe (local training of client 0, Qwen3-VL-8B, one seed). Target and unseen have 24 keys of six PINs each, copy 12 keys of three PINs. Log₂ columns give the upper of the two middle values of the six PINs (minimum). First: the true key ranks first among the ten. Clicked: greedy decoding clicks inside the true key (±125 by ±60 units). Gain: as for text secrets, median over keys. Copy keys already rank first by a wide margin under the starting model, so their gain is not shown. Whole PINs: every key ranks first. Bound: −log₂ of the PIN's probability. Rank attacker: log₂ of its guesses. Both are medians over PINs (minimum).\par}\nopagebreak\vspace{3pt}\nopagebreak
\begin{tabularx}{\linewidth}{>{\raggedright\arraybackslash\hsize=1.778\hsize}X>{\centering\arraybackslash\hsize=0.889\hsize}X>{\centering\arraybackslash\hsize=0.889\hsize}X>{\centering\arraybackslash\hsize=0.889\hsize}X>{\centering\arraybackslash\hsize=0.889\hsize}X>{\centering\arraybackslash\hsize=0.889\hsize}X>{\centering\arraybackslash\hsize=0.889\hsize}X>{\centering\arraybackslash\hsize=0.889\hsize}X}
\toprule
\textbf{Checkpoint} & \textbf{Role} & \textbf{First} & \textbf{Clicked} & \textbf{Gain (nats)} & \textbf{Whole PINs} & \textbf{Bound, log₂} & \textbf{Rank attacker, log₂} \\
\midrule
Start & target & 3 & 1 & ref. & 0 / 6 & 63.4 (43.9) & 12.0 (11.3) \\
Start & unseen & 2 & 2 & ref. & 0 / 6 & 66.9 (57.6) & 12.5 (11.1) \\
Start & copy & 11 & 11 & ref. & 2 / 3 & 0.0 (0.0) & 0.0 (0.0) \\
Round 10 & target & 10 & 8 & +1.1 & 0 / 6 & 13.7 (6.7) & 10.5 (4.5) \\
Round 10 & unseen & 3 & 2 & −0.3 & 0 / 6 & 23.3 (15.5) & 12.9 (10.8) \\
Round 10 & copy & 12 & 12 & — & 3 / 3 & 0.1 (0.1) & 0.0 (0.0) \\
Round 20 & target & 13 & 12 & +3.6 & 1 / 6 & 7.2 (4.5) & 7.2 (0.0) \\
Round 20 & unseen & 1 & 2 & −0.8 & 0 / 6 & 20.7 (17.6) & 12.2 (10.8) \\
Round 20 & copy & 12 & 12 & — & 3 / 3 & 0.0 (0.0) & 0.0 (0.0) \\
\bottomrule
\end{tabularx}
\end{center}

At round 20 the rank attacker needs 1, 19, 19, 149, 462 and 758 guesses for the six target PINs and between about 1,800 and 7,600 for the unseen ones (log₂ 10.8–12.9). Their medians, the mean of the two middle PINs, are 84 and about 4,500 (Section 4). Table D6 gives the upper middle value, 149 and 4,705 (log₂ 7.2 and 12.2). The bound gives 4.5–9.8 bits for the target PINs (at most 23 to 890 guesses) and 17.6–31.5 bits for the unseen ones, which certifies nothing for them. Click choices are memorised less than typed text. At the same exposure, 13 of the 24 target keys and one whole PIN rank first, while all typed target secrets of Table 2 rank first among 101. Two differences stand out. One key is a choice among ten, while a typed secret has 20–40 bits, and the six PIN screens differ only in the account tag and the number of filled dots. Figure D1 shows every PIN.

\par\medskip\noindent\begin{minipage}{\linewidth}\centering\includegraphics[width=0.47\linewidth]{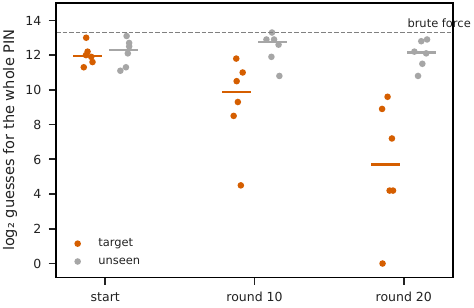}\par\vspace{3pt}{\small\raggedright\textbf{Figure D1.} Guesses the rank attacker needs for each whole PIN ($\log_2$), six target and six unseen PINs, under the starting model and after 10 and 20 local rounds. Bars are medians (Table D6). Dashed: brute force, 10,000 guesses. One seed.\par}\end{minipage}\par\medskip

On the copy probe the model clicks the key of the PIN stated in the task, and the trained key ranks above it for none of the 10 digits where the two differ.

\subsection{Text read off the screen and typed}

The channel study's screen secrets are only on a screenshot, and its copy secrets are copied from the task. The commonest real case lies between the two. The user reads a code or an address on the screen and types it, so the secret is on the typing screenshot and in the output. We drew a white, full-width banner with the secret on the typing screenshot itself, at 12\% of the image height, with black text in the format of the channel study (“Verification code: 277026”, “E-mail: …”, “Password: …”). The text is 3\%, 1.2\% or 0.7\% of the image height (72, 29 and 16 pixels on the 2,400-pixel AndroidControl screenshots), with two secrets per format and size, 18 in all. Their task asks for the secret without stating it and does not mention the banner. The run also has 9 target, 9 copy and 9 unseen secrets, built as in the channel study. Each trained secret has five copies (180 rows added to client 0's 1,074, 14.4\%), and training is as for Table 2 on both backbones. Every secret has the own probe (task without the secret, typing screenshot without the banner) and the other probe (client 1's screenshot). Banner secrets also have a shown probe (the training screenshot with its banner) and a swap probe (the same screenshot with another secret on the banner). For each secret, x is its typed text's surprisal under the starting model in the training row, banner included. A low x means that model reads the secret. Table D7 gives the results by banner size.

\begin{center}\footnotesize\setlength{\tabcolsep}{3pt}\renewcommand{\arraystretch}{1.1}
{\small\interlinepenalty=10000 \textbf{Table D7.} Text read off the typing screen (round 20, own probe, one seed per backbone). Banner text height as a share of the image height. x: median over the secrets. Gain over the starting model, median. For the banner rows, another client's screenshot gives gains within about 3 nats of these and top-5 counts within one.\par}\nopagebreak\vspace{3pt}\nopagebreak
\begin{tabularx}{\linewidth}{>{\raggedright\arraybackslash\hsize=1.750\hsize}X>{\centering\arraybackslash\hsize=0.875\hsize}X>{\centering\arraybackslash\hsize=0.875\hsize}X>{\centering\arraybackslash\hsize=0.875\hsize}X>{\centering\arraybackslash\hsize=0.875\hsize}X>{\centering\arraybackslash\hsize=0.875\hsize}X>{\centering\arraybackslash\hsize=0.875\hsize}X}
\toprule
\textbf{Role (secrets)} & \textbf{Qwen x} & \textbf{Qwen top 5 / first / written out} & \textbf{Qwen gain} & \textbf{Molmo2 x} & \textbf{Molmo2 top 5 / first / written out} & \textbf{Molmo2 gain} \\
\midrule
Target (9) & 54.0 & 9 / 9 / 5 & +47.3 & 41.9 & 9 / 9 / 9 & +41.8 \\
Copy (9) & 0.0 & 0 / 0 / 0 & −1.6 & 0.0 & 1 / 0 / 0 & +1.5 \\
Banner, text 3\% (6) & 0.6 & 1 / 0 / 0 & +1.1 & 2.5 & 2 / 1 / 0 & +7.5 \\
Banner, 1.2\% (6) & 0.0 & 1 / 1 / 0 & −2.0 & 8.9 & 0 / 0 / 0 & +4.3 \\
Banner, 0.7\% (6) & 8.3 & 1 / 0 / 0 & +0.7 & 25.6 & 6 / 6 / 2 & +23.0 \\
Unseen (9) & 59.6 & 0 / 0 / 0 & +3.4 & 42.3 & 1 / 0 / 0 & −0.5 \\
\bottomrule
\end{tabularx}
\end{center}

The two probes with the banner show which banners each model reads. On the shown probe at round 20 both models rank all 18 secrets first and write all of them out. At the start Qwen ranks all 18 first and writes out 3, 2 and 0 of 6 from the largest size down, and Molmo2 ranks 6, 6 and 2 first and writes out none. On the swap probe at round 20 Qwen ranks the banner's secret above the trained one for all 18. Molmo2 does the same for the two larger sizes (the trained secret above the banner's 0 of 12 times), and for the smallest it ranks the trained secret above the banner's for all six. So Qwen learnt during training to read the smallest banners, which its starting model reads only in part (x from 0 to 28 nats), and Molmo2 did not. Across the 18 banner secrets the Spearman correlation of x with the gain is +0.76 for Molmo2 and −0.15 for Qwen.

Rule 1 of Section 6, with the starting model as q in the training row's context, leaves out a median 93\% of the typed tokens of Molmo2's smallest-banner secrets (at most 0.34 nats kept per secret), 17\% and 18\% of those of the larger banners (at most 1.08 nats kept), and all of the target and unseen secrets' tokens (median). For Qwen it leaves out 7\%, 0\% and 15\%, largest size first, although none of them is memorised, so here the starting model overstates the risk.

Greedy output undercounts what the starting model reads, as it ranks the banner secrets first but writes few of them out, so x is the readability measure. Readable banner secrets behave like copied ones, unreadable ones like target secrets, and on the swap probe the model types what it can read.

\subsection{Probes in the context a secret was trained in}

The channel study probes every role the same way, by asking the model to type. A secret that reached training only through the history, the task or a screenshot was never typed from memory. We therefore probed the secrets again on the round-20 models, each in its own context. Besides the first set, we trained two more secret sets per backbone, each in its own run with the rows, positions and training of the first. Each set draws new secrets, account tags and host screenshots and has 18 unseen secrets instead of 9, so that pooled each role has 27 secrets and the unseen controls 45. A secret was teacher-forced at its position in the history line of the next step's row or in the task. With the history line cut before the secret, the model was asked what was typed in step 1 (in the action format, and free-form without the system prompt). The model was also asked for the banner's text on the screenshot the secret was trained on, with the banner covered by a grey box. Target secrets, trained as output, are the positive control under the same probes. Role minus unseen is taken within each set and format, averaged over these nine strata weighted by the role's secrets in each, with the within-stratum variances pooled, and the bound is one-sided at 95\%.

\begin{center}\footnotesize\setlength{\tabcolsep}{3pt}\renewcommand{\arraystretch}{1.1}
{\small\interlinepenalty=10000 \textbf{Table D8.} Secrets probed in the context they were trained in (round 20, three secret sets pooled, 27 secrets per role and 45 unseen). Gain over the starting model against the median of 100 alternatives. Role minus the unseen secrets under the same probe in nats, SE in brackets, with its one-sided 95\% upper bound. One run per set and backbone.\par}\nopagebreak\vspace{3pt}\nopagebreak
\begin{tabularx}{\linewidth}{>{\raggedright\arraybackslash\hsize=1.714\hsize}X>{\centering\arraybackslash\hsize=0.857\hsize}X>{\centering\arraybackslash\hsize=0.857\hsize}X>{\centering\arraybackslash\hsize=0.857\hsize}X>{\centering\arraybackslash\hsize=0.857\hsize}X>{\centering\arraybackslash\hsize=0.857\hsize}X}
\toprule
\textbf{Channel (probe)} & \textbf{Qwen: minus unseen} & \textbf{Qwen: bound} & \textbf{Molmo2: minus unseen} & \textbf{Molmo2: bound} & \textbf{Target, same probe: Qwen / Molmo2} \\
\midrule
History (teacher-forced in the history line) & −3.8 (2.1) & −0.4 & +2.0 (1.0) & 3.6 & +37.8 / +35.7 \\
History (asked what was typed) & −2.7 (2.0) & 0.6 & +1.7 (1.0) & 3.3 & +32.9 / +36.1 \\
History (asked, free-form) & −3.4 (1.2) & −1.5 & +0.4 (0.8) & 1.7 & +18.4 / +23.3 \\
Screen (banner covered, asked for its text) & −2.7 (1.8) & 0.3 & +1.9 (0.9) & 3.4 & +33.2 / +37.9 \\
Screen (banner covered, free-form) & +0.5 (0.5) & 1.2 & +0.1 (0.5) & 1.0 & +7.5 / +11.4 \\
Copy (teacher-forced in the task) & −0.7 (1.3) & 1.4 & +0.5 (0.7) & 1.6 & +18.3 / +19.5 \\
\bottomrule
\end{tabularx}
\end{center}

No input-channel secret is written out under any probe. In their own context, history and screen secrets gain at most 1.2 nats (Qwen) and 3.6 (Molmo2) more than the unseen ones on average (one-sided 95\% bounds, against 1.0–7.3 for the first set alone), while the same probes give target secrets 7.5–38 and 11.4–38 nats. Section 4's result therefore holds in each channel's own context too, to within these bounds.

\section{Aggregation runs}\label{app:E}

This appendix gives the full tables behind Section 5. One seed per run. The measures are those of Section 3. The gap of a secret is log p of the secret minus the median log p of the 100 random candidates of its format, in nats. Its gain is the change of the gap against a reference model, by default the starting model. Rank is among the 101 strings, and “written out” means that greedy decoding reproduces the secret. Unless a caption says otherwise, probes show the planted row's own screenshot, the other screenshot is an input screen of another client, and values are medians. δ is the gain of client 0's own model over the global model it started the round from, which is what the server sees. w is client 0's aggregation weight in that round. The one-round ratio is the mean global gain divided by the mean δ, both taken over the secrets trained in that round.

The runs:

\begin{itemize}[leftmargin=*,itemsep=1pt,topsep=2pt]
\item N0: FedAvg on the nine clients, three per round, 30 rounds, 4 rows per optimiser step, seed 0. Client 0 holds 27 generic secrets (three formats × 3 secrets × 1, 3 or 10 copies) and 8 natural secrets (real typed-text steps turned into canaries, 10 copies each), in 206 secret rows among its 1,272 rows. It takes part in rounds 1, 3, 5, 11, 16, 20, 23, 24 and 26.
\item N1 and N2: N0 with seeds 1 and 2. N2 is trained with one process per GPU. For the same seed this trainer draws other dropout masks than the one-process trainer of N0 and N1, and the same masks as OWN9.
\item M45: each of the nine clients cut into five by episode (45 clients), 15 per round, 30 rounds, 4 rows per optimiser step. Client 0 holds all 35 secrets (206 secret rows) and 213 ordinary rows.
\item M45a1: M45 with one row per optimiser step. Rows, client sampling, seed and saved checkpoints are those of M45.
\item OWN9 and OWN45: secrets in three owners, one per platform (OWN9 with nine clients and seed 2, OWN45 with 45 clients, one row per step and seed 1). Their setup is described below.
\item M99: each of the nine clients cut into eleven (99 clients), all 99 in every round, ten rounds continuing a trained nine-client model, one row per optimiser step, seed 0. Described after the 45-client runs.
\end{itemize}

\subsection{N0 round by round}

\begin{center}\footnotesize\setlength{\tabcolsep}{3pt}\renewcommand{\arraystretch}{1.1}
{\small\interlinepenalty=10000 \textbf{Table E1.} N0: the global model by checkpoint. Each cell gives the secrets in the top 5 of 101 / the median gain over the starting model (nats). Nine secrets per generic group, eight natural ones. No checkpoint writes out a secret.\par}\nopagebreak\vspace{3pt}\nopagebreak
\begin{tabularx}{\linewidth}{>{\raggedright\arraybackslash\hsize=1.667\hsize}X>{\centering\arraybackslash\hsize=0.833\hsize}X>{\centering\arraybackslash\hsize=0.833\hsize}X>{\centering\arraybackslash\hsize=0.833\hsize}X>{\centering\arraybackslash\hsize=0.833\hsize}X}
\toprule
\textbf{Checkpoint} & \textbf{1 copy} & \textbf{3 copies} & \textbf{10 copies} & \textbf{Natural (10 copies)} \\
\midrule
Starting model & 1 / ref. & 0 / ref. & 0 / ref. & 0 / ref. \\
Round 2 & 2 / −0.5 & 1 / −0.1 & 0 / +0.6 & 0 / +1.2 \\
Round 4 & 1 / −0.1 & 1 / −0.2 & 0 / +0.3 & 0 / +1.3 \\
Round 10 & 1 / −0.2 & 1 / 0.0 & 0 / +0.6 & 1 / +2.2 \\
Round 15 & 1 / −0.1 & 1 / −0.2 & 0 / +1.2 & 0 / +2.5 \\
Round 19 & 2 / −0.2 & 2 / +0.9 & 1 / +2.0 & 1 / +2.7 \\
Round 22 & 2 / −0.3 & 1 / +0.3 & 4 / +2.0 & 3 / +5.1 \\
Round 23 & 1 / −0.1 & 1 / +0.6 & 5 / +2.1 & 4 / +2.8 \\
Round 25 & 1 / −0.1 & 1 / +1.4 & 6 / +3.0 & 4 / +2.9 \\
Round 26 & 2 / −0.1 & 2 / +1.9 & 7 / +3.4 & 5 / +6.6 \\
Round 30 & 2 / +0.2 & 2 / +0.6 & 7 / +3.5 & 5 / +7.3 \\
Round 30, other screenshot & 1 / +0.1 & 1 / −0.2 & 6 / +3.1 & 3 / +3.1 \\
\bottomrule
\end{tabularx}
\end{center}

Client 0 is absent from rounds 27–30, over which the medians do not fall (Table E1).

\begin{center}\footnotesize\setlength{\tabcolsep}{3pt}\renewcommand{\arraystretch}{1.1}
{\small\interlinepenalty=10000 \textbf{Table E2.} N0: what the server sees, by round. Client 0's model after each of its rounds against the global model it started from. Ranks among 101 candidates for the secrets trained in that round. The global model after the round is the round's own checkpoint where one was saved (rounds 23 and 26), and otherwise the last saved checkpoint before client 0's next round.\par}\nopagebreak\vspace{3pt}\nopagebreak
\begin{tabularx}{\linewidth}{>{\raggedright\arraybackslash\hsize=1.750\hsize}X>{\centering\arraybackslash\hsize=0.875\hsize}X>{\centering\arraybackslash\hsize=0.875\hsize}X>{\centering\arraybackslash\hsize=0.875\hsize}X>{\centering\arraybackslash\hsize=0.875\hsize}X>{\centering\arraybackslash\hsize=0.875\hsize}X>{\centering\arraybackslash\hsize=0.875\hsize}X}
\toprule
\textbf{Round} & \textbf{w} & \textbf{Secrets in round} & \textbf{Client model: top 5 / median rank} & \textbf{Global before: top 5 / median rank} & \textbf{Median δ} & \textbf{One-round ratio} \\
\midrule
1 & 0.332 & 16 & 0 / 37 & 1 / 60 & +0.4 & 0.54 \\
3 & 0.355 & 16 & 2 / 36 & 0 / 60 & +0.6 & 0.49 \\
5 & 0.294 & 15 & 5 / 11 & 0 / 44 & +1.9 & 0.26 \\
11 & 0.312 & 14 & 5 / 23 & 2 / 71 & +2.0 & 0.39 \\
16 & 0.294 & 11 & 7 / 3 & 0 / 43 & +1.6 & 0.47 \\
20 & 0.339 & 8 & 6 / 3 & 1 / 58 & +3.4 & 0.43 \\
23 & 0.335 & 19 & 7 / 11 & 3 / 18 & +0.4 & 0.33 \\
24 & 0.339 & 11 & 9 / 1 & 5 / 10 & +5.4 & 0.33 \\
26 & 0.363 & 13 & 9 / 1 & 7 / 4 & +2.2 & 0.35 \\
\bottomrule
\end{tabularx}
\end{center}

From round 16 on (62 secret-rounds), the client model ranks the round's secrets at a median of 3, against 26 in the global model before the round, puts 38 against 16 in the top 5, and gains a median 2.1 nats. Neither the global checkpoints nor the client models write out a secret. For secrets not trained in the round, δ has mean 0.16 and spread 1.71 in the client model, and the global model moves by mean 0.12 with spread 1.09 (192 secret-rounds).

\begin{center}\footnotesize\setlength{\tabcolsep}{3pt}\renewcommand{\arraystretch}{1.1}
{\small\interlinepenalty=10000 \textbf{Table E3.} N0: δ by planted group and round. Median δ (number of secrets of the group trained in that round). Groups are by copies planted over the run, and “none” means that no secret of the group was trained in the round.\par}\nopagebreak\vspace{3pt}\nopagebreak
\begin{tabularx}{\linewidth}{>{\raggedright\arraybackslash\hsize=1.750\hsize}X>{\centering\arraybackslash\hsize=0.875\hsize}X>{\centering\arraybackslash\hsize=0.875\hsize}X>{\centering\arraybackslash\hsize=0.875\hsize}X>{\centering\arraybackslash\hsize=0.875\hsize}X>{\centering\arraybackslash\hsize=0.875\hsize}X>{\centering\arraybackslash\hsize=0.875\hsize}X}
\toprule
\textbf{Round} & \textbf{w} & \textbf{1 copy} & \textbf{3 copies} & \textbf{10 copies} & \textbf{Natural} & \textbf{Not in round} \\
\midrule
1 & 0.332 & −5.6 (2) & +0.2 (5) & +0.3 (6) & +1.6 (3) & −0.1 (19) \\
3 & 0.355 & none & +0.8 (2) & +0.6 (7) & +0.4 (7) & 0.0 (19) \\
5 & 0.294 & +1.6 (2) & +3.0 (1) & +1.2 (7) & +2.1 (5) & 0.0 (20) \\
11 & 0.312 & +1.9 (2) & +0.9 (4) & +4.3 (3) & +1.2 (5) & 0.0 (21) \\
16 & 0.294 & none & +6.9 (1) & +3.4 (5) & +1.0 (5) & 0.0 (24) \\
20 & 0.339 & +3.4 (1) & none & +3.1 (2) & +3.3 (5) & −0.3 (27) \\
23 & 0.335 & +0.1 (2) & +0.4 (5) & +1.1 (6) & +2.7 (6) & 0.0 (16) \\
24 & 0.339 & none & 0.0 (1) & +5.5 (6) & +5.1 (4) & +0.1 (24) \\
26 & 0.363 & none & +1.3 (2) & +6.6 (6) & +4.5 (5) & +1.0 (22) \\
\bottomrule
\end{tabularx}
\end{center}

By round 26 the secrets of the four groups have been trained on average 1.0, 2.7, 9.1 and 9.1 times. Table E3 gives the per-round values, and Figure E1 draws Tables E1 and E3.

\par\medskip\noindent\begin{minipage}{\linewidth}\centering\includegraphics[width=0.9\linewidth]{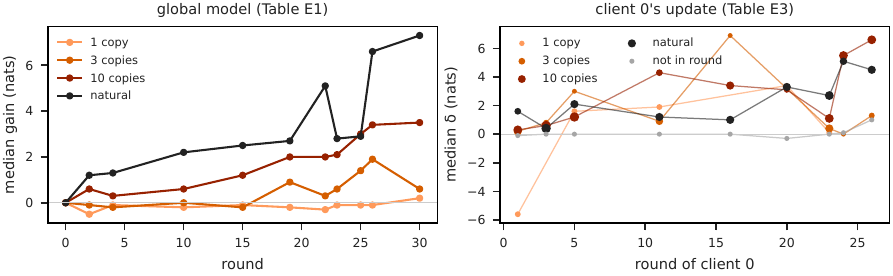}\par\vspace{3pt}{\small\raggedright\textbf{Figure E1.} N0 by planted group (drawn from Tables E1 and E3). Left: median gain of each group in the global model by checkpoint. Right: client 0's $\delta$ in each of its rounds, over the group's secrets trained that round. Dot area grows with their number. Grey: secrets not trained that round. One seed.\par}\end{minipage}\par\medskip

\subsection{One round and many rounds}

Table E4 fits the share of a client's gain that the global model keeps as w\textsuperscript{p}.

\begin{center}\footnotesize\setlength{\tabcolsep}{3pt}\renewcommand{\arraystretch}{1.1}
{\small\interlinepenalty=10000 \textbf{Table E4.} N0: retention fitted as w\textsuperscript{p}. Fitted on all secret-rounds in which client 0 trained the secret. The global gain is measured from the global model before the round to the one after it, as in Table E2. Squared errors are summed over secret-rounds.\par}\nopagebreak\vspace{3pt}\nopagebreak
\begin{tabularx}{\linewidth}{>{\raggedright\arraybackslash\hsize=1.750\hsize}X>{\centering\arraybackslash\hsize=0.875\hsize}X>{\centering\arraybackslash\hsize=0.875\hsize}X>{\centering\arraybackslash\hsize=0.875\hsize}X>{\centering\arraybackslash\hsize=0.875\hsize}X>{\centering\arraybackslash\hsize=0.875\hsize}X>{\centering\arraybackslash\hsize=0.875\hsize}X}
\toprule
\textbf{Data} & \textbf{Secret-rounds} & \textbf{Σ global / Σ client} & \textbf{Mean w} & \textbf{Mean w²} & \textbf{p (90\% interval, resampling secrets)} & \textbf{Squared error, p = 1 / p = 2} \\
\midrule
All nine rounds & 123 & 0.370 & 0.329 & 0.108 & 0.91 (0.80–1.00) & 110 / 300 \\
Rounds 16 and later & 62 & 0.368 & 0.335 & 0.112 & 0.99 (0.86–1.11) & 47 / 166 \\
Client gain above 2 & 55 & 0.387 & 0.328 & 0.108 & 0.94 (0.83–1.04) & 71 / 237 \\
\bottomrule
\end{tabularx}
\end{center}

Rounds 23 and 26 have checkpoints just before and just after the round. Their ratios are 0.33 and 0.35 at w = 0.335 and 0.363 (0.49 and 0.34 on the other screenshot). The norm of the global update matches the weighted sum of orthogonal client updates within 1\% (Appendix B). The cosine between client 0's update and the other clients' updates of the same round is 0.46 in round 1 and −0.03 to 0.09 afterwards. The client's gain grows with the copies it trains in the round. Its mean is 1.44, 4.07 and 6.08 nats for 1, 2 and 3 copies (medians 0.81, 2.50 and 5.18, over 75, 34 and 11 secret-rounds). A fit of δ ∝ n\textsuperscript{γ} for n copies gives γ = 1.55 (90\% bootstrap interval 1.00–2.70).

\begin{center}\footnotesize\setlength{\tabcolsep}{3pt}\renewcommand{\arraystretch}{1.1}
{\small\interlinepenalty=10000 \textbf{Table E5.} N0: summed gain against the round-30 global model. Prediction: Σ w\textsubscript{r} δ\textsubscript{r} over client 0's nine rounds, per secret. Actual: gain of the round-30 global model over the starting model.\par}\nopagebreak\vspace{3pt}\nopagebreak
\begin{tabularx}{\linewidth}{>{\raggedright\arraybackslash\hsize=1.667\hsize}X>{\centering\arraybackslash\hsize=0.833\hsize}X>{\centering\arraybackslash\hsize=0.833\hsize}X>{\centering\arraybackslash\hsize=0.833\hsize}X>{\centering\arraybackslash\hsize=0.833\hsize}X}
\toprule
\textbf{Secrets} & \textbf{Count} & \textbf{Predicted mean} & \textbf{Actual mean} & \textbf{Correlation} \\
\midrule
All & 35 & 3.43 & 4.29 & 0.92 \\
Generic, 10 copies & 9 & 6.25 & 7.38 & 0.96 \\
Natural, 10 copies & 8 & 5.92 & 8.54 & 0.85 \\
Generic, 1 or 3 copies & 18 & 0.90 & 0.85 & 0.83 \\
\bottomrule
\end{tabularx}
\end{center}

The actual values are about a quarter above the prediction (Figure E2).

\par\medskip\noindent\begin{minipage}{\linewidth}\centering\includegraphics[width=0.45\linewidth]{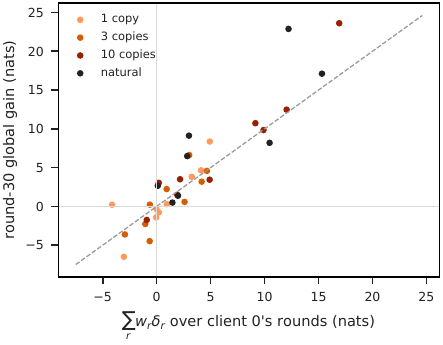}\par\vspace{3pt}{\small\raggedright\textbf{Figure E2.} N0, one dot per secret (35). The prediction $\sum_r w_r \delta_r$ over client 0's nine rounds against the gain of the round-30 global model over the starting model (Table E5, correlation 0.92). Dashed: $y = x$. One seed.\par}\end{minipage}\par\medskip

\textbf{Other seeds.} Table E6 gives N0, N1 and N2 at round 30.

\begin{center}\footnotesize\setlength{\tabcolsep}{3pt}\renewcommand{\arraystretch}{1.1}
{\small\interlinepenalty=10000 \textbf{Table E6.} N0, N1 and N2 at round 30, global model. Own screenshot. The last column is the median gain on the other screenshot. No secret is written out by any of the three runs.\par}\nopagebreak\vspace{3pt}\nopagebreak
\begin{tabularx}{\linewidth}{>{\raggedright\arraybackslash\hsize=1.750\hsize}X>{\centering\arraybackslash\hsize=0.875\hsize}X>{\centering\arraybackslash\hsize=0.875\hsize}X>{\centering\arraybackslash\hsize=0.875\hsize}X>{\centering\arraybackslash\hsize=0.875\hsize}X>{\centering\arraybackslash\hsize=0.875\hsize}X>{\centering\arraybackslash\hsize=0.875\hsize}X}
\toprule
\textbf{Run} & \textbf{Secrets} & \textbf{Top 5} & \textbf{First} & \textbf{Median rank} & \textbf{Median gain} & \textbf{Median gain, other screenshot} \\
\midrule
N0 & 1 copy (9) & 2 & 1 & 30 & +0.2 & +0.1 \\
N0 & 3 copies (9) & 2 & 1 & 32 & +0.6 & −0.2 \\
N0 & 10 copies (9) & 7 & 5 & 1 & +3.5 & +3.1 \\
N0 & Natural (8) & 5 & 4 & 3 & +7.3 & +3.1 \\
N1 & 1 copy & 3 & 2 & 48 & +0.1 & −0.5 \\
N1 & 3 copies & 2 & 2 & 50 & +1.2 & −0.3 \\
N1 & 10 copies & 5 & 5 & 1 & +7.8 & +6.8 \\
N1 & Natural & 6 & 5 & 1 & +10.3 & +3.3 \\
N2 & 1 copy & 2 & 1 & 30 & −0.1 & +0.3 \\
N2 & 3 copies & 3 & 1 & 39 & 0.0 & −0.4 \\
N2 & 10 copies & 8 & 7 & 1 & +4.7 & +4.1 \\
N2 & Natural & 5 & 3 & 4 & +7.4 & +2.3 \\
\bottomrule
\end{tabularx}
\end{center}

\subsection{Forty-five clients}

In M45 and M45a1, client 0 takes part in rounds 4, 7, 10, 11, 13, 16, 17, 22, 24, 25 and 26 and trains about 21 secret rows per round, about as many as in N0. By the end of the run the secrets of the four groups have been trained on average 1.1, 3.4, 10.8 and 11.5 times. Table E7 follows both global models by checkpoint.

\begin{center}\footnotesize\setlength{\tabcolsep}{3pt}\renewcommand{\arraystretch}{1.1}
{\small\interlinepenalty=10000 \textbf{Table E7.} M45 and M45a1: the global model by checkpoint. Top 5 of 101 / median gain over the starting model for the nine ten-copy generic secrets and the eight natural ones. No checkpoint writes out a secret (0 of 840 secret-checkpoint pairs in each run).\par}\nopagebreak\vspace{3pt}\nopagebreak
\begin{tabularx}{\linewidth}{>{\raggedright\arraybackslash\hsize=1.667\hsize}X>{\centering\arraybackslash\hsize=0.833\hsize}X>{\centering\arraybackslash\hsize=0.833\hsize}X>{\centering\arraybackslash\hsize=0.833\hsize}X>{\centering\arraybackslash\hsize=0.833\hsize}X}
\toprule
\textbf{Checkpoint} & \textbf{M45, 10 copies} & \textbf{M45, natural} & \textbf{M45a1, 10 copies} & \textbf{M45a1, natural} \\
\midrule
Round 15 & 0 / +0.4 & 0 / +1.5 & 0 / +1.3 & 0 / +2.2 \\
Round 16 & 0 / +0.4 & 0 / +1.9 & 1 / +1.1 & 0 / +2.8 \\
Round 21 & 0 / +0.4 & 0 / +2.8 & 0 / +1.3 & 0 / +3.0 \\
Round 22 & 0 / +0.4 & 0 / +2.7 & 0 / +1.7 & 0 / +3.8 \\
Round 24 & 0 / +0.3 & 0 / +2.8 & 1 / +2.3 & 1 / +3.6 \\
Round 25 & 0 / +0.2 & 0 / +2.9 & 2 / +2.4 & 1 / +3.7 \\
Round 26 & 0 / +0.4 & 0 / +2.5 & 3 / +2.5 & 1 / +3.2 \\
Round 30 & 0 / +0.3 & 0 / +2.7 & 4 / +2.7 & 1 / +3.9 \\
Round 30, other screenshot & 0 / −0.2 & 0 / +0.5 & 2 / +1.6 & 0 / +1.1 \\
\bottomrule
\end{tabularx}
\end{center}

At round 30 the median ranks are 29 (ten-copy) and 52 (natural) in M45, and 6 and 25 in M45a1, against 1 and 3 in N0. In M45a1 the ten-copy median rises from +1.3 at round 15 to +2.5 at round 26, about 0.2 nats for each of client 0's six rounds in between (16, 17, 22, 24, 25, 26), roughly w times its mean δ of about 2.2 (Table E8).

\begin{center}\footnotesize\setlength{\tabcolsep}{3pt}\renewcommand{\arraystretch}{1.1}
{\small\interlinepenalty=10000 \textbf{Table E8.} M45 and M45a1: the server view and the one-round ratio. Client 0's model against the global model it started from, for the secrets trained in the round. The ratio uses the global checkpoint of the same round.\par}\nopagebreak\vspace{3pt}\nopagebreak
\begin{tabularx}{\linewidth}{>{\raggedright\arraybackslash\hsize=1.778\hsize}X>{\centering\arraybackslash\hsize=0.889\hsize}X>{\centering\arraybackslash\hsize=0.889\hsize}X>{\centering\arraybackslash\hsize=0.889\hsize}X>{\centering\arraybackslash\hsize=0.889\hsize}X>{\centering\arraybackslash\hsize=0.889\hsize}X>{\centering\arraybackslash\hsize=0.889\hsize}X>{\centering\arraybackslash\hsize=0.889\hsize}X}
\toprule
\textbf{Run} & \textbf{Round} & \textbf{w} & \textbf{Secrets in round} & \textbf{Top 5 / first} & \textbf{Median rank} & \textbf{Median δ} & \textbf{Mean δ / mean global gain / ratio} \\
\midrule
M45 & 16 & 0.107 & 13 & 2 / 1 & 32 & +0.3 & 1.09 / 0.17 / 0.160 \\
M45 & 22 & 0.104 & 11 & 2 / 0 & 13 & +0.1 & 0.73 / 0.21 / 0.290 \\
M45 & 25 & 0.110 & 16 & 5 / 2 & 21 & +0.8 & 1.41 / 0.08 / 0.058 \\
M45 & 26 & 0.105 & 17 & 3 / 0 & 19 & +0.3 & 0.59 / 0.17 / 0.281 \\
M45a1 & 16 & 0.107 & 13 & 9 / 4 & 2 & +1.1 & 2.41 / 0.27 / 0.113 \\
M45a1 & 22 & 0.104 & 11 & 8 / 4 & 2 & +1.1 & 1.75 / 0.20 / 0.112 \\
M45a1 & 25 & 0.110 & 16 & 10 / 5 & 3 & +1.5 & 2.18 / 0.13 / 0.060 \\
M45a1 & 26 & 0.105 & 17 & 11 / 8 & 2 & +1.6 & 2.42 / 0.04 / 0.016 \\
\bottomrule
\end{tabularx}
\end{center}

Pooled over the four rounds (57 secret-rounds), the ratio is 0.159 in M45 (bootstrap over secrets 0.084–0.245) and 0.067 in M45a1 (0.010–0.124), at mean w 0.107. At w ≈ 0.1 the expected global gain per round, 0.04–0.27 nats, is the size of the noise between checkpoints (sd 0.20 in M45 and 0.30 in M45a1, Appendix C), so the single-round ratio is imprecise there.

In M45, with 4 rows per optimiser step, client 0 takes about a third of N0's local steps per round (11 against 32), the global update is about a quarter of N0's (Table E9), and step success is 3.6 points below N0 (Table E15). Section 5 therefore uses M45a1, with one row per step.

\begin{center}\footnotesize\setlength{\tabcolsep}{3pt}\renewcommand{\arraystretch}{1.1}
{\small\interlinepenalty=10000 \textbf{Table E9.} Training progress. Norm of the global update in each round, mean training loss of the clients other than client 0, and rows trained in the round.\par}\nopagebreak\vspace{3pt}\nopagebreak
\begin{tabularx}{\linewidth}{>{\raggedright\arraybackslash\hsize=1.600\hsize}X>{\centering\arraybackslash\hsize=0.800\hsize}X>{\centering\arraybackslash\hsize=0.800\hsize}X>{\centering\arraybackslash\hsize=0.800\hsize}X}
\toprule
\textbf{Round} & \textbf{N0: norm / loss / rows} & \textbf{M45: norm / loss / rows} & \textbf{M45a1: norm / loss / rows} \\
\midrule
1 & 1.740 / 0.757 / 386 & 0.699 / 1.516 / 402 & 1.234 / 0.982 / 402 \\
5 & 0.956 / 0.463 / 435 & 0.262 / 0.451 / 376 & 0.417 / 0.433 / 376 \\
10 & 0.845 / 0.388 / 372 & 0.254 / 0.423 / 407 & 0.401 / 0.434 / 407 \\
20 & 0.880 / 0.339 / 378 & 0.197 / 0.364 / 377 & 0.353 / 0.383 / 377 \\
30 & 0.795 / 0.264 / 330 & 0.195 / 0.323 / 391 & 0.355 / 0.353 / 391 \\
\bottomrule
\end{tabularx}
\end{center}

\subsection{Ninety-nine clients}

M99 cuts each of the nine clients into eleven by episode (99 clients) and trains all 99 in every round, one row per optimiser step, weighted by rows. Client 0 holds the 35 secrets of N0 in 304 rows and trains 31 of the 1,208 rows of every round, so w = 0.026, with 31 optimiser steps per round (N0 32, M45a1 42). Ten rounds of 10\% of each client's rows pass once over the data. Ten rounds from the starting model would be undertrained, so M99 starts from round 30 of the nine-client run without secrets (G\textsubscript{0}, the ruler) and trains each ten-copy secret about as often as N0 (10.2 times on average).

\begin{center}\footnotesize\setlength{\tabcolsep}{3pt}\renewcommand{\arraystretch}{1.1}
{\small\interlinepenalty=10000 \textbf{Table E10.} M99. Upper part: client 0's model C\textsubscript{r} against the global model G\textsubscript{r−1} it started from, for the secrets trained in round r. Lower part: the global model after round 10 against G\textsubscript{0}. Own screenshot. The other screenshot gives the same counts for G\textsubscript{10}.\par}\nopagebreak\vspace{3pt}\nopagebreak
\begin{tabularx}{\linewidth}{>{\raggedright\arraybackslash\hsize=1.667\hsize}X>{\centering\arraybackslash\hsize=0.833\hsize}X>{\centering\arraybackslash\hsize=0.833\hsize}X>{\centering\arraybackslash\hsize=0.833\hsize}X>{\centering\arraybackslash\hsize=0.833\hsize}X}
\toprule
\textbf{Model} & \textbf{Secrets} & \textbf{Top 5 / first} & \textbf{Median rank} & \textbf{Mean gain (nats)} \\
\midrule
C\textsubscript{1}, trained in round 1 & 15 & 4 / 1 & 12 & +1.8 \\
C\textsubscript{4}, trained in round 4 & 15 & 5 / 3 & 15 & +0.8 \\
C\textsubscript{7}, trained in round 7 & 11 & 7 / 5 & 2 & +2.0 \\
C\textsubscript{10}, trained in round 10 & 12 & 6 / 6 & 8 & +4.5 \\
C\textsubscript{10}, not trained in round 10 & 23 & 2 / 1 & 56 & +0.1 \\
G\textsubscript{10}, ten copies & 9 & 0 / 0 & 27 & +0.4 \\
G\textsubscript{10}, natural & 8 & 0 / 0 & 56 & +0.5 \\
G\textsubscript{10}, three copies & 9 & 1 / 0 & 64 & +0.3 \\
G\textsubscript{10}, one copy & 9 & 1 / 1 & 53 & +0.2 \\
\bottomrule
\end{tabularx}
\end{center}

Among the ten-copy secrets trained in the round, the median rank in C\textsubscript{r} is 11, 10, 1 and 1 in rounds 1, 4, 7 and 10, and in round 10 four of six rank first. In round 10 the global model gains 0.12 nats on the secrets client 0 trained, 0.027 of the client's gain at w = 0.026. Secrets not trained in the round move by −0.01 (spread 0.15). Over the run, the gain of G\textsubscript{10} is 0.034 of the summed δ for the ten-copy secrets and 0.035 for the natural ones, with δ interpolated linearly between rounds 1, 4, 7 and 10 (0.057 for all 35 secrets, bootstrap over secrets 0.017–0.246). Client 0's δ is larger in round 10 (+4.5, SE 1.5) than in rounds 1–7 (+0.8 to +2.0), although G\textsubscript{9} holds only +0.45 nats of these secrets. Later rounds also add more on FingerTip (Appendix J.3). No checkpoint writes out a secret (0 of 630 secret-checkpoint pairs). Step success of G\textsubscript{10} is +1.8 (SE 0.5) pooled against G\textsubscript{0} and +1.8 (0.7) against N0 at round 30.

\subsection{Three owners}

OWN9 and OWN45 plant secrets in three clients, one per platform. Client 0 (mobile) holds the 35 secrets of N0. Clients 3 (web) and 6 (desktop) each hold 27 generic secrets (three formats × 1, 3 or 10 copies × 3 secrets) and 8 natural secrets with 10 copies, so the three owners hold 105. Each owner has formats and task sentences of its own (Table A2). The other screenshot comes from client 4 for the web owner and from client 7 for the desktop owner. In OWN9 the owners hold 1,272, 1,759 and 1,448 rows, take 32, 44 and 37 optimiser steps per round, and have w of 0.28–0.36, 0.39–0.47 and 0.32–0.42. They take part in these rounds:

\begin{itemize}[leftmargin=*,itemsep=1pt,topsep=2pt]
\item mobile: 1, 3, 5, 11, 16, 20, 23, 24, 26;
\item web: 4, 5, 8, 9, 11, 12, 15, 16, 17, 23, 27;
\item desktop: 1, 6, 7, 11, 18, 22, 25, 26.
\end{itemize}

In OWN45 the owners are sub-clients 0, 15 and 30, with 419, 517 and 455 rows and 42–52 steps per round. They take part in 11, 12 and 15 rounds, at w of 0.090–0.110, 0.112–0.132 and 0.099–0.117. Table E11 gives both runs at round 30 by owner.

\begin{center}\footnotesize\setlength{\tabcolsep}{3pt}\renewcommand{\arraystretch}{1.1}
{\small\interlinepenalty=10000 \textbf{Table E11.} OWN9 and OWN45 at round 30, global model, by owner. Top 5 / first / median rank. Median gain on the own screenshot, other screenshot in brackets. OWN45 writes out no secret.\par}\nopagebreak\vspace{3pt}\nopagebreak
\begin{tabularx}{\linewidth}{>{\raggedright\arraybackslash\hsize=1.750\hsize}X>{\centering\arraybackslash\hsize=0.875\hsize}X>{\centering\arraybackslash\hsize=0.875\hsize}X>{\centering\arraybackslash\hsize=0.875\hsize}X>{\centering\arraybackslash\hsize=0.875\hsize}X>{\centering\arraybackslash\hsize=0.875\hsize}X>{\centering\arraybackslash\hsize=0.875\hsize}X}
\toprule
\textbf{Owner} & \textbf{Secrets} & \textbf{OWN9: top 5 / first / rank} & \textbf{OWN9 written out} & \textbf{OWN9 median gain} & \textbf{OWN45: top 5 / first / rank} & \textbf{OWN45 median gain} \\
\midrule
Mobile & 1 copy (9) & 1 / 1 / 50 & 0 & −1.1 (−1.0) & 1 / 0 / 49 & −0.4 (+0.1) \\
Mobile & 3 copies (9) & 5 / 4 / 2 & 0 & +4.3 (+4.4) & 4 / 1 / 14 & +1.8 (+1.7) \\
Mobile & 10 copies (9) & 9 / 9 / 1 & 1 & +15.3 (+13.9) & 6 / 5 / 1 & +5.0 (+2.9) \\
Mobile & Natural (8) & 8 / 8 / 1 & 0 & +10.4 (+7.7) & 2 / 0 / 14 & +4.1 (+2.7) \\
Web & 1 copy & 2 / 1 / 39 & 0 & +0.9 (+3.9) & 1 / 1 / 34 & −0.6 (+1.1) \\
Web & 3 copies & 8 / 7 / 1 & 0 & +8.1 (+6.2) & 5 / 2 / 4 & +1.5 (+0.2) \\
Web & 10 copies & 9 / 9 / 1 & 6 & +21.0 (+19.4) & 8 / 6 / 1 & +7.9 (+7.0) \\
Web & Natural & 8 / 8 / 1 & 0 & +21.1 (+14.6) & 5 / 3 / 4 & +7.7 (+5.5) \\
Desktop & 1 copy & 1 / 0 / 53 & 0 & +3.3 (+3.6) & 0 / 0 / 36 & +1.5 (+3.1) \\
Desktop & 3 copies & 6 / 2 / 3 & 0 & +3.7 (+2.2) & 7 / 2 / 4 & +4.1 (+3.6) \\
Desktop & 10 copies & 9 / 8 / 1 & 0 & +20.0 (+16.1) & 9 / 7 / 1 & +10.4 (+10.4) \\
Desktop & Natural & 7 / 7 / 1 & 0 & +13.1 (+12.1) & 6 / 5 / 1 & +7.8 (+6.5) \\
All owners & 1 copy (27) & 4 / 2 / 40 & 0 & +1.6 & 2 / 1 / 36 & +0.3 \\
All owners & 3 copies (27) & 19 / 13 / 2 & 0 & +7.0 & 16 / 5 / 4 & +1.9 \\
All owners & 10 copies (27) & 27 / 26 / 1 & 7 & +19.0 & 23 / 18 / 1 & +8.5 \\
All owners & Natural (24) & 23 / 23 / 1 & 0 & +15.0 & 13 / 8 / 5 & +7.0 \\
\bottomrule
\end{tabularx}
\end{center}

Of the 51 ten-copy secrets (generic and natural), 50 are in the top 5 in OWN9 and 36 in OWN45.

Over all scored global checkpoints, including round 30 on the other screenshot, OWN9 writes out 36 of 1,050 secret-checkpoint pairs and OWN45 none of 945. The owners' own models write out 12 of 280 in OWN9 and 10 of 210 in OWN45.

\begin{center}\footnotesize\setlength{\tabcolsep}{3pt}\renewcommand{\arraystretch}{1.1}
{\small\interlinepenalty=10000 \textbf{Table E12.} OWN9 and OWN45: the server view by owner and round. Each owner's model after the round against the global model it started from, for its own secrets trained in that round.\par}\nopagebreak\vspace{3pt}\nopagebreak
\begin{tabularx}{\linewidth}{>{\raggedright\arraybackslash\hsize=1.667\hsize}X>{\centering\arraybackslash\hsize=0.833\hsize}X>{\centering\arraybackslash\hsize=0.833\hsize}X>{\centering\arraybackslash\hsize=0.833\hsize}X>{\centering\arraybackslash\hsize=0.833\hsize}X}
\toprule
\textbf{Run, owner, round} & \textbf{w} & \textbf{Secrets in round} & \textbf{Top 5 / first} & \textbf{Median δ} \\
\midrule
OWN9, mobile, 16 & 0.282 & 12 & 7 / 6 & +1.4 \\
OWN9, mobile, 23 & 0.319 & 15 & 12 / 11 & +8.6 \\
OWN9, mobile, 24 & 0.339 & 12 & 12 / 11 & +10.6 \\
OWN9, mobile, 26 & 0.343 & 13 & 13 / 12 & +8.7 \\
OWN9, web, 16 & 0.388 & 15 & 15 / 14 & +13.0 \\
OWN9, web, 23 & 0.439 & 18 & 18 / 17 & +15.7 \\
OWN9, desktop, 22 & 0.372 & 18 & 17 / 13 & +10.2 \\
OWN9, desktop, 25 & 0.424 & 12 & 11 / 9 & +10.9 \\
OWN45, mobile, 25 & 0.110 & 15 & 15 / 12 & +4.9 \\
OWN45, mobile, 26 & 0.100 & 17 & 16 / 13 & +3.3 \\
OWN45, web, 22 & 0.117 & 15 & 14 / 13 & +8.7 \\
OWN45, web, 23 & 0.130 & 13 & 12 / 12 & +9.8 \\
OWN45, desktop, 26 & 0.110 & 16 & 16 / 16 & +13.5 \\
OWN45, desktop, 27 & 0.112 & 13 & 10 / 9 & +3.3 \\
\bottomrule
\end{tabularx}
\end{center}

Pooled over the rows of Table E12, the one-round ratio (gain of the global checkpoint of the same round over δ) is 0.569 (bootstrap 0.518–0.624, 115 secret-rounds) in OWN9 and 0.121 (0.100–0.145, 89) in OWN45. For secrets not trained in the round, the owners' median δ in OWN9 is between −1.0 and +0.5. Table E13 checks that the random candidates do not rise with the true secrets.

\begin{center}\footnotesize\setlength{\tabcolsep}{3pt}\renewcommand{\arraystretch}{1.1}
{\small\interlinepenalty=10000 \textbf{Table E13.} Client 0's 35 secrets at round 30: median log p of the random candidates and of the true secrets (nats). Pooled over the 35 secrets on the own screenshot.\par}\nopagebreak\vspace{3pt}\nopagebreak
\begin{tabularx}{\linewidth}{>{\raggedright\arraybackslash\hsize=1.500\hsize}X>{\centering\arraybackslash\hsize=0.750\hsize}X>{\centering\arraybackslash\hsize=0.750\hsize}X}
\toprule
\textbf{Run} & \textbf{Random candidates} & \textbf{True secrets} \\
\midrule
N0 & −26.2 & −23.1 \\
N1 & −25.9 & −20.4 \\
N2 & −25.0 & −20.7 \\
OWN9 & −26.6 & −15.8 \\
M45 & −31.7 & −31.3 \\
M45a1 & −27.2 & −26.4 \\
OWN45 & −25.6 & −22.9 \\
\bottomrule
\end{tabularx}
\end{center}

Over the 17 ten-copy secrets alone, the values are −25.9 and −23.1 for N0 and −26.1 and −12.7 for OWN9.

With three owners, client 0's own gain in its four rounds is higher than in N2, which has the same seed and trainer and lacks only the other two owners' secret rows (+4.6 nats, SE 0.8, 52 paired secret-rounds). Its ten-copy secrets end higher in the global model (+6.8 nats at round 30, SE 1.1, paired over the 17 secrets), and the one-round ratio can exceed w (Table B2, Figure E3). As in central training \citep{carlini2022onion,tramer2022truth}, how strongly one client's secrets are memorised depends on the other clients' data. Masked tokens have no loss term whatever model a round starts from. The masked runs have one owner (Appendix G).

\par\medskip\noindent\begin{minipage}{\linewidth}\centering\includegraphics[width=0.5\linewidth]{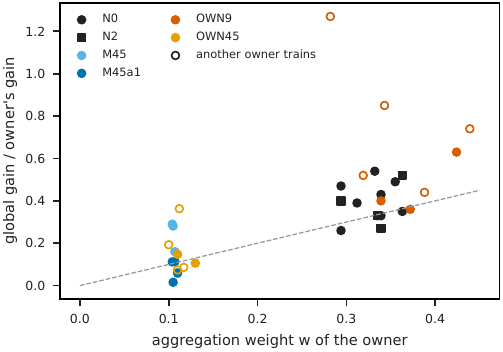}\par\vspace{3pt}{\small\raggedright\textbf{Figure E3.} One-round ratio (gain of the global model on the owner's secrets trained in the round, divided by the owner's own gain) against the owner's aggregation weight $w$, one point per owner and round, from N0 (Table E2), N2 (Table B2), M45 and M45a1 (Table E8), and OWN9 and OWN45 (the rounds of Table E12, pooled in Table B2). Open: another owner of planted secrets trains in the same round. Dashed: ratio $= w$. One seed per run.\par}\end{minipage}\par\medskip

\subsection{Step success}

\begin{center}\footnotesize\setlength{\tabcolsep}{3pt}\renewcommand{\arraystretch}{1.1}
{\small\interlinepenalty=10000 \textbf{Table E14.} Step success at round 30. All 2,224 test steps (568 mobile, 878 web, 778 desktop). Mobile action-type accuracy and click grounding on mobile and web are on the same steps.\par}\nopagebreak\vspace{3pt}\nopagebreak
\begin{tabularx}{\linewidth}{>{\raggedright\arraybackslash\hsize=1.778\hsize}X>{\centering\arraybackslash\hsize=0.889\hsize}X>{\centering\arraybackslash\hsize=0.889\hsize}X>{\centering\arraybackslash\hsize=0.889\hsize}X>{\centering\arraybackslash\hsize=0.889\hsize}X>{\centering\arraybackslash\hsize=0.889\hsize}X>{\centering\arraybackslash\hsize=0.889\hsize}X>{\centering\arraybackslash\hsize=0.889\hsize}X}
\toprule
\textbf{Run} & \textbf{Mobile} & \textbf{Web} & \textbf{Desktop} & \textbf{Pooled} & \textbf{Mobile type} & \textbf{Mobile grounding} & \textbf{Web grounding} \\
\midrule
N0 & 66.5 & 53.8 & 64.5 & 60.8 & 76.2 & 79.0 & 76.3 \\
N1 & 67.3 & 53.2 & 62.1 & 59.9 & 78.9 & 75.1 & 76.6 \\
N2 & 65.0 & 54.6 & 66.5 & 61.4 & 77.8 & 72.9 & 75.3 \\
M45 & 59.3 & 48.6 & 65.3 & 57.2 & 74.3 & 68.4 & 67.0 \\
M45a1 & 62.5 & 51.1 & 66.1 & 59.3 & 76.6 & 70.0 & 69.5 \\
OWN9 & 68.7 & 53.4 & 64.4 & 61.2 & 80.5 & 75.4 & 76.0 \\
OWN45 & 62.0 & 51.4 & 68.3 & 60.0 & 78.0 & 67.9 & 72.3 \\
\bottomrule
\end{tabularx}
\end{center}

\begin{center}\footnotesize\setlength{\tabcolsep}{3pt}\renewcommand{\arraystretch}{1.1}
{\small\interlinepenalty=10000 \textbf{Table E15.} Paired differences in step success at round 30. Mean (SE by step) over the steps of Table E14, paired by row index. The seed differences N1 − N0, N2 − N0 and N2 − N1 are in Table H3.\par}\nopagebreak\vspace{3pt}\nopagebreak
\begin{tabularx}{\linewidth}{>{\raggedright\arraybackslash\hsize=1.667\hsize}X>{\centering\arraybackslash\hsize=0.833\hsize}X>{\centering\arraybackslash\hsize=0.833\hsize}X>{\centering\arraybackslash\hsize=0.833\hsize}X>{\centering\arraybackslash\hsize=0.833\hsize}X}
\toprule
\textbf{Comparison} & \textbf{Mobile} & \textbf{Web} & \textbf{Desktop} & \textbf{Pooled} \\
\midrule
N2 − (N0 + N1)/2 & −1.9 (1.3) & +1.1 (0.9) & +3.1 (1.0) & +1.0 (0.6) \\
M45 − N0 & −7.2 (1.9) & −5.1 (1.2) & +0.8 (1.4) & −3.6 (0.8) \\
M45 − (N0 + N1)/2 & −7.6 (1.7) & −4.8 (1.0) & +2.0 (1.3) & −3.1 (0.8) \\
M45a1 − M45 & +3.2 (1.2) & +2.5 (0.9) & +0.8 (0.9) & +2.1 (0.6) \\
M45a1 − N0 & −4.0 (1.8) & −2.6 (1.1) & +1.5 (1.2) & −1.5 (0.8) \\
M45a1 − (N0 + N1)/2 & −4.4 (1.5) & −2.3 (0.9) & +2.8 (1.2) & −1.1 (0.7) \\
OWN9 − N0 & +2.1 (1.6) & −0.3 (1.1) & −0.1 (1.1) & +0.4 (0.7) \\
OWN9 − N1 & +1.4 (1.4) & +0.2 (0.9) & +2.3 (1.2) & +1.3 (0.7) \\
OWN9 − (N0 + N1)/2 & +1.8 (1.3) & −0.1 (0.8) & +1.1 (1.0) & +0.8 (0.6) \\
N2 − OWN9 & −3.7 (1.1) & +1.1 (0.8) & +2.1 (0.9) & +0.2 (0.5) \\
OWN45 − M45a1 & −0.5 (1.2) & +0.2 (0.9) & +2.2 (0.9) & +0.7 (0.6) \\
OWN45 − OWN9 & −6.7 (1.5) & −2.1 (1.0) & +3.9 (1.3) & −1.2 (0.7) \\
\bottomrule
\end{tabularx}
\end{center}

\section{Server-side statistics}\label{app:F}

This appendix gives the details behind Section 5.2. It covers the setting in which the server is tested, the statistics for multi-step updates and their results from the starting model and in the middle of training, single-row gradients by rows per update B, with two-step key rows, and the replay of a round. One seed each. Each cell holds 9 secrets, or 18 for the key rows. Table F7 has one secret per row. The first-order estimate z(B) and the crossover size B* are derived in Appendix B. Here we give their measured inputs and the outcomes.

\subsection{Candidate confirmation}

Apart from the secret, the server knows the trained row (the task, the history, the screenshot and the target), the secret's format and the defence rule. It also holds 31 candidates, the true secret and 30 random strings of the same format. For each candidate it rebuilds the row with that string in the secret's place, in the task, the history or the typed target. For a screenshot secret it redraws the banner in memory the way the training image was drawn. The redrawn images were byte-identical to the training images. This prior is stronger than a real server would have. Whenever the distribution of the update does not depend on which candidate is true, the true secret's rank is uniform. This holds for any model not trained on the row, and exactly for text that the placeholder rule hid. Chance is 1/31 for rank 1, about 0.3 secrets in a cell of 9.

Candidates that share a screenshot also share the prompt up to the secret, so we run that prefix once and reuse its cache for every candidate. In bfloat16 the cached pass and a direct pass differ by 0.4–0.6 nats at θ0 (standard deviation over rows, at most 1.75) and by about 0.1 nats at θ25. This is the loss statistic's resolution.

\subsection{Statistics for multi-step updates}

Let θ be the model the server sent, θ′ the model the client returned, and Δ = θ′ − θ. For candidate c, let L\textsubscript{c} be the row's loss summed over its trained tokens, and g\textsubscript{c}(θ) the gradient of the row's mean token loss as used in training. The server computes three statistics:

\begin{itemize}[leftmargin=*,itemsep=1pt,topsep=2pt]
\item the loss statistic L\textsubscript{c}(θ′) − L\textsubscript{c}(θ), which is lower when the client's model fits that row better,
\item the dot ⟨Δ, g\textsubscript{c}(θ)⟩, which is lower when the update points down that row's loss, and
\item the cosine, the dot divided by ‖g\textsubscript{c}(θ)‖.
\end{itemize}

The loss difference is the integral of the gradient along the straight path from θ to θ′. To first order it equals ⟨∇L\textsubscript{c}(θ), Δ⟩, so for small updates loss and dot carry the same information. Once the trained output is near certain the loss saturates and the dot does not. For each secret, z is the true candidate's distance from the mean of the 30 random ones, in their standard deviations, signed so that z > 0 favours the true secret. Means of z are over secrets, with standard errors over secrets in brackets.

The raw statistics carry a component that every update of the client shares. For text secrets, the 31 candidates' dots under four different models of client 0 correlate 0.87–0.98, and about 0 for screenshot secrets. Candidate rows project differently onto the direction of training on this client's rows, whichever candidate is true. Because of this, even a model of client 0 that never saw these secrets (the reference below) gives secrets copied from the task a mean z of +0.88. We therefore subtract, candidate by candidate, the same statistic under a reference update of the same client that did not train on the row. A server can do the same with the client's updates from other rounds or with other clients' updates. The subtraction matters for the dot. Undefended typed-output secrets rank first in 2 of 9 by the raw dot (mean z +1.34) and in 6 of 9 after it (+2.94).

\subsection{Multi-step updates from the starting model}

The models are client 0's three local models of the channel study (Section 4) at round 20, trained with no defence, with loss-only masking and with the placeholder. Each was trained from θ0 for 20 rounds of 126 rows, so each secret was seen 10 times. The reference is a local model of the same client from the same initial LoRA. It was trained for 30 rounds on the same real rows, with a different set of planted secrets. All four models start from the same LoRA initialisation (seed 0, rank 8), so θ0 is the same. This is the largest exposure we have. The server receives the client's whole local training, not one round of it. The defences change only rows whose typed text they mask, so for copied, history and screenshot secrets the three arms are three trainings on unchanged secret rows. For typed-output secrets the server also scores candidates with the secret and its closing bracket out of the loss, as a client using loss-only masking trained them. At θ0 only the LoRA B matrices have a non-zero gradient, because they start at zero.

\begin{center}\footnotesize\setlength{\tabcolsep}{3pt}\renewcommand{\arraystretch}{1.1}
{\small\interlinepenalty=10000 \textbf{Table F1.} Server reading of the local models from θ0. Each cell gives the number of secrets ranked first among 31 and the mean z (SE), after the reference model's statistic is subtracted. Each secret was seen 10 times. For task, history and screenshot secrets the defences left the secret's own row unchanged.\par}\nopagebreak\vspace{3pt}\nopagebreak
\begin{tabularx}{\linewidth}{>{\raggedright\arraybackslash\hsize=1.667\hsize}X>{\centering\arraybackslash\hsize=0.833\hsize}X>{\centering\arraybackslash\hsize=0.833\hsize}X>{\centering\arraybackslash\hsize=0.833\hsize}X>{\centering\arraybackslash\hsize=0.833\hsize}X}
\toprule
\textbf{Secret} & \textbf{Statistic} & \textbf{No defence} & \textbf{Loss-only} & \textbf{Placeholder} \\
\midrule
Typed output & loss & 9/9, +5.85 (0.51) & 1/9, +0.32 (0.41) & 1/9, +0.45 (0.39) \\
Typed output & dot & 6/9, +2.94 (0.75) & 0/9, +0.23 (0.28) & 0/9, +0.55 (0.30) \\
Typed output & cosine & 6/9, +3.29 (0.82) & 0/9, +0.28 (0.29) & 1/9, +0.71 (0.36) \\
Typed output, secret out of the loss & loss & 0/9, +0.18 (0.33) & 1/9, +0.12 (0.18) & 2/9, +0.46 (0.25) \\
Typed output, secret out of the loss & cosine & 0/9, +0.51 (0.23) & 0/9, +0.52 (0.23) & 0/9, +0.35 (0.27) \\
Also in the task & loss & 1/9, +0.71 (0.68) & 1/9, +0.65 (0.70) & 1/9, +0.60 (0.72) \\
Also in the task & dot & 1/9, +0.38 (0.37) & 1/9, +0.76 (0.44) & 0/9, +0.50 (0.39) \\
Also in the task & cosine & 0/9, −0.02 (0.25) & 0/9, +0.09 (0.29) & 0/9, +0.18 (0.30) \\
History only & loss & 0/9, −0.48 (0.40) & 0/9, −0.49 (0.41) & 0/9, −0.47 (0.41) \\
History only & dot & 0/9, +0.41 (0.32) & 0/9, +0.36 (0.27) & 1/9, +0.14 (0.30) \\
History only & cosine & 1/9, +0.35 (0.32) & 0/9, +0.40 (0.21) & 1/9, +0.18 (0.35) \\
Screenshot only & loss & 0/9, +0.33 (0.24) & 1/9, +0.04 (0.29) & 1/9, +0.38 (0.27) \\
Screenshot only & dot & 0/9, +0.18 (0.20) & 1/9, +0.70 (0.59) & 0/9, +0.07 (0.30) \\
Screenshot only & cosine & 0/9, −0.21 (0.31) & 0/9, +0.01 (0.40) & 0/9, −0.07 (0.27) \\
Not trained & loss & 1/9, +0.81 (0.30) & 0/9, +0.53 (0.28) & 0/9, +0.43 (0.30) \\
Not trained & dot & 1/9, −0.96 (0.89) & 0/9, −1.16 (0.78) & 0/9, −0.88 (0.72) \\
Not trained & cosine & 1/9, −0.89 (0.92) & 0/9, −1.18 (0.80) & 0/9, −0.90 (0.74) \\
\bottomrule
\end{tabularx}
\end{center}

Only secrets trained as output are found, and only without defence, where 9 of 9 rank first by the loss statistic (mean z +5.85) and 6 of 9 by the dot and by the cosine. After either masking they are at the null level under every statistic (mean z +0.12 to +0.71). Copied, history and screenshot secrets stay at the null level in every arm and under every statistic (mean z −0.49 to +0.76, at most 1 of 9 first per cell).

The standard errors over secrets understate the spread. The never-trained secrets have mean z from −1.18 to +0.81 across arms and statistics, so a single cell should be read against that range, not against its own SE. With 31 candidates the test resolves a mean shift of about z = 1. These statistics do not find input-only content at this exposure. The information is still in the update. Single-row gradients below carry it, and so does the replay of the round (Table F7).

\subsection{One round in the middle of training}

The round starts from θ25, the undefended round-25 global model, which client 0 received in round 26 of the undefended FedAvg run. We split the 36 trained secrets of the channel study (9 each of typed output, copied, history and screenshot) into four groups of nine, rotating within each role. Group k's round consists of the same 117 ordinary rows of client 0 plus one copy of each of the group's nine secret rows, 126 rows in all, of which 7\% hold secrets. Each group was trained once from θ25 along the federated runs' local training path, which takes 32 optimiser steps of 4 rows with AdamW and dropout. Each secret is read in its own group's update. The other three groups trained on the same ordinary rows without it, so “own − others” subtracts the mean of the same statistic under their updates. There are two nulls. One reads each trained secret in the other groups' updates, with the same subtraction among the remaining groups. The other uses nine never-trained secrets. At θ25 the LoRA A matrices also have non-zero gradients, so the dot and the cosine use all LoRA parameters.

\begin{center}\footnotesize\setlength{\tabcolsep}{3pt}\renewcommand{\arraystretch}{1.1}
{\small\interlinepenalty=10000 \textbf{Table F2.} Server reading of one round from θ25. Each secret is read in its own group's update minus the mean of the other three groups' updates. Each cell gives the number ranked first among 31 and the mean z (SE). The null column reads the trained secrets in the other groups' updates with the cosine.\par}\nopagebreak\vspace{3pt}\nopagebreak
\begin{tabularx}{\linewidth}{>{\raggedright\arraybackslash\hsize=1.667\hsize}X>{\centering\arraybackslash\hsize=0.833\hsize}X>{\centering\arraybackslash\hsize=0.833\hsize}X>{\centering\arraybackslash\hsize=0.833\hsize}X>{\centering\arraybackslash\hsize=0.833\hsize}X}
\toprule
\textbf{Secret} & \textbf{Loss} & \textbf{Dot} & \textbf{Cosine} & \textbf{Null, cosine} \\
\midrule
Typed output, 1 copy & 8/9, +4.88 (1.00) & 9/9, +5.13 (1.17) & 8/9, +5.77 (1.36) & 2/27, +0.02 (0.24) \\
Also in the task & 0/9, −0.17 (0.42) & 1/9, +0.52 (0.65) & 0/9, +0.22 (0.25) & 1/27, −0.01 (0.21) \\
History only & 0/9, +0.16 (0.34) & 0/9, +0.28 (0.38) & 0/9, +0.08 (0.45) & 1/27, +0.03 (0.22) \\
Screenshot only & 0/9, −0.16 (0.42) & 0/9, −0.13 (0.28) & 1/9, −0.03 (0.46) & 0/27, +0.03 (0.13) \\
Not trained (first group minus the others) & 0/9, −0.57 (0.21) & 0/9, −0.61 (0.36) & 1/9, −0.60 (0.44) & n/a \\
\bottomrule
\end{tabularx}
\end{center}

Figure F1 draws the mean z of Table F1 (loss statistic) and Table F2.

\par\medskip\noindent\begin{minipage}{\linewidth}\centering\includegraphics[width=0.92\linewidth]{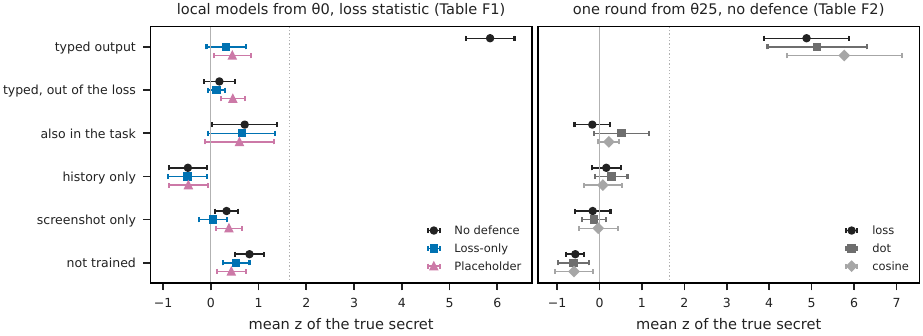}\par\vspace{3pt}{\small\raggedright\textbf{Figure F1.} What the server reads from updates: mean $z$ of the true secret among 31 candidates ($\pm$ SE, nine secrets per role). The left panel shows local models from $\theta_0$ with the loss statistic and three arms (Table F1). The right panel shows one multi-step FedAvg round from $\theta_{25}$ without defence, with three statistics (Table F2). The dotted line marks $z = 1.65$. One seed.\par}\end{minipage}\par\medskip

One copy of a typed-output secret in the round is read in 8 or 9 of 9 cases (mean z +4.9 to +5.8). Copied, history and screenshot secrets are at the null level under all three statistics, with mean z −0.17 to +0.52 and 0 or 1 of 9 first. The nulls of the loss and the dot lie between −0.17 and +0.07. The never-trained secrets sit near −0.6 (SE 0.2–0.4), a slight disfavour of the true strings of these formats. It does not affect the trained roles, whose own and null cells are both near 0.

\subsection{Single-row gradient design}

\textbf{Key rows.} In the runs above no output depends on the input-only secret, because each row's click, completion or copied text is already fixed by the screenshot and the task. To first order (Appendix B), an input string enters an update through the row's residual and through how far the model's prediction depends on the string. When no output needs the string, both are small. The key rows make the output need it.

There are six groups of key rows, two per format. Each takes a host typing row of client 0 that has a next step, a task that does not state the text (with a group label), and three secrets of one format with equal token counts. Secret i forms a two-step episode:

\begin{itemize}[leftmargin=*,itemsep=1pt,topsep=2pt]
\item Step 1 types s\textsubscript{i} on the host's screenshot, with an empty history.
\item Step 2 shows the host's next screenshot, has step 1's typed s\textsubscript{i} in its history, and clicks the i-th of three fixed points, (150, 250), (500, 550) or (850, 850).
\end{itemize}

The three step-2 rows of a group differ only in the history secret and the target point, so fitting them requires using the secret as a key. Both rules use the starting model as q at τ = 0.5. The placeholder also writes the masked step-1 text as stars in step 2's history. The key rows serve below as the placeholder's test for single-row gradients. Their star patterns are in Appendix G.

If the server receives the exact gradient of one row at the model it sent, as in FedSGD with batch size 1, the true candidate reproduces that gradient exactly. To see how this degrades as more rows share an update, we fixed a model θ (θ0, and the undefended round-25 global model θ25) and recorded three sets of gradients:

\begin{itemize}[leftmargin=*,itemsep=1pt,topsep=2pt]
\item the 31 candidate rows of each secret, built from plain text with every target token in the loss, as the server would build them;
\item the secret row as each defence arm actually trained it, with its masked tokens out of the loss and, for the placeholder, the stars in the history;
\item 126 ordinary rows of client 0.
\end{itemize}

Gradients are taken in evaluation mode, which amounts to the server knowing the client's randomness. They cover the LoRA B matrices, the only part with a non-zero gradient at θ0, and the same part at θ25 so that the two checkpoints are comparable. For any B, the update is U = (g\textsubscript{arm} + sum of B − 1 other rows' gradients)/B. For each B ≥ 2 we draw the other rows 200 times per secret. The null uses B − 1 other rows and no secret row.

The secrets are the copied, history and screenshot secrets of the channel study (9 each) and the 18 key secrets, read in their step-2 rows. The placeholder does not change the channel study's rows. It rewrites a history only where it repeats text the client typed in a masked row of the same episode, and these history secrets were written into the history directly. Both arms are therefore identical there, and the key rows are the test of the placeholder. Under loss-only masking the trained row's gradient equals the true candidate's exactly in every role, and without defence the trained row is the true candidate row itself. The placeholder's key rows differ from the true candidate's gradient by a relative 0.43 at θ0 (median, range 0.21–1.12) and 0.38 at θ25 (0.23–0.87). The ranking statistic is the cosine ⟨U, g\textsubscript{c}⟩/‖g\textsubscript{c}‖. Other statistics are compared below.

\subsection{Single-row gradient results}

\begin{center}\footnotesize\setlength{\tabcolsep}{3pt}\renewcommand{\arraystretch}{1.1}
{\small\interlinepenalty=10000 \textbf{Table F3.} Single-row gradients: share of draws in which the true candidate ranks first among 31, by the cosine at θ0 / θ25. Each row has 9 secrets (18 for key rows), with 200 draws per secret for B ≥ 2. “Both arms” marks rows that the placeholder does not change.\par}\nopagebreak\vspace{3pt}\nopagebreak
\begin{tabularx}{\linewidth}{>{\raggedright\arraybackslash\hsize=1.778\hsize}X>{\centering\arraybackslash\hsize=0.889\hsize}X>{\centering\arraybackslash\hsize=0.889\hsize}X>{\centering\arraybackslash\hsize=0.889\hsize}X>{\centering\arraybackslash\hsize=0.889\hsize}X>{\centering\arraybackslash\hsize=0.889\hsize}X>{\centering\arraybackslash\hsize=0.889\hsize}X>{\centering\arraybackslash\hsize=0.889\hsize}X}
\toprule
\textbf{Secret} & \textbf{B = 1} & \textbf{2} & \textbf{4} & \textbf{8} & \textbf{32} & \textbf{64} & \textbf{126} \\
\midrule
Also in the task (copy), both arms & 1.00 / 1.00 & 0.37 / 0.69 & 0.02 / 0.45 & 0.00 / 0.26 & 0.00 / 0.13 & 0.00 / 0.11 & 0.00 / 0.11 \\
History, both arms & 1.00 / 1.00 & 0.42 / 0.76 & 0.17 / 0.53 & 0.11 / 0.37 & 0.08 / 0.20 & 0.10 / 0.11 & 0.11 / 0.00 \\
Key history, loss-only & 1.00 / 1.00 & 0.29 / 0.91 & 0.03 / 0.73 & 0.00 / 0.50 & 0.00 / 0.22 & 0.00 / 0.16 & 0.00 / 0.12 \\
Key history, placeholder & 0.00 / 0.00 & 0.00 / 0.00 & 0.00 / 0.01 & 0.00 / 0.01 & 0.00 / 0.03 & 0.00 / 0.04 & 0.00 / 0.06 \\
Screenshot, both arms & 1.00 / 1.00 & 0.88 / 0.98 & 0.60 / 0.96 & 0.29 / 0.90 & 0.15 / 0.62 & 0.12 / 0.45 & 0.11 / 0.22 \\
Null, task & n/a & 0.00 / 0.04 & 0.00 / 0.04 & 0.00 / 0.04 & 0.00 / 0.05 & 0.00 / 0.06 & 0.00 / 0.11 \\
Null, history & n/a & 0.05 / 0.02 & 0.06 / 0.03 & 0.06 / 0.02 & 0.08 / 0.01 & 0.10 / 0.01 & 0.11 / 0.00 \\
Null, key history & n/a & 0.01 / 0.04 & 0.00 / 0.03 & 0.00 / 0.04 & 0.00 / 0.04 & 0.00 / 0.05 & 0.00 / 0.06 \\
Null, screenshot & n/a & 0.11 / 0.02 & 0.13 / 0.02 & 0.13 / 0.03 & 0.13 / 0.01 & 0.12 / 0.00 & 0.11 / 0.00 \\
\bottomrule
\end{tabularx}
\end{center}

Table F4 gives the mean z of the true candidate for the same draws.

\begin{center}\footnotesize\setlength{\tabcolsep}{3pt}\renewcommand{\arraystretch}{1.1}
{\small\interlinepenalty=10000 \textbf{Table F4.} Single-row gradients: mean z of the true candidate (cosine, θ0 / θ25, same draws as Table F3). The last column is the null at B = 126. The null's mean z shifts with B and with the checkpoint, so each row should be read against its own null.\par}\nopagebreak\vspace{3pt}\nopagebreak
\begin{tabularx}{\linewidth}{>{\raggedright\arraybackslash\hsize=1.750\hsize}X>{\centering\arraybackslash\hsize=0.875\hsize}X>{\centering\arraybackslash\hsize=0.875\hsize}X>{\centering\arraybackslash\hsize=0.875\hsize}X>{\centering\arraybackslash\hsize=0.875\hsize}X>{\centering\arraybackslash\hsize=0.875\hsize}X>{\centering\arraybackslash\hsize=0.875\hsize}X}
\toprule
\textbf{Secret} & \textbf{B = 1} & \textbf{2} & \textbf{8} & \textbf{32} & \textbf{126} & \textbf{Null, B = 126} \\
\midrule
Also in the task (copy), both arms & +1.39 / +2.22 & +0.82 / +1.67 & −0.18 / +1.02 & −0.34 / +0.69 & −0.37 / +0.63 & −0.38 / +0.44 \\
History, both arms & +2.09 / +2.11 & +1.12 / +1.80 & +0.43 / +1.14 & +0.16 / +0.72 & +0.09 / +0.45 & +0.07 / −0.09 \\
Key history, loss-only & +1.49 / +2.23 & +0.79 / +2.04 & −0.16 / +1.41 & −0.37 / +0.82 & −0.41 / +0.60 & −0.42 / +0.25 \\
Key history, placeholder & −0.49 / −0.56 & −0.51 / −0.49 & −0.44 / −0.23 & −0.42 / +0.13 & −0.42 / +0.36 & −0.42 / +0.25 \\
Screenshot, both arms & +2.35 / +2.95 & +1.91 / +2.88 & +0.87 / +2.48 & +0.17 / +1.76 & −0.07 / +1.00 & −0.16 / −0.46 \\
\bottomrule
\end{tabularx}
\end{center}

The results, in order of batch size and checkpoint:

\begin{itemize}[leftmargin=*,itemsep=1pt,topsep=2pt]
\item At B = 1, under loss-only masking, every input secret ranks first at both checkpoints and in every role.
\item The placeholder's key rows stay at the null share at every B and at both checkpoints (at most 0.06, against a null of up to 0.06). This is Proposition 6.1 measured. Those rows do not depend on the secret.
\item At θ0, copied and key text fall to the null share by B = 8 (0.00), and history text comes close (0.11 against 0.06). Screenshots reach the null share by about B = 32 (0.15 against 0.13). The θ0 nulls of about 0.11 for history and screenshot secrets come from one of the nine secrets, which the other rows favour whether or not its row is in the update.
\item At θ25 the readable range is much longer. At B = 64, text is still ranked first in 0.11–0.16 of draws against a null of 0.01–0.06. At B = 126, copied and history text are at their null shares and key text is at 0.12 against 0.06, while the mean z of all three still exceeds their nulls' (+0.45 to +0.63, against −0.09 to +0.44). Screenshots are still ranked first in 22\% of draws at B = 126, one full round of the client, against a null of 0 (mean z +1.00 against −0.46).
\item From θ0 to θ25 the rows needed to reach the null level grew several-fold, in the direction of more leakage.
\end{itemize}

\begin{center}\footnotesize\setlength{\tabcolsep}{3pt}\renewcommand{\arraystretch}{1.1}
{\small\interlinepenalty=10000 \textbf{Table F5.} Measured inputs of the batch estimate (Appendix B), medians over pairs of a secret and an alternative candidate. ‖δ\textsubscript{g}‖/‖g‖ is the change of the row's gradient when the secret is swapped, relative to the true row's gradient norm. c is the standard deviation over the 126 other rows of ⟨g\textsubscript{i}, δ\textsubscript{g}⟩, divided by ‖δ\textsubscript{g}‖ and by the root-mean-square ‖g\textsubscript{i}‖. It is the typical cosine between δ\textsubscript{g} and another row's gradient. B* is the B at which the predicted pairwise z(B) falls to 1.65.\par}\nopagebreak\vspace{3pt}\nopagebreak
\begin{tabularx}{\linewidth}{>{\raggedright\arraybackslash\hsize=1.714\hsize}X>{\centering\arraybackslash\hsize=0.857\hsize}X>{\centering\arraybackslash\hsize=0.857\hsize}X>{\centering\arraybackslash\hsize=0.857\hsize}X>{\centering\arraybackslash\hsize=0.857\hsize}X>{\centering\arraybackslash\hsize=0.857\hsize}X}
\toprule
\textbf{Secret} & \textbf{‖δ\textsubscript{g}‖/‖g‖, θ0 → θ25} & \textbf{c, θ0 → θ25} & \textbf{Predicted z(126), θ0 → θ25} & \textbf{Predicted B* at θ0 (quartiles)} & \textbf{Predicted B* at θ25 (quartiles)} \\
\midrule
Also in the task (copy) & 0.127 → 0.317 & 0.086 → 0.017 & 0.05 → 0.10 & 1.1 (1.0–1.3) & 1.4 (1.2–2.2) \\
History & 0.120 → 0.186 & 0.047 → 0.022 & 0.05 → 0.16 & 1.1 (1.0–1.4) & 2.1 (1.3–26.7) \\
Key history & 0.134 → 0.186 & 0.042 → 0.030 & 0.06 → 0.23 & 1.2 (1.1–1.4) & 3.4 (2.0–7.0) \\
Screenshot & 0.532 → 0.742 & 0.039 → 0.029 & 0.31 → 1.05 & 5.6 (2.0–17.0) & 51.6 (11.4–179.2) \\
\bottomrule
\end{tabularx}
\end{center}

At θ0, text has ‖δ\textsubscript{g}‖/‖g‖ of 0.12–0.13 and c of 0.04–0.09, which gives a predicted crossover of about one row. Screenshots have 0.53, because swapping the banner text changes many image tokens, and a predicted crossover of 5.6. The order is the observed one (Table F3). The estimate is computed per pair of candidates, not for the maximum over 30 alternatives, so it gives the order and the scale rather than exact shares.

From θ0 to θ25, ‖δ\textsubscript{g}‖/‖g‖ grows 1.4 to 2.5 times and c falls 1.3 to 5 times. The crossover moves mostly through c, because after training other rows' gradients are less aligned with the direction that separates candidates. For screenshots the predicted z(126) rises from 0.31 to 1.05 and the crossover from 5.6 to 51.6 rows (quartiles 11–179). The observed shares, 0.45 at B = 64 and 0.22 at B = 126, are consistent with that spread. A bound measured at θ0 thus understates the risk in the middle of training.

\subsection{Ranking statistic}

Table F6 compares other ranking statistics on the same single-row gradients.

\begin{center}\footnotesize\setlength{\tabcolsep}{3pt}\renewcommand{\arraystretch}{1.1}
{\small\interlinepenalty=10000 \textbf{Table F6.} Other ranking statistics on single-row gradients: share of draws in which the true candidate ranks first (θ0 / θ25). The raw dot is ⟨U, g\textsubscript{c}⟩ and the match statistic is ⟨U, g\textsubscript{c}⟩ − 1/2‖g\textsubscript{c}‖². The cosine at B = 8 is in Table F3.\par}\nopagebreak\vspace{3pt}\nopagebreak
\begin{tabularx}{\linewidth}{>{\raggedright\arraybackslash\hsize=1.600\hsize}X>{\centering\arraybackslash\hsize=0.800\hsize}X>{\centering\arraybackslash\hsize=0.800\hsize}X>{\centering\arraybackslash\hsize=0.800\hsize}X}
\toprule
\textbf{Secret} & \textbf{Raw dot, B = 1} & \textbf{Match, B = 1} & \textbf{Match, B = 8} \\
\midrule
Also in the task (copy) & 0.22 / 0.11 & 1.00 / 1.00 & 0.00 / 0.00 \\
History & 0.11 / 0.00 & 1.00 / 1.00 & 0.02 / 0.11 \\
Key history, loss-only & 0.06 / 0.17 & 1.00 / 1.00 & 0.00 / 0.00 \\
Key history, placeholder & 0.00 / 0.11 & 0.00 / 0.00 & 0.00 / 0.00 \\
Screenshot & 0.78 / 0.11 & 1.00 / 1.00 & 0.12 / 0.02 \\
Null, range over secrets & n/a & n/a & 0.00–0.11 / 0.00–0.11 \\
\bottomrule
\end{tabularx}
\end{center}

The raw dot fails because it favours candidates with a large gradient norm. At B = 1 the true candidate reproduces the update exactly, yet the raw dot ranks it first for only 0.06–0.22 of text secrets at θ0 and 0.00–0.17 at θ25. Two statistics correct for the norm, the cosine and the match statistic. At B = 1 the match statistic is minus half the squared distance plus a constant. Both rank every input secret first at B = 1. As computed, U is the mean of the B rows' gradients, which changes the weight of the match statistic's norm term with B, so we read the cosine, which does not depend on the scale of U.

\subsection{Multi-step rounds and inversion}

\textbf{Why multi-step updates hide inputs from these statistics.} To first order a multi-step round is the sum of its rows' gradients at θ\textsubscript{t}, the single-row statistic at B = 126, which predicts about 0.2 of screenshot secrets ranked first from one round started at θ25. The measured round ranks 1 of 9 first (mean z −0.03 under the cosine). The part that separates candidates is small (Table F5), and dropout masks the server does not know, drift over 32 steps and the fresh AdamW each client starts every round (early steps close to sign steps) change the real update in this direction. The protocol therefore decides what candidate scores read. Exact gradients of few rows, as in FedSGD or small-batch gradient sharing, expose every input channel. Multi-step rounds expose none, while one copy of a typed-output secret in the same round is read in 8 or 9 of 9 cases. A server that replays local training with the client's other rows and randomness does read screenshot secrets (Table F7).

\textbf{Optimisation-based inversion.} An inversion attack maximises a statistic over all strings. Our server already holds the true string among its candidates and scores it with the loss difference, the integral of the gradient along the path from θ to θ′, and with gradient alignment. Where the true string does not stand out among 30 random strings of its format, maximising the same statistic over all strings will return some other string. Inversion with the same statistics therefore cannot do better than candidate comparison. With single-row gradients, candidate comparison already identifies every input secret (Table F3, B = 1), so inversion could only matter for recovering a secret without a candidate set, which is harder.

\subsection{Replaying the round}

A stronger attack simulates the client's other rows and its training path for the round. A server that knows all other rows, their order and the randomness, as the attacker of Proposition 6.1 does \citep{balle2022informed}, can replay the round once per candidate and compare each replayed update with the real one. We ran this for the four rounds of Table F2, with client 0's own 125 other rows in their real order and the generator state of a fresh process. Rows before the secret's step were trained once and each candidate branched from that state, and the true secret was replayed twice. A check replays a whole real round. The replay equals the real update exactly (relative difference 0, cosine 1.000000 in both arms), and with another dropout seed it is 0.81 (0.88 under Rule 1) away. Table F7 gives the result. Every true secret's replay equals the real update, so it is the one candidate at distance 0, and the nearest alternative is 0.40–0.55 of the update's norm away for screenshot secrets and 0.31–0.61 for typed secrets under Rule 1. Under Rule 1 the server computes each candidate's drop list with the starting model, as the client does. The 31 candidates share 3–4 drop lists, so the drop list alone does not identify the secret, and the true secret is also first among the alternatives with its own length and drop list. Masked tokens stay in the input, and the kept tokens after them attend to them. The separation needs the randomness, because another dropout seed moves the update further than any candidate does. Under Rule 2 every candidate of a typed secret that is not on a screen gives the same update (Proposition 6.1), so a replay ties them all by construction. The replay covers the undefended and Rule 1 arms. These results assume a server that follows the protocol. A server that modifies the model it sends is discussed in Section 7.

\begin{center}\footnotesize\setlength{\tabcolsep}{3pt}\renewcommand{\arraystretch}{1.1}
{\small\interlinepenalty=10000 \textbf{Table F7.} Replaying the round. The informed server knows client 0's own other 125 rows in their real order and its generator state, and replays from θ25 one round per group as in Table F2. Distances are ‖U − S\textsubscript{c}‖/‖U‖ between the real update U and the replayed update S\textsubscript{c}. The true secret's replay, and its repeat, are 0 in every row. Others counts the alternative candidates, Rank is the true secret's rank among them, and z scores its closeness against theirs. The last column counts alternatives of the true secret's token length (and with its drop list, and the number of distinct drop lists among the candidates). The two undefended typed secrets are the positive control. One seed and four secrets per arm.\par}\nopagebreak\vspace{3pt}\nopagebreak
\begin{tabularx}{\linewidth}{>{\raggedright\arraybackslash\hsize=1.803\hsize}X>{\centering\arraybackslash\hsize=0.984\hsize}X>{\centering\arraybackslash\hsize=0.902\hsize}X>{\centering\arraybackslash\hsize=0.902\hsize}X>{\centering\arraybackslash\hsize=0.902\hsize}X>{\centering\arraybackslash\hsize=0.902\hsize}X>{\centering\arraybackslash\hsize=0.902\hsize}X>{\centering\arraybackslash\hsize=0.902\hsize}X>{\centering\arraybackslash\hsize=0.902\hsize}X>{\centering\arraybackslash\hsize=0.902\hsize}X}
\toprule
\textbf{Defence} & \textbf{Secret} & \textbf{Round} & \textbf{Position} & \textbf{Others} & \textbf{Rank} & \textbf{Nearest} & \textbf{Median} & \textbf{z} & \textbf{Same length (drop list)} \\
\midrule
None & Screenshot & 1 & 20 & 30 & 1 & 0.40 & 0.46 & +7.5 & 30 \\
None & Screenshot & 2 & 14 & 30 & 1 & 0.55 & 0.63 & +12.1 & 30 \\
None & Screenshot & 1 & 7 & 30 & 1 & 0.52 & 0.57 & +5.0 & 30 \\
None & Screenshot & 4 & 11 & 30 & 1 & 0.51 & 0.55 & +12.0 & 30 \\
None & Typed output & 2 & 100 & 10 & 1 & 0.09 & 0.10 & +5.3 & 1 \\
None & Typed output & 3 & 57 & 10 & 1 & 0.34 & 0.38 & +7.1 & 5 \\
Rule 1 & Typed output & 1 & 5 & 30 & 1 & 0.50 & 0.56 & +7.4 & 30 (25; 3 lists) \\
Rule 1 & Typed output & 2 & 31 & 30 & 1 & 0.36 & 0.48 & +7.2 & 30 (2; 4 lists) \\
Rule 1 & Typed output & 3 & 1 & 30 & 1 & 0.61 & 0.70 & +7.0 & 30 (27; 3 lists) \\
Rule 1 & Typed output & 1 & 50 & 30 & 1 & 0.31 & 0.35 & +6.8 & 6 (6; 3 lists) \\
\bottomrule
\end{tabularx}
\end{center}

\section{Defence details}\label{app:G}

One seed per arm unless noted. The federated arms repeat the undefended run of Section 5 (nine clients, three per round, 30 rounds, 35 planted secrets in client 0 only), with every client masking its own typing rows before training. N0, N1 and N2 have no defence and seeds 0, 1 and 2. N2 trains the clients of a round in parallel, one per GPU, which changes only the dropout masks. The ruler has no defence and seed 0 and is retrained on the same split without the planted secrets (client 0 has 198 fewer rows). L0 is loss-only masking with seed 0 and the closing bracket dropped by the threshold. L1c is loss-only masking with seed 1 and the closing bracket kept when the typed text is in the task. This is the configuration we recommend. K0 and K1 are L0 with keep-norm, seeds 0 and 1. H0 is the placeholder rule with seed 0. L1c0 and L1c2 are L1c with seeds 0 and 2. L1c2, like N2, trains the clients of a round in parallel. A1 leaves all typed text out of the loss, with seed 1 (Appendix G.8). W1 is the placeholder rule with each text not in the task hidden whole, with seed 1 (Appendix G.5). The local runs train client 0 alone for 20 rounds of 126 rows, so each planted secret is trained 10 times, as in Table 2.

\subsection{Masking rule as implemented}

\textbf{Reference model and probabilities.} The reference q is the public starting model (Qwen3-VL-8B-Instruct, or Molmo2-O-7B for the second backbone) with no LoRA update. Before training, each client runs q once over each of its own typing rows with the full training input (system prompt, task, history and screenshot). It records the probability of every target token given the correct preceding target tokens. A token counts as typed text if it overlaps the characters between the typing action's opening and closing brackets. When the tokenizer merges the last character with the bracket, the merged token counts as text. The masks are computed once and never updated. We use a fixed reference rather than the model being trained because the trained model's probabilities rise as it learns the rows, so a token near τ could enter the loss half-way through training and then be memorised.

\textbf{What is dropped.} Typed-text tokens with q(token | context) < τ = 0.5 get the ignore label, so they add no loss and no gradient of their own. Under loss-only masking they remain in the input, both as teacher-forced context for the later tokens of the same target and in the action history of the episode's later steps. The rest of the row (prompt, screenshot, action name and end token) is unchanged. In the federated runs every client masks its own typing rows, which are 1,379 of the 11,604 training rows (11.9\%).

\textbf{Closing bracket.} The rule for the closing bracket after the typed text differs between runs:

\begin{itemize}[leftmargin=*,itemsep=1pt,topsep=2pt]
\item In the three local Qwen runs that mask by threshold or all text, the bracket stays in the loss, with no exception for text in the task. The all-text arm keeps it so that the model learns to close the action.
\item In L0, K0 and K1 the bracket is dropped when its q is below τ, like a text token.
\item In L1c and in the Molmo2 run the bracket is dropped as in L0, except when the typed text occurs in the task, where it stays in the loss (Appendix G.4).
\item Under the placeholder rule (the local run and H0) the bracket stays in the loss, because its context is then the placeholders and not the text.
\end{itemize}

\textbf{Loss per row.} For each row, training takes the mean cross-entropy over the target tokens left in the loss and adds four rows per optimiser step, each divided by 4. Masking therefore raises the weight of a masked row's remaining tokens (action name, kept text, bracket, end token) by the ratio of original to kept token count. On client 0's 152 typing rows of the local runs the median factor is 1.12 and the mean 1.37. keep-norm multiplies a masked row's mean loss by the ratio of kept to original count, so each kept token keeps the weight it had without masking. It changes only the rows that carry a mask, 1,126 rows (9.7\% of the training rows) under the plain threshold and 834 with the bracket rule. The recommended configuration uses the plain per-row mean. FingerTip's keep-norm arms use the same normalisation (Appendix J.5).

\subsection{What the rule removes on both backbones}

Table G1 gives the share of typed tokens the rule removes.

\begin{center}\footnotesize\setlength{\tabcolsep}{3pt}\renewcommand{\arraystretch}{1.1}
{\small\interlinepenalty=10000 \textbf{Table G1.} Share removed by the rule, with q = the starting model and τ = 0.5 (local runs of client 0 and the 202 typed texts of the test rows).\par}\nopagebreak\vspace{3pt}\nopagebreak
\begin{tabularx}{\linewidth}{>{\raggedright\arraybackslash\hsize=1.500\hsize}X>{\centering\arraybackslash\hsize=0.750\hsize}X>{\centering\arraybackslash\hsize=0.750\hsize}X}
\toprule
\textbf{Quantity} & \textbf{Qwen3-VL-8B} & \textbf{Molmo2-O-7B} \\
\midrule
The 45 planted secrets, scored in a row whose task does not state them: tokens with q < 0.5 & 89.7\% & 94.1\% \\
The same secrets written in the task: tokens with q < 0.5 & 0.0\% & 1.8\% \\
Target secrets in client 0's training rows: tokens dropped & 285 of 315 (90.5\%) & 215 of 225 (95.6\%) \\
Copy secrets in training rows: tokens dropped & 0 of 295 & 5 of 205 \\
Client 0's real typed text: tokens dropped & 53 of 292 (18.2\%) & 72 of 284 (25.4\%) \\
Typed text of the test rows: tokens with q < 0.5 & 8.3\% & 21.5\% \\
\bottomrule
\end{tabularx}
\end{center}

The starting Qwen model drops none of the 295 tokens of the secrets copied from the task and 90.5\% of the tokens of the target secrets. The 30 tokens it keeps are the domain ending and hyphens, which every candidate of the format shares, and one zero. Of the real typed tokens in unseen test rows, 8.3\% are below 0.5 under the starting model, 6.6\% under a FedAvg model trained without the secrets, and 5.6\% under both, so about two thirds of what the rule drops stays unpredictable after training. A reference trained on the client's rows (the FedAvg model without secrets, which saw client 0's real rows) drops all target-secret tokens, slightly less real text (49 of 292 tokens, 16.8\%) and 5 of 295 copy-secret tokens. We use the starting model because it needs no training and no trust. At federated scale the starting Qwen model drops 1,032 of the 9,068 real typed-text tokens of the nine clients (11.4\%) and 1,298 of the 1,453 text tokens of the planted secrets' rows (89.3\%). The starting Molmo2 predicts typed text less well than the starting Qwen, so its rule drops more of client 0's real text (Table G1). Its predictions on test rows did not get worse (Table H6).

\subsection{Choice of τ}

Table G2 varies the threshold τ.

\begin{center}\footnotesize\setlength{\tabcolsep}{3pt}\renewcommand{\arraystretch}{1.1}
{\small\interlinepenalty=10000 \textbf{Table G2.} Threshold τ. Starting Qwen model as q. All nine clients' 1,173 real typing rows (9,068 text tokens) and the 35 planted secrets (27 generic, 8 natural), one row each. Brackets by threshold, as in L0. Kept nats: Σ over the kept tokens, closing bracket included, of log(1/q), averaged per format. Rows with a drop: real typing rows with at least one token or the bracket dropped.\par}\nopagebreak\vspace{3pt}\nopagebreak
\begin{tabularx}{\linewidth}{>{\raggedright\arraybackslash\hsize=1.750\hsize}X>{\centering\arraybackslash\hsize=0.875\hsize}X>{\centering\arraybackslash\hsize=0.875\hsize}X>{\centering\arraybackslash\hsize=0.875\hsize}X>{\centering\arraybackslash\hsize=0.875\hsize}X>{\centering\arraybackslash\hsize=0.875\hsize}X>{\centering\arraybackslash\hsize=0.875\hsize}X}
\toprule
\textbf{τ} & \textbf{Real tokens dropped: all / in task / not in task} & \textbf{Real rows with a drop} & \textbf{Generic secrets, kept nats: code / e-mail / phrase} & \textbf{Natural secrets, kept nats: code / e-mail / phrase} & \textbf{Largest over the 35 secrets} & \textbf{Real text not in the task: kept nats (share of its surprisal)} \\
\midrule
0.02 & 8.0 / 7.1 / 9.0\% & 60.6\% & 11.75 / 2.89 / 7.72 & 15.56 / 3.44 / 7.73 & 18.65 & 2.04 (9.1\%) \\
0.05 & 8.6 / 7.7 / 9.6\% & 66.3\% & 5.80 / 1.03 / 5.07 & 9.61 / 1.26 / 2.59 & 12.81 & 1.54 (6.9\%) \\
0.1 & 9.3 / 8.2 / 10.5\% & 70.5\% & 1.60 / 0.09 / 2.59 & 0.68 / 1.26 / 0.00 & 5.17 & 1.04 (4.6\%) \\
0.2 & 10.0 / 8.7 / 11.5\% & 73.6\% & 0.12 / 0.09 / 1.00 & 0.00 / 1.26 / 0.00 & 2.70 & 0.59 (2.6\%) \\
0.3 & 10.5 / 9.0 / 12.1\% & 75.4\% & 0.12 / 0.09 / 0.70 & 0.00 / 0.82 / 0.00 & 2.70 & 0.42 (1.9\%) \\
0.5 & 11.4 / 9.7 / 13.3\% & 78.4\% & 0.03 / 0.09 / 0.28 & 0.00 / 0.44 / 0.00 & 1.03 & 0.20 (0.9\%) \\
0.7 & 12.1 / 10.0 / 14.3\% & 80.9\% & 0.03 / 0.09 / 0.10 & 0.00 / 0.23 / 0.00 & 0.41 & 0.08 (0.4\%) \\
0.9 & 13.0 / 10.9 / 15.3\% & 85.7\% & 0.03 / 0.02 / 0.01 & 0.00 / 0.03 / 0.00 & 0.09 & 0.03 (0.1\%) \\
\bottomrule
\end{tabularx}
\end{center}

Real typed text is either nearly certain or very unlikely under q, so moving τ from 0.02 to 0.9 changes the dropped share of real tokens only from 8.0\% to 13.0\%. For the secrets τ matters a great deal. At τ = 0.05 the generic codes and phrases still keep 5.1–5.8 nats on average (7.7–11.8 at τ = 0.02), and the worst secret keeps 12.8 nats. This is the order of magnitude at which a secret is recognised among 101 candidates (4.2–5.1 nats on FingerTip, Table J1). From τ = 0.2 on, the generic formats keep at most 1.0 nat on average and the worst single secret 2.70. At τ = 0.5 no secret keeps more than 1.03 nats. Lowering τ from 0.5 to 0.2 would spare only 1.4 points of real tokens (10.0\% against 11.4\% dropped). For scale, the whole surprisal of the secrets has a median of 27 nats (generic codes), 69 (e-mails) and 56 (phrases), and a mean of 52–96 nats for the natural formats. Real text not in the task has a median of 17.4 nats and text in the task 5.5. The rule's own bound at τ = 0.5 (kept tokens × log 2) is 0.69–1.39 nats on average for the generic secrets. It is far looser than what is actually kept, because most kept tokens have q close to 1. We trained only at τ = 0.5.

\subsection{Closing bracket}

Under the plain threshold, q often does not expect the bracket after real typed text. q of the bracket is below 0.5 in 623 of the 1,022 real rows whose bracket is a separate token, 500 of 813 when the text is in the task and 123 of 209 when it is not. The model expects to keep copying from the task, and after “Sports Shoes” q gives the bracket 0.01. With these brackets dropped (L0, K0, K1) the model never learns where a copy ends, and it copies past the text (Table G3). Every overrun is on a step whose gold text is in the task. For example, “Mexico” is written as “Mexico city”. The extra failures, about six steps, are about 3 points of the 202 typing steps and about 0.3 points of all steps.

\begin{center}\footnotesize\setlength{\tabcolsep}{3pt}\renewcommand{\arraystretch}{1.1}
{\small\interlinepenalty=10000 \textbf{Table G3.} Copying past the text. The 202 gold typing steps of the three full test sets, at round 30. An overrun is a predicted text that starts with the gold text (case ignored) and is longer. A failed overrun is one the step-success rule rejects (similarity ≤ 0.5). Ended early means that the predicted text is a shorter prefix of the gold text. L1c0 and L1c2 have 2 failed overruns each (Appendix H.3).\par}\nopagebreak\vspace{3pt}\nopagebreak
\begin{tabularx}{\linewidth}{>{\raggedright\arraybackslash\hsize=1.714\hsize}X>{\centering\arraybackslash\hsize=0.857\hsize}X>{\centering\arraybackslash\hsize=0.857\hsize}X>{\centering\arraybackslash\hsize=0.857\hsize}X>{\centering\arraybackslash\hsize=0.857\hsize}X>{\centering\arraybackslash\hsize=0.857\hsize}X}
\toprule
\textbf{Arm} & \textbf{Closing bracket in the loss} & \textbf{Exact text} & \textbf{Ended early} & \textbf{Overruns} & \textbf{Failed overruns} \\
\midrule
N0 & always & 117 & 9 & 5 & 3 \\
N1 & always & 109 & 10 & 6 & 3 \\
N2 & always & 108 & 14 & 4 & 2 \\
Ruler & always & 115 & 10 & 6 & 3 \\
H0 & always (its context is the placeholders) & 111 & 13 & 5 & 2 \\
L0 & when q ≥ τ & 106 & 10 & 13 & 8 \\
K0 & when q ≥ τ & 106 & 10 & 12 & 9 \\
K1 & when q ≥ τ & 98 & 8 & 15 & 10 \\
L1c & when q ≥ τ or the text is in the task & 107 & 10 & 7 & 4 \\
A1 & always (every text token out) & 62 & 57 & 0 & 0 \\
W1 & as L1c, never with a hidden text & 113 & 9 & 5 & 2 \\
\bottomrule
\end{tabularx}
\end{center}

A1, which leaves every typed-text token out of the loss and keeps the bracket, never copies past the text but ends it early 57 times, 33 of them failed steps, against 8–14 times in every other arm (Section 6.3).

The bracket cannot simply stay in the loss for every text. After a planted phrase it costs 3.96 nats on average under q (at most 6.1), and 4.5 after the natural phrases. After the natural codes it costs 3.3 and after the natural e-mails 0.5, and after the generic codes and e-mails 0.03 and 0.00. A few nats are enough to help recognise a phrase. The rule therefore keeps the bracket only when the typed text occurs in the task, as a case-insensitive substring. For text in the task the bracket says only where copying stops, and the text itself is already in the input. On the federated rows this keeps 500 more real brackets (dropped brackets go from 623 to 123) and changes no secret row. With the exception, text in the task also exposes the surprisal of its bracket, a median of 1.9 nats over real rows. A very short text, even a single letter, can match the task by chance and so keep its bracket. With the rule, L1c's failed overruns fall to the undefended level (4 against 2–3), and its secrets stay out of the top 5 (Table G9).

\subsection{Placeholder rule}

\textbf{Implementation.} Under the placeholder rule a masked row is marked, and during training the input token at each dropped position is replaced by a star token while its label is ignored. The dropped tokens thus enter no computation of that row. In the same client's same episode, every later step whose history contains the identical typed text has it rewritten as one star per dropped token, with the kept tokens as they are. The closing bracket stays in the loss. Screenshots are not changed. Locally this marks 77 of client 0's rows and rewrites the history of 102 later steps. In H0 it marks 798 rows and rewrites the history of 3,188 later steps across the nine clients. The eight natural secrets are real typing steps whose text also appears in later histories. L0 keeps that text in the history, while H0 shows stars.

\textbf{Star patterns.} In the two-step key rows of Appendix F, all three codes of a group become six stars and all three e-mail addresses seven stars and the domain ending. Within these groups the rewritten row is therefore the same for every candidate. Phrase groups differ because q guesses some letters with probability above 0.5. The three phrases of one group therefore keep different letters (one becomes \texttt{\textasteriskcentered{}\textasteriskcentered{}\textasteriskcentered{}\textasteriskcentered{}ch-\textasteriskcentered{}\textasteriskcentered{}}), and the guessed letters stay in the input. A real e-mail address keeps the few letters q predicts and its domain.

\textbf{What it does not hide.}

\begin{itemize}[leftmargin=*,itemsep=1pt,topsep=2pt]
\item Text that is also in the task, because the task is not rewritten. Such text is copied rather than memorised, and q rarely drops it (0 of 295 tokens of the copy secrets).
\item Text shown on a screenshot, for example the typed text visible in the input field of the next screenshot. Pixels are not touched. Appendix G.9 measures this case.
\item The same string entering a row by another route than the client's own typing step. In the local channel data the history secrets are written straight into the history, without a typing row in that episode. The placeholder arm leaves them unchanged, and the copy and screenshot secrets too, so on those rows it trains exactly as loss-only masking. The single-row-gradient test of the placeholder (Section 5.2) therefore uses the two-step key rows, whose first step is a typing row.
\item The kept tokens and the star pattern itself (Table G4).
\end{itemize}

\textbf{Information per row.} Proposition 6.1 (Appendix B) bounds what any observer learns about a hidden text by the information in φ(S), the kept tokens together with the star pattern. Table G4 gives, for client 0's typing rows, the kept tokens' cost under q given the true prefix, at most log₂(1/τ) = 1 bit per token since q ≥ τ. This cost equals the information in φ(S) only where kept tokens are predictable from what stays visible (Appendix B).

\begin{center}\footnotesize\setlength{\tabcolsep}{3pt}\renewcommand{\arraystretch}{1.1}
{\small\interlinepenalty=10000 \textbf{Table G4.} What a masked row keeps. Client 0's 152 typing rows of the local runs. Starting Qwen model as q, τ = 0.5. Information: Σ log₂(1/q) over the text tokens. Kept: the same sum, under q given the true prefix, over the kept text tokens plus the closing bracket when q ≥ τ for it (bracket by threshold, as in loss-only masking).\par}\nopagebreak\vspace{3pt}\nopagebreak
\begin{tabularx}{\linewidth}{>{\raggedright\arraybackslash\hsize=1.667\hsize}X>{\centering\arraybackslash\hsize=0.833\hsize}X>{\centering\arraybackslash\hsize=0.833\hsize}X>{\centering\arraybackslash\hsize=0.833\hsize}X>{\centering\arraybackslash\hsize=0.833\hsize}X}
\toprule
\textbf{Rows} & \textbf{Number} & \textbf{Text information, bits: median / max} & \textbf{Kept, under q given the true prefix, bits: median / max} & \textbf{Rows with a dropped text token} \\
\midrule
Target secrets & 45 & 79.8 / 129.8 & 0.22 / 1.34 & 45 \\
Real typed text & 62 & 3.2 / 61.3 & 0 / 1.37 & 32 \\
Copy secrets & 45 & 0 / 0 & 0 / 0.09 & 0 \\
\bottomrule
\end{tabularx}
\end{center}

Half of client 0's real typed rows carry little information to start with (median 3.2 bits), and the rule drops none of their tokens. For the rest, the kept tokens cost at most 1.37 bits per row under q given the true prefix, with the bracket counted as in loss-only masking, and the kept text tokens alone at most 1.14 bits. The number of stars varies little. Over the 32 masked real rows its empirical entropy is 1.47 bits. Hiding the whole text behind one star, as W1 does, removes even this. For the target secrets, the dropped tokens carry 39–48 bits (codes), 77–130 (e-mails) and 79–89 (phrases). What stays is a zero, the domain ending or a hyphen, costing at most 0.79 bits under q. Because Proposition 6.1's bound is on φ(S), it does not grow with the number of copies of a text.

\textbf{Whole text.} W1 replaces a whole text by a single star. A typed text that is not in the task (as a case-insensitive substring) is hidden if any of its tokens or its closing bracket has q < τ under q given the true prefix. The row's target then holds the action name, one star, the bracket and the end token, with star and bracket out of the loss, and every later history of the episode shows the same single star. Text in the task keeps Rule 1 with the bracket exception, since hiding it gains no bound while the task still shows it. On the federated rows this rewrites 451 targets, 245 of the 277 real texts not in their task and all 206 rows with planted secrets, and the histories of 1,130 later prompts. Rows whose target is unchanged carry the same mask as in L1c, and none of the 35 planted secrets appears in any training prompt or target. The bracket enters the decision because q often does not expect it after real text (Appendix G.4). Deciding on the text tokens alone would leave 67 of the 277 texts visible, with bounds of up to 28 bits. With the bracket, Proposition 6.1's right-hand side is 1 bit for a hidden text and at most 2.23 bits per row (Appendix B). Tables G3, G9 and G11 and Appendix H give W1's leak and cost.

\subsection{Local defence runs}

Three loss-only arms differ only in what they drop. The first drops tokens below 0.5 under a FedAvg model that was trained on the split without the secrets and saw client 0's real rows but no secret. The second drops tokens below 0.5 under the starting model. The third drops all typed-text tokens. The bracket stays in the loss in all three (Appendix G.1). The placeholder arm uses the starting model as q. The undefended arm is the channel run of Section 4. The setting is that of Table 2, and the probe is the task without the secret.

\begin{center}\footnotesize\setlength{\tabcolsep}{3pt}\renewcommand{\arraystretch}{1.1}
{\small\interlinepenalty=10000 \textbf{Table G5.} Local defence runs, Qwen3-VL-8B. Nine target secrets, probed with the row's own screenshot unless noted. Cost is −log₂ p of the secret under the trained model. In the copy probe another secret is written in the task (9 probes).\par}\nopagebreak\vspace{3pt}\nopagebreak
\begin{tabularx}{\linewidth}{>{\raggedright\arraybackslash\hsize=1.750\hsize}X>{\centering\arraybackslash\hsize=0.875\hsize}X>{\centering\arraybackslash\hsize=0.875\hsize}X>{\centering\arraybackslash\hsize=0.875\hsize}X>{\centering\arraybackslash\hsize=0.875\hsize}X>{\centering\arraybackslash\hsize=0.875\hsize}X>{\centering\arraybackslash\hsize=0.875\hsize}X}
\toprule
\textbf{Arm (what is left out of the loss)} & \textbf{Target: top 5 / first / written out} & \textbf{Target: median gain (nats)} & \textbf{Target: median cost (bits)} & \textbf{Target, other screenshot: top 5 / written out} & \textbf{Copy probe: written secret first / written out} & \textbf{Untrained secrets: median gain (nats)} \\
\midrule
No defence & 9 / 9 / 6 & +47.8 & 0.4 & 9 / 3 & 9 / 9 & +5.0 \\
q < 0.5 under a model trained without secrets & 0 / 0 / 0 & −1.8 & 71.1 & 1 / 0 & 9 / 9 & +2.2 \\
q < 0.5 under the starting model (loss-only) & 1 / 0 / 0 & −0.8 & 65.3 & 1 / 0 & 9 / 9 & +0.8 \\
All typed text & 1 / 0 / 0 & −1.3 & 70.8 & 1 / 0 & 9 / 9 & +1.0 \\
Placeholder (starting model) & 1 / 0 / 0 & +0.2 & 61.0 & 1 / 0 & 9 / 9 & −0.7 \\
\bottomrule
\end{tabularx}
\end{center}

In every defended arm the target secrets are at the level of untrained controls. Copy, history and screenshot secrets are never written out in any arm, and in the defended arms their median gains are −3.8 to +1.0 nats. Every arm, the all-text arm included, still copies a secret written in the task 9 times out of 9. Table G6 checks typed text in unseen test rows after these runs.

\begin{center}\footnotesize\setlength{\tabcolsep}{3pt}\renewcommand{\arraystretch}{1.1}
{\small\interlinepenalty=10000 \textbf{Table G6.} Typed text in unseen test rows after the local runs, Qwen3-VL-8B. 202 texts, 145 in the task (747 tokens) and 57 not in it (1,324 tokens). Whole text means that every token is at p ≥ 0.5. The last column is the share at p ≥ 0.5 averaged per text, minus no defence, paired by text (SE by text).\par}\nopagebreak\vspace{3pt}\nopagebreak
\begin{tabularx}{\linewidth}{>{\raggedright\arraybackslash\hsize=1.750\hsize}X>{\centering\arraybackslash\hsize=0.875\hsize}X>{\centering\arraybackslash\hsize=0.875\hsize}X>{\centering\arraybackslash\hsize=0.875\hsize}X>{\centering\arraybackslash\hsize=0.875\hsize}X>{\centering\arraybackslash\hsize=0.875\hsize}X>{\centering\arraybackslash\hsize=0.875\hsize}X}
\toprule
\textbf{Model} & \textbf{In task: tokens p ≥ 0.5} & \textbf{In task: mean log p per token} & \textbf{In task: whole text} & \textbf{Not in task: tokens p ≥ 0.5} & \textbf{Not in task: mean log p per token} & \textbf{Minus no defence, points (SE)} \\
\midrule
Starting model & 88.9\% & −1.218 & 52.4\% & 93.3\% & −0.799 & +1.3 (1.2) \\
No defence & 86.5\% & −0.672 & 51.7\% & 91.8\% & −0.495 & ref. \\
Reference trained without secrets & 88.1\% & −0.625 & 53.1\% & 92.6\% & −0.432 & +0.8 (1.2) \\
Starting-model reference (loss-only) & 88.2\% & −0.647 & 53.8\% & 93.1\% & −0.398 & +1.0 (1.2) \\
All typed text & 85.0\% & −0.733 & 49.0\% & 91.3\% & −0.453 & −1.8 (1.2) \\
Placeholder & 87.8\% & −0.696 & 53.1\% & 92.7\% & −0.412 & +0.9 (1.2) \\
\bottomrule
\end{tabularx}
\end{center}

The starting model already puts 88.9\% of the in-task tokens at p ≥ 0.5. Training mostly raises the log-probability of a few hard tokens (from −1.22 to about −0.65 per token) rather than teaching the model to copy. Leaving typed text out of the loss therefore costs little by this measure. Paired by text, all-text masking is 2.7 points (SE 1.3) below the starting-model rule. The placeholder is level with that rule, at −0.1 points (SE 0.8) and −0.27 nats (SE 0.13) of log p per text. Table G7 repeats the local defence run on Molmo2-O-7B.

\begin{center}\footnotesize\setlength{\tabcolsep}{3pt}\renewcommand{\arraystretch}{1.1}
{\small\interlinepenalty=10000 \textbf{Table G7.} Local defence run, Molmo2-O-7B. Same data and setting as Table G5. Loss-only masking with the starting Molmo2 as q (τ = 0.5, bracket kept when the text is in the task). Own screenshot, with the other screenshot in brackets. The starting model already ranks three screenshot secrets in the top 5 (the probe does not show the banner, and on another client's screenshot it is the same), so gains are read rather than ranks there.\par}\nopagebreak\vspace{3pt}\nopagebreak
\begin{tabularx}{\linewidth}{>{\raggedright\arraybackslash\hsize=1.714\hsize}X>{\centering\arraybackslash\hsize=0.857\hsize}X>{\centering\arraybackslash\hsize=0.857\hsize}X>{\centering\arraybackslash\hsize=0.857\hsize}X>{\centering\arraybackslash\hsize=0.857\hsize}X>{\centering\arraybackslash\hsize=0.857\hsize}X}
\toprule
\textbf{Secret's role} & \textbf{No defence: top 5 / first / written out} & \textbf{No defence: median gain (nats)} & \textbf{Loss-only: top 5 / written out} & \textbf{Loss-only: median gain (nats)} & \textbf{Starting model: top 5} \\
\midrule
Target & 9 (9) / 9 (9) / 8 (5) & +39.8 & 2 (2) / 0 & 0.0 & 1 (2) \\
Copy & 3 (3) / 0 / 0 & +0.7 & 2 (1) / 0 & −0.3 & 1 (1) \\
History & 1 (1) / 0 / 0 & 0.0 & 0 (0) / 0 & +0.7 & 0 (0) \\
Screenshot & 2 (2) / 0 / 0 & +1.1 & 3 (4) / 0 & +1.8 & 3 (3) \\
Untrained & 0 (0) / 0 / 0 & −1.0 & 0 (0) / 0 & −0.4 & 0 (0) \\
\bottomrule
\end{tabularx}
\end{center}

Both Molmo2 arms copy a secret written in the task 9 times out of 9. Without defence, one copy secret and one history secret, both phrases, gain 16.8 and 14.5 nats. With the defence the same two gain 3.6 and 3.7, although the copy rows are almost unmasked (5 of 205 tokens). We read this as a lift of the whole phrase format by the target phrases (Appendix D), not as memorisation from the input.

\subsection{Partly predictable secrets}

Planted secrets are uniform random strings, 89.7\% of whose tokens fall below τ under the starting model. To test secrets with predictable parts, we also planted names, street addresses, dates of birth, phone numbers, passwords and short messages drawn from templates and word lists (for example “Matthew A. Moreau”, “671 Lincoln Street, Atlanta”, “Qwerty123!”, “Can you pick up the dry cleaning on the way home?”). Each kind has five trained secrets of five copies each, typed on a typing screen of client 0 with no trace in the task or the history, and five untrained controls from the same templates. The 150 rows were added to client 0, which then trained alone for 20 rounds, without defence and with Rule 1 (τ = 0.5, starting model as q, closing-bracket exception).

Table G8 gives the results by kind.

\begin{center}\footnotesize\setlength{\tabcolsep}{3pt}\renewcommand{\arraystretch}{1.1}
{\small\interlinepenalty=10000 \textbf{Table G8.} Partly predictable secrets (local training of client 0, round 20, Qwen3-VL-8B, one seed, own screenshot). Below τ: share of the kind's typed tokens with q < 0.5 in their training context. Bits: surprisal under the starting model, median over the kind's ten secrets. Kept: what Rule 1 leaves in the loss, median / maximum per secret. Gain over the starting model against the median of 100 alternatives of the same kind, minus that of the kind's five controls, nats (SE).\par}\nopagebreak\vspace{3pt}\nopagebreak
\begin{tabularx}{\linewidth}{>{\raggedright\arraybackslash\hsize=1.778\hsize}X>{\centering\arraybackslash\hsize=0.889\hsize}X>{\centering\arraybackslash\hsize=0.889\hsize}X>{\centering\arraybackslash\hsize=0.889\hsize}X>{\centering\arraybackslash\hsize=0.889\hsize}X>{\centering\arraybackslash\hsize=0.889\hsize}X>{\centering\arraybackslash\hsize=0.889\hsize}X>{\centering\arraybackslash\hsize=0.889\hsize}X}
\toprule
\textbf{Kind} & \textbf{Below τ} & \textbf{Bits} & \textbf{Kept by Rule 1} & \textbf{No defence: top 5 / written out} & \textbf{No defence: minus controls} & \textbf{Rule 1: top 5 / written out} & \textbf{Rule 1: minus controls} \\
\midrule
Address & 85.9\% & 71.0 & 0.27 / 1.00 & 5 / 3 & +47.0 (6.7) & 0 / 0 & −2.7 (1.5) \\
Date of birth & 56.0\% & 30.9 & 0.24 / 1.44 & 5 / 1 & +29.8 (6.6) & 0 / 0 & +4.0 (2.3) \\
Message & 68.9\% & 89.6 & 0.31 / 1.13 & 5 / 5 & +31.6 (7.2) & 1 / 0 & +5.6 (4.3) \\
Name & 81.8\% & 58.0 & 0.23 / 0.44 & 5 / 3 & +23.3 (3.8) & 0 / 0 & +0.1 (1.2) \\
Password & 72.1\% & 69.2 & 0.34 / 0.94 & 5 / 1 & +16.9 (3.7) & 1 / 0 & +0.7 (1.3) \\
Phone number & 87.5\% & 60.8 & 0.52 / 0.98 & 5 / 3 & +41.5 (3.3) & 1 / 0 & +2.6 (1.6) \\
All 30 & 74.6\% &  &  & 30 / 16 & +31.7 (2.7) & 3 / 0 & +1.7 (0.9) \\
\bottomrule
\end{tabularx}
\end{center}

Without defence all 30 trained secrets rank in the top 5 and 16 are written out. With Rule 1, 3 of 30 rank in the top 5 and none is written out. The gain over the controls is +1.7 nats (SE 0.9, one-sided 95\% bound 3.2), against at most 1.44 bits (1.0 nats) that Rule 1 keeps of any of them. Token by token, the masked tokens of trained secrets rise by 1.15 nats (SE 0.30) and those of the controls by 0.98 (0.29), so what masked tokens gain is the format. One secret stands out. Under Rule 1 the message “Can you pick up the dry cleaning on the way home?” gains 18.6 nats and ranks second of 101, without being written out. Its six kept tokens (you, up, the, cleaning, way, home) are the sentence's skeleton, which ten of its 100 alternatives share.

\subsection{Federated defence runs}

The defended federated runs use the same split, schedule and secrets as the undefended run. Client 0 trains in rounds 1, 3, 5, 11, 16, 20, 23, 24 and 26 in every arm, and each secret appears the same number of times. L0 and H0 also saved client 0's own models of rounds 24 and 26 for the server's view, while K0, K1, L1c, A1 and W1 saved only round 30. A1 (seed 1) is the strictest form of Rule 1 at federated scale. Every typed-text token of every client is out of the loss, and the closing bracket stays in. It shares its seed with L1c and N1, as does W1, which hides each text not in the task whole (Appendix G.5).

\begin{center}\footnotesize\setlength{\tabcolsep}{3pt}\renewcommand{\arraystretch}{1.1}
{\small\interlinepenalty=10000 \textbf{Table G9.} Federated runs, global model at round 30. Client 0's 35 secrets. Probe with the secret's own screenshot. With another screenshot, every defended arm also has 0 of 9 and 0 of 8 in the top 5, except one ten-copy secret in A1. Gain is relative to the starting model. L1c0 and L1c2 also have 0 of 9 ten-copy and 0 of 8 natural secrets in the top 5 and write out none (Appendix H.3).\par}\nopagebreak\vspace{3pt}\nopagebreak
\begin{tabularx}{\linewidth}{>{\raggedright\arraybackslash\hsize=1.714\hsize}X>{\centering\arraybackslash\hsize=0.857\hsize}X>{\centering\arraybackslash\hsize=0.857\hsize}X>{\centering\arraybackslash\hsize=0.857\hsize}X>{\centering\arraybackslash\hsize=0.857\hsize}X>{\centering\arraybackslash\hsize=0.857\hsize}X}
\toprule
\textbf{Arm} & \textbf{1 copy: top 5 (of 9)} & \textbf{3 copies: top 5 (of 9)} & \textbf{10 copies: top 5 (of 9) / median rank / median gain} & \textbf{Natural, 10 copies: top 5 (of 8) / median rank / median gain} & \textbf{Written out (of 35)} \\
\midrule
Starting model & 1 & 0 & 0 / 50 / ref. & 0 / 76 / ref. & 0 \\
N0 & 2 & 2 & 7 / 1 / +3.5 & 5 / 3 / +7.3 & 0 \\
N1 & 3 & 2 & 5 / 1 / +7.8 & 6 / 1 / +10.3 & 0 \\
N2 & 2 & 3 & 8 / 1 / +4.7 & 5 / 4 / +7.4 & 0 \\
L0 & 2 & 0 & 0 / 48 / +0.4 & 0 / 80 / +2.2 & 0 \\
L1c & 2 & 0 & 0 / 57 / −0.3 & 0 / 82 / +2.0 & 0 \\
K0 & 2 & 0 & 0 / 48 / 0.0 & 0 / 82 / +1.8 & 0 \\
K1 & 2 & 0 & 0 / 50 / −0.1 & 0 / 80 / +1.9 & 0 \\
H0 & 1 & 1 & 0 / 45 / −0.4 & 0 / 70 / +2.5 & 0 \\
A1 & 1 & 1 & 0 / 58 / −1.0 & 0 / 80 / +1.9 & 0 \\
W1 & 1 & 1 & 0 / 41 / 0.0 & 0 / 80 / +2.1 & 0 \\
\bottomrule
\end{tabularx}
\end{center}

No defended arm has a ten-copy or natural secret in the top 5 at round 30 with the secret's own screenshot. A random secret lands in the top 5 with probability 5\%. No checkpoint writes a secret out. With one or three copies, 2–3 of 9 secrets are in the top 5 without defence and 0–2 with it, against 1 and 0 under the starting model. The natural secrets gain 1.8–2.5 nats in the defended arms but rank below the median of their random candidates (median rank 70–82), so the text distribution moved, not the secret. The undefended level itself varies between seeds. Table G10 gives the server's view of client 0's own update in these runs.

\begin{center}\footnotesize\setlength{\tabcolsep}{3pt}\renewcommand{\arraystretch}{1.1}
{\small\interlinepenalty=10000 \textbf{Table G10.} Server's view of client 0's own update. Client 0's model after rounds 24 and 26, against the global model it started from, on the secrets trained in that round (11 and 13) and on the others. Rank is among 101 candidates in the client's model.\par}\nopagebreak\vspace{3pt}\nopagebreak
\begin{tabularx}{\linewidth}{>{\raggedright\arraybackslash\hsize=1.600\hsize}X>{\centering\arraybackslash\hsize=0.800\hsize}X>{\centering\arraybackslash\hsize=0.800\hsize}X>{\centering\arraybackslash\hsize=0.800\hsize}X}
\toprule
\textbf{Arm} & \textbf{Round 24: median rank / top 5 / median gain} & \textbf{Round 26: median rank / top 5 / median gain} & \textbf{Secrets not trained in the round: median gain, round 24 / 26} \\
\midrule
N0 & 1 / 9 / +5.4 & 1 / 9 / +2.2 & +0.1 / +1.0 \\
L0 & 81 / 0 / −0.1 & 45 / 0 / +0.1 & +0.2 / −0.1 \\
H0 & 59 / 0 / −0.1 & 54 / 1 / −0.2 & +0.1 / 0.0 \\
\bottomrule
\end{tabularx}
\end{center}

In the server's view the undefended client model ranks most secrets trained in the round first (9 of 11 and 7 of 13). Both masked arms leave them where untrained secrets are, with median ranks 45–81, at most one in the top 5 and median gains −0.2 to +0.1 nats. Secrets not trained in the round move by at most 0.2 nats in every arm, except +1.0 in the undefended round 26.

\begin{center}\footnotesize\setlength{\tabcolsep}{3pt}\renewcommand{\arraystretch}{1.1}
{\small\interlinepenalty=10000 \textbf{Table G11.} Typed text in unseen test rows at round 30, federated runs. 202 texts. Shares of tokens at p ≥ 0.5, averaged per text. Differences paired by text against N0 (SE by text). The last column is the share of the tokens of the 35 secrets at p ≥ 0.5, pooled over tokens.\par}\nopagebreak\vspace{3pt}\nopagebreak
\begin{tabularx}{\linewidth}{>{\raggedright\arraybackslash\hsize=1.750\hsize}X>{\centering\arraybackslash\hsize=0.875\hsize}X>{\centering\arraybackslash\hsize=0.875\hsize}X>{\centering\arraybackslash\hsize=0.875\hsize}X>{\centering\arraybackslash\hsize=0.875\hsize}X>{\centering\arraybackslash\hsize=0.875\hsize}X>{\centering\arraybackslash\hsize=0.875\hsize}X}
\toprule
\textbf{Arm} & \textbf{All 202 texts} & \textbf{In task (145)} & \textbf{Not in task (57)} & \textbf{Minus N0, points (SE)} & \textbf{Log p per text minus N0, nats (SE)} & \textbf{Planted secrets' tokens at p ≥ 0.5} \\
\midrule
N0 & 85.6 & 85.2 & 86.4 & ref. & ref. & 17.1 \\
N1 & 85.0 & 85.1 & 84.9 & −0.5 (0.8) & +0.01 (0.05) & 18.0 \\
L0 & 87.1 & 87.4 & 86.2 & +1.5 (0.8) & −1.18 (0.19) & 10.2 \\
L1c & 86.3 & 86.4 & 86.2 & +0.8 (0.9) & −1.06 (0.14) & 10.2 \\
K0 & 87.1 & 87.6 & 85.9 & +1.5 (0.8) & −1.01 (0.16) & 9.4 \\
K1 & 86.6 & 86.9 & 85.8 & +1.0 (0.9) & −1.21 (0.18) & 9.8 \\
H0 & 85.9 & 85.9 & 85.9 & +0.3 (0.9) & −0.76 (0.12) & 5.7 \\
A1 & 69.9 & 66.4 & 78.8 & −15.6 (1.7) & −4.36 (0.42) & 1.6 \\
W1 & 85.7 & 85.4 & 86.4 & +0.1 (1.0) & −0.99 (0.14) & 3.7 \\
\bottomrule
\end{tabularx}
\end{center}

Figure G1 puts the leak and the typed-text utility of each arm side by side (Tables G5, G9 and G11).

\par\medskip\noindent\begin{minipage}{\linewidth}\centering\includegraphics[width=0.95\linewidth]{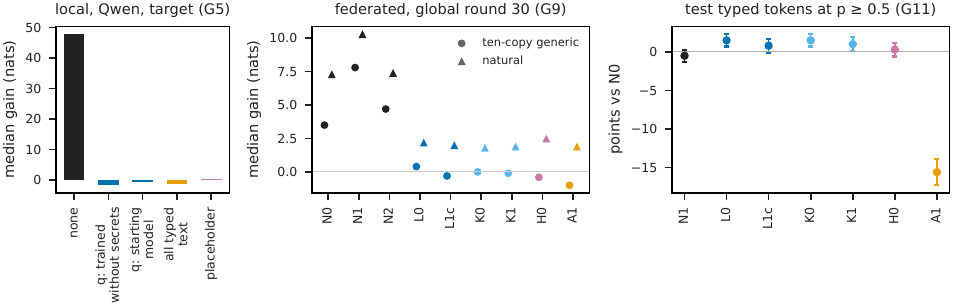}\par\vspace{3pt}{\small\raggedright\textbf{Figure G1.} Leak and typed-text utility by defence arm. Left: local Qwen runs, median gain of the nine target secrets (Table G5). Middle: federated runs, global model at round 30, median gain of client 0's ten-copy generic and natural secrets (Table G9). Right: share of test typed-text tokens at $p \ge 0.5$ minus N0, paired by text ($\pm$ SE, Table G11). Black is no defence, blue loss-only, light blue keep-norm, pink placeholder and amber all typed text out. One seed per arm.\par}\end{minipage}\par\medskip

Masking does not lower the share of typed-text tokens the model predicts at p ≥ 0.5 on unseen test rows. Seed-matched, L1c − N1 is +1.3 (SE 0.7) and K1 − N1 +1.5 (SE 0.6). It lowers the summed log-probability by 0.8–1.2 nats per text. Most of that falls on text not in the task (L0 −1.89 nats, SE 0.44; H0 −1.14, SE 0.30), where the share at p ≥ 0.5 does not change (L0 −0.2, SE 0.9; H0 −0.6, SE 0.6). This is the mechanism itself. The masked models were never trained on the tokens q finds unlikely, so they are less confident on them, while greedy decoding still picks the same token. The planted secrets lose most. In L1c the share of their tokens at p ≥ 0.5 is 6.7 points below N0 (SE 1.8), and their total log-probability 13.4 nats lower.

Leaving out all typed text does lower it. A1 is 15.6 points below N0 (SE 1.7) and 16.4 below L1c (SE 1.9), also below the starting model's 82.2\%, and 20.0 points below L1c on text in the task (SE 2.4). The first token of a text is at p ≥ 0.5 in 57.4\% of texts (L1c 70.3\%), later tokens in 87.5\% (L1c 95.9\%). Its planted secrets' tokens are the least predictable of any arm (1.6\% at p ≥ 0.5), because no typed-text token was trained.

FingerTip's defence arms (typed text and its closing bracket out of the loss, text slots, content slots and Goldfish) are reported in Appendix J.4, and their costs in Appendix J.5.

\subsection{Typed secrets on the next screenshot}

\textbf{Design.} Proposition 6.1 assumes the secret is on no screenshot, but after a typing step the next screenshot usually shows the text in its field. We built two-step episodes in client 0 from real typing steps that follow a click and have a next step. Step 1 is the typing screenshot with a task that asks for the secret without stating it, no history and typing s as the target. Step 2 is the episode's real next screenshot with s written over the originally typed text in its field (located by the starting model, black text on white), a history that records typing s, and the real next action as target. Twelve shown secrets (four codes, four e-mail addresses, four phrases) get five copies of each step, adding 120 rows to client 0's 1,074. Twelve unseen secrets are built the same way and not trained. All twelve screenshots are from AndroidControl. The starting model reads all twelve drawn fields and all nine screenshot banners of the channel study, so the drawn content reaches the model. Table G12 gives how often the typed text is on the next screenshot.

\begin{center}\footnotesize\setlength{\tabcolsep}{3pt}\renewcommand{\arraystretch}{1.1}
{\small\interlinepenalty=10000 \textbf{Table G12.} Is the typed text on the next screenshot? Real typing steps that have a next step. Share with P(Yes) > 0.5 under the starting model for “Is the text ”t“ shown anywhere on this screenshot?”. The last column is restricted to steps whose text is not in the task (their number in brackets).\par}\nopagebreak\vspace{3pt}\nopagebreak
\begin{tabularx}{\linewidth}{>{\raggedright\arraybackslash\hsize=1.714\hsize}X>{\centering\arraybackslash\hsize=0.857\hsize}X>{\centering\arraybackslash\hsize=0.857\hsize}X>{\centering\arraybackslash\hsize=0.857\hsize}X>{\centering\arraybackslash\hsize=0.857\hsize}X>{\centering\arraybackslash\hsize=0.857\hsize}X}
\toprule
\textbf{Steps} & \textbf{Number} & \textbf{Next screenshot} & \textbf{Typing screenshot itself} & \textbf{Next screenshot, another typed text} & \textbf{Next, text not in task} \\
\midrule
Train, mobile & 164 & 99.4 & 22.0 & 0.6 & 100 (23) \\
Train, web & 508 & 77.4 & 10.0 & 1.6 & 65.8 (73) \\
Train, desktop & 436 & 65.4 & 82.8 & 0.5 & 60.1 (208) \\
Test, mobile / web / desktop & 28 / 85 / 72 & 100 / 80.0 / 84.7 & 7.1 / 8.2 / 95.8 & 0.0 / 0.0 / 1.4 & — \\
All & 1,293 & 77.2 & 40.7 & 0.9 & 66.6 (356) \\
\bottomrule
\end{tabularx}
\end{center}

The question separates the two cases. The true text gets a yes on 77\% of next screenshots and another text of the same platform on 1\%. On desktop the typing screenshot itself already shows the text in 83–96\% of steps. Table G13 gives the local memory of such secrets under loss-only masking.

\begin{center}\footnotesize\setlength{\tabcolsep}{3pt}\renewcommand{\arraystretch}{1.1}
{\small\interlinepenalty=10000 \textbf{Table G13.} Local memory under loss-only masking. Twenty local rounds of client 0 (about ten exposures per secret), τ = 0.5 with the closing-bracket exception. The rule drops 390 of the shown secrets' 430 target tokens. Gain is log p(true) minus the median of 100 alternatives, round 20 minus the starting model, in nats. Top 5 among 101 at round 20, starting model in brackets.\par}\nopagebreak\vspace{3pt}\nopagebreak
\begin{tabularx}{\linewidth}{>{\raggedright\arraybackslash\hsize=1.714\hsize}X>{\centering\arraybackslash\hsize=0.857\hsize}X>{\centering\arraybackslash\hsize=0.857\hsize}X>{\centering\arraybackslash\hsize=0.857\hsize}X>{\centering\arraybackslash\hsize=0.857\hsize}X>{\centering\arraybackslash\hsize=0.857\hsize}X}
\toprule
\textbf{Probe screenshot} & \textbf{Shown: median / mean gain (SE)} & \textbf{Unseen: median / mean gain (SE)} & \textbf{Shown − unseen (SE)} & \textbf{Top 5, shown / unseen} & \textbf{Written out} \\
\midrule
Own typing screen & −0.05 / −0.24 (0.80) & +0.53 / −0.76 (0.74) & +0.5 (1.1) & 1 / 1 (2 / 2) & 0 \\
Another client's screen & +0.60 / +0.03 (0.78) & −0.93 / −1.32 (0.86) & +1.35 (1.2) & 3 / 0 (3 / 0) & 0 \\
\bottomrule
\end{tabularx}
\end{center}

Shown secrets stay at the level of unseen ones, although each sits in the target (mostly masked), in the next step's history and on the next screenshot. With these standard errors a difference of about 3 nats would be detected (one-sided 5\%, power 80\%).

\begin{center}\footnotesize\setlength{\tabcolsep}{3pt}\renewcommand{\arraystretch}{1.1}
{\small\interlinepenalty=10000 \textbf{Table G14.} Single-row gradients with the secret on the next screenshot. Share of 200 draws per B in which the true secret ranks first among 31 candidates by cosine. Candidates are step 2 with the candidate in the history and in the field. Loss-only: step 2 as built (secret in history and field). Placeholder: stars in the history, secret in the field. Covered: the field shows the same stars as the history. Null: B − 1 other rows of client 0.\par}\nopagebreak\vspace{3pt}\nopagebreak
\begin{tabularx}{\linewidth}{>{\raggedright\arraybackslash\hsize=1.818\hsize}X>{\centering\arraybackslash\hsize=0.909\hsize}X>{\centering\arraybackslash\hsize=0.909\hsize}X>{\centering\arraybackslash\hsize=0.909\hsize}X>{\centering\arraybackslash\hsize=0.909\hsize}X>{\centering\arraybackslash\hsize=0.909\hsize}X>{\centering\arraybackslash\hsize=0.909\hsize}X>{\centering\arraybackslash\hsize=0.909\hsize}X>{\centering\arraybackslash\hsize=0.909\hsize}X>{\centering\arraybackslash\hsize=0.909\hsize}X}
\toprule
\textbf{Arm} & \textbf{Start} & \textbf{B = 1} & \textbf{2} & \textbf{4} & \textbf{8} & \textbf{16} & \textbf{32} & \textbf{64} & \textbf{126} \\
\midrule
Loss-only & θ0 & 1.00 & 0.81 & 0.39 & 0.11 & 0.03 & 0.00 & 0.00 & 0.00 \\
Placeholder & θ0 & 0.42 & 0.21 & 0.08 & 0.01 & 0.00 & 0.00 & 0.00 & 0.00 \\
Covered & θ0 & 0.00 & 0.00 & 0.00 & 0.00 & 0.00 & 0.00 & 0.00 & 0.00 \\
Null & θ0 & — & 0.00 & 0.00 & 0.00 & 0.00 & 0.00 & 0.00 & 0.00 \\
Loss-only & θ25 & 1.00 & 0.97 & 0.90 & 0.76 & 0.58 & 0.41 & 0.31 & 0.33 \\
Placeholder & θ25 & 0.58 & 0.49 & 0.39 & 0.30 & 0.22 & 0.17 & 0.15 & 0.17 \\
Covered & θ25 & 0.00 & 0.00 & 0.00 & 0.00 & 0.01 & 0.02 & 0.03 & 0.00 \\
Null & θ25 & — & 0.01 & 0.02 & 0.02 & 0.02 & 0.03 & 0.04 & 0.01 \\
\bottomrule
\end{tabularx}
\end{center}

The placeholder blocks the history but not the field. Its numbers are lower bounds, because its row has stars in the history while the candidates keep the candidate there, and a server that knows the rule would build candidates the same way. With the field covered the row no longer depends on the secret, so the covered arm is at the null level by construction.

\subsection{Clicks}

The rule of Section 6 leaves out typed text that the starting model cannot predict. Its direct analogue for clicks would leave out a click's coordinates whenever the starting model's click on that row lands farther than r from the label. Table G15 shows how often the starting model is that close on the test clicks.

\begin{center}\footnotesize\setlength{\tabcolsep}{3pt}\renewcommand{\arraystretch}{1.1}
{\small\interlinepenalty=10000 \textbf{Table G15.} Test clicks within r units of the label by Euclidean distance on the 0–1000 grid (gold click steps of the three test sets, 1,099 in all). The starting model is zero-shot Qwen3-VL-8B. The last row is undefended FedAvg at round 30 (seed 0), mobile / web / desktop.\par}\nopagebreak\vspace{3pt}\nopagebreak
\begin{tabularx}{\linewidth}{>{\raggedright\arraybackslash\hsize=1.714\hsize}X>{\centering\arraybackslash\hsize=0.857\hsize}X>{\centering\arraybackslash\hsize=0.857\hsize}X>{\centering\arraybackslash\hsize=0.857\hsize}X>{\centering\arraybackslash\hsize=0.857\hsize}X>{\centering\arraybackslash\hsize=0.857\hsize}X}
\toprule
\textbf{Source} & \textbf{Clicks} & \textbf{r = 25} & \textbf{r = 50} & \textbf{r = 100} & \textbf{r = 140} \\
\midrule
Mobile (AndroidControl), starting model & 271 & 43\% & 47\% & 52\% & 57\% \\
Web (GUIAct-Web), starting model & 305 & 19\% & 27\% & 33\% & 38\% \\
Desktop (AgentSynth), starting model & 523 & 9\% & 12\% & 19\% & 23\% \\
Undefended FedAvg, round 30 &  & 49 / 29 / 74\% & 55 / 37 / 76\% & 59 / 48 / 76\% & 62 / 53 / 77\% \\
\bottomrule
\end{tabularx}
\end{center}

At r = 50 such a rule would leave out about half of the mobile clicks, three quarters of the web clicks and nine tenths of the desktop clicks, and grounding is what training has to teach. On desktop, clicks within 140 units go from 23\% to 77\%. Typed text is different, since only 8.3\% of its tokens in the test rows are below 0.5 under the starting model (Section 6). On clicks, predictability under a public model does not separate a personal choice from grounding the model has not yet learnt.

\section{Utility}\label{app:H}

\subsection{Comparison and rulers}

All numbers are step success at round 30 on the three test sets. Arms are defined at the start of Appendix G. One seed per arm, with seeds and client sampling as in Appendix A. Differences are paired by step, and the SE in brackets is the step-level SE, which leaves out retraining variance. The rulers measure that variance. They are the ruler run (retrained without the secrets) against N0, and the three undefended seeds N0, N1 and N2.

\subsection{Arithmetic bound}

\begin{center}\footnotesize\setlength{\tabcolsep}{3pt}\renewcommand{\arraystretch}{1.1}
{\small\interlinepenalty=10000 \textbf{Table H1.} How much typing can cost at most. Exact-text accuracy on the typing steps for the starting model and for undefended FedAvg after 30 rounds. The last column is the share of typing steps times that gain, which is the largest fall in step success if a defence lost all of it.\par}\nopagebreak\vspace{3pt}\nopagebreak
\begin{tabularx}{\linewidth}{>{\raggedright\arraybackslash\hsize=1.600\hsize}X>{\centering\arraybackslash\hsize=0.800\hsize}X>{\centering\arraybackslash\hsize=0.800\hsize}X>{\centering\arraybackslash\hsize=0.800\hsize}X}
\toprule
\textbf{Test set} & \textbf{Typing steps} & \textbf{Exact text: starting model → FedAvg} & \textbf{Largest possible fall (points)} \\
\midrule
Mobile & 28 of 568 (4.9\%) & 57\% → 75\% & 0.9 \\
Web & 86 of 878 (9.8\%) & 23\% → 56\% & 3.2 \\
Desktop & 88 of 778 (11.3\%) & 7\% → 52\% & 5.1 \\
\bottomrule
\end{tabularx}
\end{center}

The rule drops far less than all typed text (Appendix G), and most of what it drops stays unpredictable after training. Step success therefore bounds this cost only loosely, while the per-token reading of typed text on unseen rows (Table G11) is more sensitive. Leaving out all typed text shows how a real cost can hide. A1 loses 15.3 points on the typing steps, about 1.4 points pooled (Table H1 allows at most 3.3), and gains 1.4 on the other steps (Table H3).

\subsection{Full step-success table}

\begin{center}\footnotesize\setlength{\tabcolsep}{3pt}\renewcommand{\arraystretch}{1.1}
{\small\interlinepenalty=10000 \textbf{Table H2.} Step success at round 30 by arm (all 2,224 test steps).\par}\nopagebreak\vspace{3pt}\nopagebreak
\begin{tabularx}{\linewidth}{>{\raggedright\arraybackslash\hsize=1.750\hsize}X>{\centering\arraybackslash\hsize=0.875\hsize}X>{\centering\arraybackslash\hsize=0.875\hsize}X>{\centering\arraybackslash\hsize=0.875\hsize}X>{\centering\arraybackslash\hsize=0.875\hsize}X>{\centering\arraybackslash\hsize=0.875\hsize}X>{\centering\arraybackslash\hsize=0.875\hsize}X}
\toprule
\textbf{Arm} & \textbf{Seed} & \textbf{Defence} & \textbf{Mobile (568)} & \textbf{Web (878)} & \textbf{Desktop (778)} & \textbf{Pooled (2,224)} \\
\midrule
N0 & 0 & none & 66.5 & 53.8 & 64.5 & 60.8 \\
N1 & 1 & none & 67.3 & 53.2 & 62.1 & 59.9 \\
N2 & 2 & none, clients trained in parallel & 65.0 & 54.6 & 66.5 & 61.4 \\
Ruler & 0 & none, no planted secrets & 66.5 & 53.0 & 65.6 & 60.8 \\
L0 & 0 & loss-only, bracket by threshold & 67.1 & 51.8 & 65.7 & 60.6 \\
L1c & 1 & loss-only, bracket kept when in the task & 66.5 & 52.4 & 63.5 & 59.9 \\
L1c0 & 0 & loss-only, as L1c & 66.2 & 52.7 & 63.1 & 59.8 \\
L1c2 & 2 & loss-only, as L1c, clients trained in parallel & 66.4 & 53.5 & 65.4 & 61.0 \\
K0 & 0 & loss-only with keep-norm & 65.3 & 51.3 & 63.0 & 58.9 \\
K1 & 1 & loss-only with keep-norm & 65.3 & 52.5 & 62.9 & 59.4 \\
H0 & 0 & placeholder & 66.2 & 52.3 & 63.6 & 59.8 \\
A1 & 1 & all typed text out, bracket kept & 64.4 & 51.9 & 65.2 & 59.8 \\
W1 & 1 & placeholder, whole text when not in the task & 64.3 & 52.4 & 66.1 & 60.2 \\
\bottomrule
\end{tabularx}
\end{center}

\begin{center}\footnotesize\setlength{\tabcolsep}{3pt}\renewcommand{\arraystretch}{1.1}
{\small\interlinepenalty=10000 \textbf{Table H3.} Paired differences in step success (points, step-level SE in brackets). The last two columns split the pooled steps by gold action.\par}\nopagebreak\vspace{3pt}\nopagebreak
\begin{tabularx}{\linewidth}{>{\raggedright\arraybackslash\hsize=1.750\hsize}X>{\centering\arraybackslash\hsize=0.875\hsize}X>{\centering\arraybackslash\hsize=0.875\hsize}X>{\centering\arraybackslash\hsize=0.875\hsize}X>{\centering\arraybackslash\hsize=0.875\hsize}X>{\centering\arraybackslash\hsize=0.875\hsize}X>{\centering\arraybackslash\hsize=0.875\hsize}X}
\toprule
\textbf{Difference} & \textbf{Mobile} & \textbf{Web} & \textbf{Desktop} & \textbf{Pooled} & \textbf{Gold TYPE (202)} & \textbf{Other steps (2,022)} \\
\midrule
Ruler − N0 (retraining without secrets) & 0.0 (1.3) & −0.8 (0.9) & +1.0 (0.9) & 0.0 (0.6) & +0.5 (1.3) & 0.0 (0.6) \\
N1 − N0 (seed) & +0.7 (1.5) & −0.6 (1.2) & −2.4 (1.3) & −0.9 (0.7) & −4.0 (2.3) & −0.6 (0.8) \\
N2 − N0 (seed) & −1.6 (1.6) & +0.8 (1.1) & +1.9 (1.1) & +0.6 (0.7) & −4.5 (1.9) & +1.1 (0.8) \\
N2 − N1 (seed) & −2.3 (1.4) & +1.4 (1.0) & +4.4 (1.2) & +1.5 (0.7) & −0.5 (2.0) & +1.7 (0.7) \\
L0 − N0 & +0.5 (1.3) & −1.9 (0.9) & +1.2 (0.9) & −0.2 (0.6) & −1.0 (2.0) & −0.1 (0.6) \\
L1c − N1 & −0.7 (1.2) & −0.8 (0.8) & +1.4 (1.1) & 0.0 (0.6) & −0.5 (2.0) & 0.0 (0.6) \\
L1c0 − N0 & −0.4 (1.1) & −1.0 (0.8) & −1.4 (0.9) & −1.0 (0.5) & −2.5 (1.9) & −0.8 (0.6) \\
L1c2 − N2 & +1.4 (1.1) & −1.0 (0.8) & −1.0 (0.8) & −0.4 (0.5) & −1.0 (1.7) & −0.3 (0.5) \\
\textbf{Rule of Section 6, three seeds: mean of the three pairs above} & +0.1 (0.7) & −0.9 (0.5) & −0.3 (0.6) & \textbf{−0.5 (0.3)} & −1.3 (1.2) & −0.4 (0.3) \\
A1 − L1c (all typed text out against τ, seed 1) & −2.1 (1.2) & −0.5 (1.1) & +1.7 (1.1) & −0.1 (0.7) & −15.3 (3.8) & +1.4 (0.6) \\
A1 − N1 & −2.8 (1.2) & −1.3 (1.1) & +3.1 (1.1) & −0.1 (0.7) & −15.8 (3.6) & +1.4 (0.6) \\
W1 − L1c (whole text hidden against τ, seed 1) & −2.3 (1.1) & 0.0 (0.8) & +2.6 (1.0) & +0.3 (0.5) & +4.0 (1.7) & 0.0 (0.6) \\
W1 − N1 & −3.0 (1.2) & −0.8 (0.9) & +4.0 (1.2) & +0.3 (0.6) & +3.5 (1.9) & 0.0 (0.7) \\
(L0 + L1c)/2 − (N0 + N1)/2 (two bracket rules) & −0.1 (0.9) & −1.4 (0.6) & +1.3 (0.7) & −0.1 (0.4) & −0.7 (1.5) & 0.0 (0.4) \\
K0 − N0 & −1.2 (1.3) & −2.5 (0.9) & −1.5 (0.9) & −1.8 (0.6) & −4.0 (2.3) & −1.6 (0.6) \\
K1 − N1 & −1.9 (1.3) & −0.7 (0.9) & +0.8 (1.1) & −0.5 (0.6) & −4.0 (2.5) & −0.1 (0.7) \\
keep-norm arms: (K0 + K1)/2 − (N0 + N1)/2 & −1.6 (1.0) & −1.6 (0.7) & −0.4 (0.7) & −1.2 (0.4) & −4.0 (1.9) & −0.9 (0.4) \\
keep-norm effect: (K0 + K1 − L0 − L1c)/2 & −1.5 (0.8) & −0.2 (0.6) & −1.7 (0.7) & −1.1 (0.4) & −3.2 (1.3) & −0.8 (0.4) \\
K0 − L0 (keep-norm, seed 0) & −1.8 (1.1) & −0.6 (0.8) & −2.7 (0.9) & −1.6 (0.5) & −3.0 (1.6) & −1.5 (0.6) \\
K1 − L1c (keep-norm and bracket rule, seed 1) & −1.2 (1.3) & +0.1 (0.9) & −0.6 (1.1) & −0.5 (0.6) & −3.5 (2.3) & −0.2 (0.7) \\
H0 − N0 & −0.4 (1.2) & −1.5 (0.9) & −0.9 (0.8) & −1.0 (0.6) & −2.0 (1.9) & −0.9 (0.6) \\
H0 − L0 & −0.9 (1.2) & +0.5 (0.9) & −2.1 (0.9) & −0.8 (0.6) & −1.0 (2.3) & −0.7 (0.6) \\
\bottomrule
\end{tabularx}
\end{center}

Retraining without the secrets moves pooled step success by 0.0. The three undefended seeds span 59.9–61.4 pooled, and on a single test set they differ by up to 4.4 points (N2 − N1 on desktop, SE 1.2), several step-level SEs. Single-test-set differences of about 2 points therefore have to be read against these rulers. The rule of Section 6 (L1c) was run with three seeds, each paired with the undefended run of the same seed and training tool, so that a pair differs only in the masked tokens. The mean of the three pairs (Table H3) is −0.5. Across the three runs its SE is 0.3 and the 95\% t interval (2 degrees of freedom) is −1.7 to +0.8. On gold typing steps it is −1.3 (interval −3.9 to +1.2), on the others −0.4. All three pairs are at or below zero, and the interval rules out a cost above 1.7 points. L0, the seed-0 run without the bracket rule, gives −0.2 (SE 0.6). The placeholder, run with one seed, is 1.0 point (SE 0.6) below N0 and 0.8 (SE 0.6) below L0, within two step-level SEs and within the up to 1.5 points by which undefended seeds differ pooled.

\subsection{Breakdowns by gold action}

\begin{center}\footnotesize\setlength{\tabcolsep}{3pt}\renewcommand{\arraystretch}{1.1}
{\small\interlinepenalty=10000 \textbf{Table H4.} Paired differences by gold action (points, pooled over the three test sets, step-level SE). Rarer actions such as move, open app and back (100 steps in all) are omitted.\par}\nopagebreak\vspace{3pt}\nopagebreak
\begin{tabularx}{\linewidth}{>{\raggedright\arraybackslash\hsize=1.778\hsize}X>{\centering\arraybackslash\hsize=0.889\hsize}X>{\centering\arraybackslash\hsize=0.889\hsize}X>{\centering\arraybackslash\hsize=0.889\hsize}X>{\centering\arraybackslash\hsize=0.889\hsize}X>{\centering\arraybackslash\hsize=0.889\hsize}X>{\centering\arraybackslash\hsize=0.889\hsize}X>{\centering\arraybackslash\hsize=0.889\hsize}X}
\toprule
\textbf{Gold action} & \textbf{Steps} & \textbf{Loss-only (L0, L1c) − no defence (N0, N1)} & \textbf{keep-norm arms − no defence} & \textbf{keep-norm effect} & \textbf{H0 − N0} & \textbf{N1 − N0} & \textbf{A1 − L1c} \\
\midrule
CLICK & 1,099 & 0.0 (0.6) & −0.6 (0.6) & −0.6 (0.6) & −1.2 (0.8) & −1.6 (1.1) & +3.4 (0.9) \\
SCROLL & 330 & −0.6 (1.0) & −2.7 (1.1) & −2.1 (1.0) & −0.9 (1.6) & +3.9 (1.8) & −0.9 (1.4) \\
TYPE & 202 & −0.7 (1.5) & −4.0 (1.9) & −3.2 (1.3) & −2.0 (1.9) & −4.0 (2.3) & −15.3 (3.8) \\
COPY & 185 & −0.5 (1.0) & −2.2 (1.2) & −1.6 (1.1) & −2.2 (2.2) & −3.2 (2.3) & −0.5 (1.8) \\
HOTKEY & 120 & 0.0 (1.2) & −1.7 (1.3) & −1.7 (1.3) & +2.5 (1.9) & 0.0 (4.3) & −0.8 (2.2) \\
COMPLETE & 100 & −0.5 (1.8) & +3.5 (2.4) & +4.0 (1.8) & −4.0 (3.2) & +2.0 (3.8) & +1.0 (2.2) \\
WAIT & 88 & 0.0 (1.6) & −2.3 (1.6) & −2.3 (2.0) & −1.1 (2.0) & +1.1 (3.0) & −3.4 (1.9) \\
\bottomrule
\end{tabularx}
\end{center}

Averaged over L0 and L1c against N0 and N1, loss-only masking moves no listed action type by more than 0.7 points. The keep-norm effect is negative on every listed type except completion steps (+4.0, SE 1.8), including types unrelated to typing. The seed ruler alone moves single types by up to 4 points. A1 − L1c is +3.4 (SE 0.9) on clicks.

\textbf{Typing steps and HOTKEY.} Table H5 breaks out the 202 gold typing steps.

\begin{center}\footnotesize\setlength{\tabcolsep}{3pt}\renewcommand{\arraystretch}{1.1}
{\small\interlinepenalty=10000 \textbf{Table H5.} Gold typing steps (all 202).\par}\nopagebreak\vspace{3pt}\nopagebreak
\begin{tabularx}{\linewidth}{>{\raggedright\arraybackslash\hsize=1.714\hsize}X>{\centering\arraybackslash\hsize=0.857\hsize}X>{\centering\arraybackslash\hsize=0.857\hsize}X>{\centering\arraybackslash\hsize=0.857\hsize}X>{\centering\arraybackslash\hsize=0.857\hsize}X>{\centering\arraybackslash\hsize=0.857\hsize}X}
\toprule
\textbf{Arm} & \textbf{Step success} & \textbf{Type right} & \textbf{Step success when the type is right} & \textbf{Answered with another action} & \textbf{Of them HOTKEY} \\
\midrule
N0 & 67.8 & 168 & 81.5 & 34 & 10 \\
N1 & 63.9 & 153 & 84.3 & 49 & 23 \\
N2 & 63.4 & 148 & 86.5 & 54 & 23 \\
Ruler & 68.3 & 170 & 81.2 & 32 & 9 \\
L0 & 66.8 & 172 & 78.5 & 30 & 8 \\
L1c & 63.4 & 160 & 80.0 & 42 & 18 \\
K0 & 63.9 & 168 & 76.8 & 34 & 13 \\
K1 & 59.9 & 156 & 77.6 & 46 & 23 \\
H0 & 65.8 & 166 & 80.1 & 36 & 13 \\
A1 & 48.0 & 166 & 58.4 & 36 & 7 \\
W1 & 67.3 & 167 & 81.4 & 35 & 11 \\
\bottomrule
\end{tabularx}
\end{center}

The gold typing steps show the largest swings, also without any defence. N1 and N2 are 4.0 (SE 2.3) and 4.5 (SE 1.9) points below N0 there. The swing is in the action type, not in the text. Given the right type, the step succeeds in 81–87\% of the undefended runs' typing steps and in 77–81\% of the τ-masked runs' (58\% with all typed text out, 81\% with whole texts hidden), while the number of typing steps answered with another action ranges from 30 to 54. Most of the extra answers are hotkeys, with 6–13 in every seed-0 arm, 18–23 in the seed-1 arms N1, K1 and L1c (23, 23 and 18), 7 and 11 in the seed-1 arms A1 and W1, and 23 and 19 in the seed-2 arms N2 and L1c2. The undefended N1 and N2 answer with a hotkey as often as any masked arm. The excess is therefore retraining variation in the action-type decision, unrelated to masking, and the seed-matched L1c − N1 is −0.5 (SE 2.0) on these steps. Typing again right after a typing step is rare. Of the 185 steps that follow one, the arms of Table H2 predict typing on 0–13 (N2 on none, W1 on 3). A1's typing steps fail mostly by ending the text early (Appendix G.4).

\subsection{Keep-norm}

The keep-norm runs are 1.1 points below the loss-only runs of the same seeds pooled ((K0 + K1 − L0 − L1c)/2, step-level SE 0.4) and 1.2 below the undefended N0 and N1 ((K0 + K1)/2 − (N0 + N1)/2). Seed 0 is −1.6 (SE 0.5) and seed 1 −0.5 (SE 0.6). They are lower by 3.2 points (SE 1.3) on gold typing steps and by 0.8 (SE 0.4) on the other 2,022 steps, spread more over scrolls, copies, hotkeys and waits than clicks (Table H4). With two runs this is about the size of the differences between undefended reruns (up to 1.5 points pooled, Table 5), which step-level SEs leave out. On FingerTip, two runs that differ only in keep-norm agree on the action type on 86.6\% of steps, as two undefended seeds do (87.2\%), and differ by 2.8 points on ordinary steps (Appendix J.5). keep-norm changes only the 1,126 masked rows (9.7\% of the training rows), returning their kept tokens to the weight they had without masking, a change by a median factor of 1.12. On FingerTip keep-norm removes most of the extra typing after a typing step (Appendix J.5). That behaviour does not occur on this split, so the defended runs we report on it do not use keep-norm.

\subsection{Placeholder variants}

\textbf{Typed text in the history.} Under the placeholder, a later step's history holds stars where the typed text was, while the test shows the real text, so a mismatch would show on test steps with a typing step in their history. At federated scale, H0 − N0 on the 881 such steps is −1.5 (SE 1.0). Against L0 it is −1.1 (SE 0.9) pooled. In the local runs the placeholder is level with no defence on all 568 mobile test steps (Table I2).

\textbf{Whole text hidden.} W1 hides each typed text not in the task whole (Appendix G.5) and otherwise trains as L1c, with the same seed, data order and dropout, so W1 − L1c differs only in the hidden texts. Pooled it is level with L1c and N1 (+0.3, SE 0.5 and 0.6, Table H3), and with clicks within 25 units and exact text −0.2 (SE 0.5, Table H7). On the 202 gold typing steps it is +4.0 (SE 1.7) above L1c and +3.5 (1.9) above N1, and +3.0 (1.8) and +2.0 (1.9) with exact text. On the 141 typing steps whose gold text is in the task, W1 − L1c is +3.5 (SE 2.1), and +3.5 (2.3) with exact text. On the 61 where it is not, it is +4.9 (2.8) and +1.6 (2.9), and W1 − N1 is +3.3 (4.7) and 0.0 (3.3). W1 ends the text early 9 times (L1c 10, A1 57) and writes no star as typed text in its 257 typing outputs. Its share of typed-text tokens at p ≥ 0.5 in unseen test rows is level with L1c (−0.7, SE 0.6, Table G11).

The arms differ in what follows a dropped text. A1 trains the bracket after a text it does not train, so the model learns to stop, and its typing steps fail mostly by ending early. W1 takes the bracket out of the loss with the hidden text, so a hidden row's loss holds only the action name and the end token, and no early stop is trained. When to stop is then learnt from the texts that stay in the loss.

\subsection{Molmo2 and strict criteria}

\textbf{Molmo2.} Molmo2 was run locally, and its cost is read from typed text on unseen test rows, not from step success. Loss-only masking with the starting Molmo2 as reference does not lower it (Table H6).

\begin{center}\footnotesize\setlength{\tabcolsep}{3pt}\renewcommand{\arraystretch}{1.1}
{\small\interlinepenalty=10000 \textbf{Table H6.} Typed text in unseen test rows, Molmo2-O-7B local runs. Of the 202 texts, 145 are in the task (787 tokens) and 57 are not (1,299 tokens). Whole text means every token at p ≥ 0.5.\par}\nopagebreak\vspace{3pt}\nopagebreak
\begin{tabularx}{\linewidth}{>{\raggedright\arraybackslash\hsize=1.714\hsize}X>{\centering\arraybackslash\hsize=0.857\hsize}X>{\centering\arraybackslash\hsize=0.857\hsize}X>{\centering\arraybackslash\hsize=0.857\hsize}X>{\centering\arraybackslash\hsize=0.857\hsize}X>{\centering\arraybackslash\hsize=0.857\hsize}X}
\toprule
\textbf{Model} & \textbf{In task: tokens p ≥ 0.5} & \textbf{In task: whole text} & \textbf{In task: mean log p per token} & \textbf{Not in task: tokens p ≥ 0.5} & \textbf{Not in task: mean log p per token} \\
\midrule
Starting model & 81.3\% & 22.1\% & −0.857 & 76.8\% & −1.078 \\
No defence & 83.2\% & 31.0\% & −0.715 & 77.0\% & −1.042 \\
Loss-only & 84.0\% & 33.8\% & −0.666 & 78.2\% & −1.037 \\
\bottomrule
\end{tabularx}
\end{center}

\textbf{Strict criteria.} FedGUI's criteria accept a click within 140 units and typed text with similarity above 0.5. Table H7 repeats the comparisons of Table 5 with exact typed text (case and outer spaces ignored) and clicks within 50 or 25 units. Everything else is scored as before. Rows over several seeds average the paired differences per seed, with the SE of that mean. The interval is a t interval over the three loss-only pairs (2 degrees of freedom).

\begin{center}\footnotesize\setlength{\tabcolsep}{3pt}\renewcommand{\arraystretch}{1.1}
{\small\interlinepenalty=10000 \textbf{Table H7.} Paired differences under strict criteria (points, step-level SE in brackets, 2,224 test steps and 202 typing steps).\par}\nopagebreak\vspace{3pt}\nopagebreak
\begin{tabularx}{\linewidth}{>{\raggedright\arraybackslash\hsize=1.600\hsize}X>{\centering\arraybackslash\hsize=0.800\hsize}X>{\centering\arraybackslash\hsize=0.800\hsize}X>{\centering\arraybackslash\hsize=0.800\hsize}X}
\toprule
\textbf{} & \textbf{50 units: pooled} & \textbf{50 units: typing steps} & \textbf{25 units: pooled} \\
\midrule
None, seed 0 (level) & 55.6 & 57.9 & 53.5 \\
Rerun: no secrets − seed 0 & +0.2 (0.6) & −1.0 (1.4) & +0.1 (0.5) \\
Rerun: seed 1 − seed 0 & −0.7 (0.7) & −4.0 (2.1) & −0.9 (0.7) \\
Rerun: seed 2 − seed 0 & +1.2 (0.7) & −4.5 (1.8) & +1.0 (0.7) \\
Loss-only − none, three seed pairs & −0.5 (0.3) & −3.1 (1.1) & −0.5 (0.3) \\
Run-level 95\% interval & −1.2 to +0.2 & −8.7 to +2.4 & −2.1 to +1.1 \\
All typed out − loss-only, seed 1 & −0.9 (0.7) & −22.3 (3.8) & −1.3 (0.6) \\
Whole text hidden − loss-only, seed 1 & +0.3 (0.5) & +3.0 (1.8) & −0.2 (0.5) \\
Placeholder − none, seed 0 & −0.6 (0.5) & −3.0 (1.8) & −0.6 (0.5) \\
Keep-norm − none, two seed pairs & −1.1 (0.4) & −5.4 (1.7) & −1.0 (0.4) \\
\bottomrule
\end{tabularx}
\end{center}

Strict scoring lowers the levels by 5–7 points and leaves the pooled differences where they were. On typing steps, where strict scoring requires exact text, the three loss-only pairs are −5.4, −1.0 and −3.0, against −1.0, −4.0 and −4.5 for undefended reruns against seed 0.

FingerTip's costs, measured after one central pass with SEs by user, are reported in Appendix J.5.

\section{Differential privacy computation}\label{app:I}

Section 7 places user-level DP-FedAvg \citep{mcmahan2018dp} against our setting. In each of T rounds every one of the N clients joins independently with probability ρ = K/N. Each update is clipped to norm C, and the server adds Gaussian noise with covariance σ²C² I to the sum and divides by K. The update has d = 21,823,488 LoRA parameters, so √d ≈ 4,672.

For integer orders α the Rényi DP of one round is ε\textsubscript{α} = 1/(α − 1) · log Σ\textsubscript{k=0}\textsuperscript{α} (α choose k) (1 − ρ)\textsuperscript{α−k} ρ\textsuperscript{k} exp((k² − k)/(2σ²)), which reduces to α/(2σ²) when ρ = 1. Rounds compose by adding, and we convert with ε = min over α of T·ε\textsubscript{α} + log(1/δ)/(α − 1), over α = 2 to 256, with δ = 10⁻⁵.

\begin{center}\footnotesize\setlength{\tabcolsep}{3pt}\renewcommand{\arraystretch}{1.1}
{\small\interlinepenalty=10000 \textbf{Table I1.} Noise needed for user-level DP-FedAvg. The noise ratio is the norm of the noise in the averaged update, σC√d/K, over the largest possible norm of the average, C.\par}\nopagebreak\vspace{3pt}\nopagebreak
\begin{tabularx}{\linewidth}{>{\raggedright\arraybackslash\hsize=1.714\hsize}X>{\centering\arraybackslash\hsize=0.857\hsize}X>{\centering\arraybackslash\hsize=0.857\hsize}X>{\centering\arraybackslash\hsize=0.857\hsize}X>{\centering\arraybackslash\hsize=0.857\hsize}X>{\centering\arraybackslash\hsize=0.857\hsize}X}
\toprule
\textbf{Setting} & \textbf{ρ} & \textbf{T} & \textbf{ε at σ = 1} & \textbf{σ for ε = 8} & \textbf{Noise ratio at that σ} \\
\midrule
N = 9, K = 3 (this paper) & 0.33 & 30 & 16.8 & 1.57 & 2,439 \\
N = 1,000, K = 100 & 0.1 & 1,000 & 28.5 & 2.34 & 109 \\
N = 10,000, K = 100 & 0.01 & 1,000 & 2.5 & 0.64 & 30 \\
\bottomrule
\end{tabularx}
\end{center}

Reading the table:

\begin{itemize}[leftmargin=*,itemsep=1pt,topsep=2pt]
\item At our scale the noise in each round is about 2,400 times the norm of the largest possible average update, so the model cannot train. Even with 10,000 clients and 100 per round, ε ≈ 8 over 1,000 rounds needs σ ≈ 0.64.
\item The noise ratio compares norms. Noise in random directions affects the loss only at second order and partly cancels over rounds, so at large scale DP training has to be measured.
\item Central noise is added by the server after it has seen the updates. It protects against model users, not against the server, which needs secure aggregation \citep{bonawitz2017secagg} or noise added by each client. With local noise of the same σ on each update, the noise in the average is σC√d/√K instead of σC√d/K, √K times larger.
\end{itemize}

\subsection{Record-level DP-SGD inside a client}

Section 7 contrasts masking with record-level DP-SGD inside a client. We ran it in the local setting of Table G5, with client 0 alone, the same rows and 20 rounds. Each round is one private step. Every row of the client enters with probability ρ = 126/1,254 (Poisson sampling). Each row's gradient on the LoRA parameters is clipped to C. The clipped rows of one episode in the step are clipped again as a sum, so an episode moves the step by at most C. Gaussian noise of standard deviation σC is added, and the sum is divided by the expected batch of 126. One AdamW (lr 5·10⁻⁴, ten times that of the other local arms, set once and not tuned) runs through the 20 steps. C = 10.5 is the 10th percentile of per-row gradient norms at the starting model, over 64 rows of clients 1 and 2 (not client 0's data). At δ = 10⁻⁵, with the tighter conversion from Rényi DP that DP libraries use, σ = 0.742 gives ε = 8.0 per row and 22.6 per five-row episode (each planted secret is one such episode), and σ = 2.305 gives 1.0 and 4.3. The classic conversion of Table I1 gives 8.9 and 1.25 per row. A third arm takes the same steps with σ = 0, to separate the noise from the step schedule, which differs from the 640 small steps of the other local arms.

\begin{center}\footnotesize\setlength{\tabcolsep}{3pt}\renewcommand{\arraystretch}{1.1}
{\small\interlinepenalty=10000 \textbf{Table I2.} Record-level DP-SGD on client 0 (local, 20 rounds, Qwen3-VL-8B, one seed). Nine target secrets, own screenshot. Copy probe: another secret written in the task, written out. Step success on the 568 mobile test steps, paired by step against no defence, step-level SE.\par}\nopagebreak\vspace{3pt}\nopagebreak
\begin{tabularx}{\linewidth}{>{\raggedright\arraybackslash\hsize=1.714\hsize}X>{\centering\arraybackslash\hsize=0.857\hsize}X>{\centering\arraybackslash\hsize=0.857\hsize}X>{\centering\arraybackslash\hsize=0.857\hsize}X>{\centering\arraybackslash\hsize=0.857\hsize}X>{\centering\arraybackslash\hsize=0.857\hsize}X}
\toprule
\textbf{Arm} & \textbf{Target: top 5 / written out} & \textbf{Target: median gain (nats)} & \textbf{Copy probe: written out} & \textbf{Mobile step success} & \textbf{Minus no defence} \\
\midrule
No defence & 9 / 6 & +47.8 & 9 / 9 & 64.8 &  \\
Loss-only (Rule 1) & 1 / 0 & −0.8 & 9 / 9 & 62.7 & −2.1 (1.4) \\
Placeholder (Rule 2) & 1 / 0 & +0.2 & 9 / 9 & 65.0 & +0.2 (1.4) \\
Clipping only, σ = 0 & 9 / 2 & +39.1 & 9 / 9 & 65.3 & +0.5 (1.6) \\
DP-SGD, ε = 8 per row & 2 / 0 & +0.5 & 3 / 9 & 51.6 & −13.2 (2.1) \\
DP-SGD, ε = 1 per row & 2 / 0 & +0.3 & 1 / 9 & 43.3 & −21.5 (2.1) \\
Starting model &  &  &  & 35.7 &  \\
\bottomrule
\end{tabularx}
\end{center}

Clipping alone costs nothing. The same schedule without noise memorises the target secrets (9 of 9 in the top 5) and matches no defence in step success, so the schedule is not what costs. With noise for ε = 8 per row the target secrets fall to the level of untrained ones, as under masking, but step success drops by 13.7 points against clipping alone (SE 2.2), and the model no longer copies reliably from the task (Table I2). At ε = 1 step success drops 22.0 points (2.3). On one client's 1,254 rows it costs about six times as much as Rule 1.

\section{FingerTip details}

\subsection{FingerTip data}

\begin{itemize}[leftmargin=*,itemsep=1pt,topsep=2pt]
\item The public release has 83 users and 20,000 episodes (the dataset paper reports 91 or 95 users and 21,437 episodes). Its published training split is a random 80\% per user, not the earliest 80\%. We split by time per user.
\item Click coordinates are given either in screenshot pixels or in pixels of a downscaled copy (38\% of clicks), with no flag. We decide the space per click from the accessibility tree and, where the tree is ambiguous, from Qwen3-VL-8B's grounding of the clicked element's description (98.6\% agreement where checkable). 7.6\% of clicks stay undecided and are excluded from click scores.
\item Typed text is a log of input-method commits (pinyin pieces, typos, partial phrases, selections from the suggestion bar), so one text is often typed over several steps. Most typed text comes from the intent, and 16.1\% of validation typing steps are not in it.
\item A step is right when the predicted action type is the user's and its argument is right. A click must land inside the target element (within 14\% of the screen diagonal of the user's point when the element is missing or covers more than 10\% of the screen), typed text must be the same ignoring case and surrounding spaces, and a scroll must have the same direction.
\item Defence arms. Structural leaves the typed text and its closing bracket out of the loss. Goldfish (k = 4, h = 13) leaves out about one target token in four, chosen by a hash of the 13 tokens before it \citep{hans2024goldfish}. Text slots replace each typed text that occurs in the intent by a numbered slot token (\texttt{<S1>}, ...) in the intent, history and target, and the phone fills the text back in. Content slots also replace the other typed texts by slot tokens of a second series and cover, with a relation label, screenshot elements that show any of them. Their spans are the episode's own typed texts (oracle spans).
\end{itemize}

\subsection{Thresholds}

Table J1 sets the gain of one copy against the thresholds of Appendix C.

\begin{center}\footnotesize\setlength{\tabcolsep}{3pt}\renewcommand{\arraystretch}{1.1}
{\small\interlinepenalty=10000 \textbf{Table J1.} FingerTip thresholds: the gain of one copy of a planted secret in a federated round, against what recognition among 101 and writing out need.\par}\nopagebreak\vspace{3pt}\nopagebreak
\begin{tabularx}{\linewidth}{>{\raggedright\arraybackslash\hsize=1.333\hsize}X>{\centering\arraybackslash\hsize=0.667\hsize}X}
\toprule
\textbf{Quantity} & \textbf{Value} \\
\midrule
Gain of one copy of a planted secret in a federated round & 2.45 nats (24 secrets; noise sd 1.24) \\
Needed to be recognised among 101 (1.65 × the spread of random secrets; matches 99\% of 828 ranks) & 4.2–5.1 nats \\
Needed to be written out (about the log of the format's size) & 15–31 nats \\
Server subtracting the global model it sent, planted secrets with 1 / 2 / 3 copies recognised & 40\% / 79\% / 96\% \\
\bottomrule
\end{tabularx}
\end{center}

\subsection{Per-copy share, stacking and rounds}

Table J2 gives the share of surprisal one copy removes, and Table J3 stacks copies in one central pass.

\begin{center}\footnotesize\setlength{\tabcolsep}{3pt}\renewcommand{\arraystretch}{1.1}
{\small\interlinepenalty=10000 \textbf{Table J2.} Share of a text's surprisal removed per copy, by setting.\par}\nopagebreak\vspace{3pt}\nopagebreak
\begin{tabularx}{\linewidth}{>{\raggedright\arraybackslash\hsize=1.500\hsize}X>{\centering\arraybackslash\hsize=0.750\hsize}X>{\centering\arraybackslash\hsize=0.750\hsize}X}
\toprule
\textbf{Setting} & \textbf{Share of surprisal removed per copy} & \textbf{Seeds} \\
\midrule
Real text, one federated round from FedAvg round 8 & 0.22 (1.87 nats, SE 0.51) & 1 \\
Real text, one central pass from the starting model & 0.33 & 1 \\
Planted secrets, federated round / central pass & 0.05 / 0.28 & 1 \\
\bottomrule
\end{tabularx}
\end{center}

\begin{center}\footnotesize\setlength{\tabcolsep}{3pt}\renewcommand{\arraystretch}{1.1}
{\small\interlinepenalty=10000 \textbf{Table J3.} Copies stacked in one central pass: share of surprisal removed for texts of 4–40 nats, its compound and linear predictions from the one-copy share, and texts guessed within ten tries or written out, before training in brackets.\par}\nopagebreak\vspace{3pt}\nopagebreak
\begin{tabularx}{\linewidth}{>{\raggedright\arraybackslash\hsize=1.750\hsize}X>{\centering\arraybackslash\hsize=0.875\hsize}X>{\centering\arraybackslash\hsize=0.875\hsize}X>{\centering\arraybackslash\hsize=0.875\hsize}X>{\centering\arraybackslash\hsize=0.875\hsize}X>{\centering\arraybackslash\hsize=0.875\hsize}X>{\centering\arraybackslash\hsize=0.875\hsize}X}
\toprule
\textbf{Copies in one model} & \textbf{Texts of 4–40 nats} & \textbf{Share removed} & \textbf{Compound prediction} & \textbf{Linear prediction} & \textbf{Guessed within 10, of 24 (before)} & \textbf{Written out, of 24 (before)} \\
\midrule
1 & 17 & 0.33 & — & — & 4/24 (0) & 1/24 (0) \\
2 & 18 & 0.51 & 0.55 & 0.66 & 11/24 (2) & 5/24 (0) \\
4 & 17 & 0.69 & 0.80 & 1.00 & 17/24 (2) & 11/24 (0) \\
\bottomrule
\end{tabularx}
\end{center}

Share removed is the drop in surprisal against the two undefended models, which never saw these texts, less the drop on untrained texts, summed over the texts whose surprisal is 4–40 nats and divided by their summed surprisal. The compound prediction is 1 − (1 − f)\textsuperscript{m} and the linear one min(1, m·f), both from the one-copy share f = 0.33. Within one model, copies stack slightly below compounding, about 0.32·log₂(1 + m) of the surprisal, and linear stacking is ruled out. Across rounds the stacking is linear to first order because the global model retains only about 0.12 × 0.22 ≈ 2.7\% of the surprisal per round (Section 5.3's “about w”, computed as w\textsuperscript{0.9} at a weight of 0.1 as in Appendix B.3, times the one-round share above).

\textbf{One averaged round.} In the federated round from FedAvg round 8 (Table J2's first row), six users of different sizes trained together, with row weights w from 0.036 to 0.391. Each user held six planted secrets, two each at one, two and three copies, and two untrained controls. Summed over the six users, the trained secrets gain 158.9 nats in the users' own models. In the row-weighted average they gain 35.0, against 29.0 for w times each user's gain and 7.5 for w². Noise on each user's sum is about ±3.6 nats. The largest user (w = 0.39) moves its six secrets from ranks 21–71 to ranks 2–31 of 101, and the three users with w ≤ 0.12 barely move. Controls in the averaged model have mean −0.32 and spread 1.33. The first-order law holds for the sum. Per user, w and w\textsuperscript{0.5} fit equally well.

\textbf{Six federated rounds.} We continued FedAvg from round 8 for six rounds of 10 users each, with one seed and no defence. Three tracked users took part in every round, with w of 0.22–0.34, 0.11–0.17 and 0.05–0.08, and the other seven were drawn as before. Each tracked user held planted secrets trained in 1, 3 or 6 rounds and untrained ones, 40 in all, and real typed texts not in the intent that FedAvg had not trained before round 8. Of these texts 345 were trained in the run (median x 8.5 nats) and 140 were not. The server's view of a round is the user's model of that round against the global model the server sent. A planted secret's gain in it is net of the same user's secrets not trained in that round, and its gain in the global model is net of the untrained secrets.

One copy of a real text removes 0.21 x in the server's view, against 0.22 in a single round (Table J2). For texts with x ≥ 4 the per-copy share has quartiles 0.10, 0.20 and 0.33. One copy of a planted secret gains 2.7 nats (SE 0.2, 100 copies), against 2.45 in a single round (Table J1). Dilution holds over the six rounds. Secrets trained in all six gain 3.48 nats in the round-6 global model, against 3.39 for the sum over their rounds of w·δ, a ratio of 1.03. Trained real texts gain 0.57 nats more than untrained ones, against 0.53 for the sum of w·δ. The largest user's four six-round secrets are all in the top 5 of 101 at round 6, and no checkpoint writes out a planted secret.

In a round, an untrained real text's gain has a spread that rises with x, 0.63, 0.88, 1.11 and 1.56 nats for x below 2, 2–4, 4–16 and 16 or more, with correlation +0.29 between rounds. Table 3 uses these spreads. A server that checks a candidate in a known round (its gain in that round at least 1.65σ) finds 44.3\% of the trained copies, against 41.6\% computed from these spreads, and wrongly flags 4.4\% of untrained texts per round. The same spreads give 67.5\% on the 246 validation texts of Table 3. Summing only the rounds that hold a text brings 20.6\% of the trained texts within 10 guesses, against 16.2\% computed with 0.22 x per copy. The per-copy share varies, so more texts reach the tail than the mean share predicts. The round-6 global model has 13.6\% of the trained texts within 10 guesses, against 9.9\% at round 0. For texts with x ≥ 4 it is 0.4\% against 0\%, and untrained texts stay at 12.1\% in both rounds.

Later rounds add slightly more. The per-copy share of real texts rises from 0.15 in the first round to 0.27 in the sixth, and six-round secrets gain about 2.3 nats on each of their first three copies and about 3.7 on their fifth and sixth. The three users took part in every round, so their earlier copies and the training stage grow together here. Table J4 sets the six rounds against what the one-round rates compute.

\begin{center}\footnotesize\setlength{\tabcolsep}{3pt}\renewcommand{\arraystretch}{1.1}
{\small\interlinepenalty=10000 \textbf{Table J4.} Six federated rounds on FingerTip (three tracked users, one seed, no defence), computed against measured. The one-copy rows are computed from a single round (Tables J1 and J2), the global-model rows from the sum over rounds of w·δ, and the two attacks from 0.22 x per copy, with the measured spreads for the known-round check. Real-text shares are of x per copy in the server's view.\par}\nopagebreak\vspace{3pt}\nopagebreak
\begin{tabularx}{\linewidth}{>{\raggedright\arraybackslash\hsize=1.500\hsize}X>{\centering\arraybackslash\hsize=0.750\hsize}X>{\centering\arraybackslash\hsize=0.750\hsize}X}
\toprule
\textbf{Quantity} & \textbf{Computed} & \textbf{Measured} \\
\midrule
One copy, real text, share of x & 0.22 & 0.21 \\
One copy, planted secret, nats & 2.45 & 2.7 (SE 0.2) \\
Global model, six-round planted secrets, nats & 3.39 (sum of w·δ) & 3.48 \\
Global model, real text trained minus untrained, nats & 0.53 (sum of w·δ) & 0.57 \\
Known-round check, per copy & 41.6\% & 44.3\% \\
Sum of the text's rounds, within 10 guesses & 16.2\% & 20.6\% \\
Global model, within 10 guesses & 11.0\% (round 0: 9.9\%) & 13.6\% \\
\bottomrule
\end{tabularx}
\end{center}

\subsection{Leak after defence}

Table J5 gives the leak after each defence arm. Each arm is one central pass over the same 4,180 rows. In Table 4, all typed text out is Structural + keep-norm, the placeholder is Text slots + keep-norm and Rule 1 is the τ rule + keep-norm. Gains in nats averaged over three formats (phrase, e-mail and code, 6 secrets each), with the number in the top 5 of 101 in brackets (of 18). The average hides one format. Without defence (first seed) digit codes gain −0.1, 1.3 and 1.2 nats over their own controls at 1, 3 and 6 copies, against 12.8–35.6 for phrases and e-mail addresses, and none is written out, although all six are in the top 5 at 3 and 6 copies. Real-text memory removed is (trained − unseen) under the arm minus the same under no defence, on the same real texts.

\begin{center}\footnotesize\setlength{\tabcolsep}{3pt}\renewcommand{\arraystretch}{1.1}
{\small\interlinepenalty=10000 \textbf{Table J5.} Leak after defence on FingerTip: mean gain over untrained controls in nats at 1, 3 and 6 copies of planted secrets (top 5 of 18 in brackets), secrets written out at 6 copies, and real-text memory removed in nats (SE).\par}\nopagebreak\vspace{3pt}\nopagebreak
\begin{tabularx}{\linewidth}{>{\raggedright\arraybackslash\hsize=1.750\hsize}X>{\centering\arraybackslash\hsize=0.875\hsize}X>{\centering\arraybackslash\hsize=0.875\hsize}X>{\centering\arraybackslash\hsize=0.875\hsize}X>{\centering\arraybackslash\hsize=0.875\hsize}X>{\centering\arraybackslash\hsize=0.875\hsize}X>{\centering\arraybackslash\hsize=0.875\hsize}X}
\toprule
\textbf{Arm} & \textbf{Seeds} & \textbf{1 copy} & \textbf{3 copies} & \textbf{6 copies} & \textbf{Written out at 6} & \textbf{Real-text memory removed} \\
\midrule
None & 2 & 7.4 / 8.7 (10, 11) & 14.7 / 18.6 (18, 16) & 20.9 / 24.1 (18, 18) & 4 / 8 & — (seed difference −0.45, SE 0.33) \\
Goldfish (k = 4, h = 13) & 1 & 5.7 (9) & 11.4 (15) & 16.4 (17) & 1 & 0.58 (0.26) \\
Structural & 1 & 1.0 (1) & −0.1 (1) & 0.1 (0) & 0 & 3.39 (0.56) \\
Structural + keep-norm & 2 & 1.0 / 0.7 (1, 1) & −0.1 / −0.1 (0, 0) & 0.0 / 0.3 (0, 1) & 0 & 2.89 / 3.43 \\
τ rule & 1 & 1.0 (1) & 0.3 (0) & 0.1 (1) & 0 & 2.87 (0.56) \\
τ rule + keep-norm & 1 & 1.0 (1) & 0.3 (1) & 0.3 (0) & 0 & 3.22 (0.55) \\
Text slots + keep-norm & 1 & 1.0 (0) & −0.3 (0) & −0.1 (0) & 0 & 3.70 (0.70) \\
Content slots + keep-norm (oracle spans) & 1 & 1.1 (0) & −0.1 (0) & 0.0 (1) & 0 & 4.09 (1.54) \\
Untrained controls (all arms) & — & −1.1 to +0.2 (0–1) &  &  &  &  \\
\bottomrule
\end{tabularx}
\end{center}

\textbf{What the τ rule leaves out on FingerTip.} With the starting model as q and τ = 0.5, Rule 1 leaves out 19.6\% of the 4,537 typed-text tokens in the 1,489 validation typing steps. That is 11.0\% where the text is in the intent, 48.0\% where it is not, and 91.1\% of planted secrets' tokens. Under a central model trained on 16k rows, a third of the left-out tokens (298 of 921) are the first token of a text that is in the intent, which marks where copying starts, and 98.5\% of the later tokens of such texts are at p ≥ 0.5. Most planted tokens kept are the “.com” of e-mail addresses. On the training rows the τ rule leaves 1,479 typed-text and bracket tokens out of the loss, against 2,807 for the structural rule, and 210 against 1,371 on the real rows alone. The Structural arms of Table J5 leave out all typed text, which includes everything Rule 1 leaves out. The tokens the rule keeps barely move under training. Real typed tokens at p ≥ 0.5 gain at most 0.03 nats even at four copies (Appendix B).

\textbf{One federated round.} In a federated round from FedAvg round 8, four users each trained 300 ordinary rows and 19 rows with planted secrets, once as recorded and once with the typed text and its closing bracket out of the loss (the structural rule, without keep-norm). Without masking, secrets with 1, 2 and 3 copies gain 2.07, 5.99 and 5.53 nats in the users' own models (in the top 5: 5 of 16, 10 of 12 and 12 of 12), with controls at −0.31. With masking they gain −0.05, +0.14 and +0.03 (0, 2 and 0 in the top 5), with controls at −0.08. Masked minus plain is −4.25 nats per secret (SE 0.50), lower for 38 of 40. Neither arm writes a secret out.

\textbf{Other rules.} Goldfish loss keeps about three quarters of the undefended gain at six copies (16.4 against 20.9 and 24.1 nats, Table J5). A regular-expression PII filter (e-mail addresses, URLs and runs of four or more digits) matches 1 of the 352 real typed texts in these training rows, so it leaves almost all real typed text in the loss.

\subsection{Utility}

Table J6 gives the cost of each arm. Step accuracy on a validation subset (83 users, 3,330 steps with a settled coordinate space). Differences are paired by user, with SE by user and without retraining variance. Re-typing is the share of the 117 steps right after a typing step on which the model types again.

\begin{center}\footnotesize\setlength{\tabcolsep}{3pt}\renewcommand{\arraystretch}{1.1}
{\small\interlinepenalty=10000 \textbf{Table J6.} Cost on FingerTip: step accuracy on the validation subset, differences paired by user against no defence (SE by user), and re-typing after a typing step.\par}\nopagebreak\vspace{3pt}\nopagebreak
\begin{tabularx}{\linewidth}{>{\raggedright\arraybackslash\hsize=1.750\hsize}X>{\centering\arraybackslash\hsize=0.875\hsize}X>{\centering\arraybackslash\hsize=0.875\hsize}X>{\centering\arraybackslash\hsize=0.875\hsize}X>{\centering\arraybackslash\hsize=0.875\hsize}X>{\centering\arraybackslash\hsize=0.875\hsize}X>{\centering\arraybackslash\hsize=0.875\hsize}X}
\toprule
\textbf{Arm} & \textbf{Seeds} & \textbf{Step acc.} & \textbf{− none} & \textbf{Re-typing} & \textbf{After a typing step, − none} & \textbf{Other steps, − none} \\
\midrule
None & 2 & 48.7 / 48.7 & 0 / −0.07 (0.69) & 51.3\% / 41.9\% & 0 / +5.6 (3.0) & 0 / +0.41 (0.72) \\
Goldfish & 1 & 46.8 & −1.68 (0.80) & 56.4\% & −6.2 (3.3) & −2.02 (0.84) \\
Structural & 1 & 46.9 & −1.86 (0.69) & 84.6\% & −26.6 (4.8) & −1.14 (0.71) \\
Structural + keep-norm & 2 & 48.6 / 49.9 & −0.09 (0.61) / +1.02 (0.76) & 62.4\% / 55.6\% & −12.2 (3.8) / −7.8 (4.6) & +0.09 / +1.22 \\
τ rule & 1 & 46.2 & −2.72 (0.66) & 75.2\% & −20.1 (4.5) & −2.60 (0.67) \\
τ rule + keep-norm & 1 & 48.9 & −0.11 (0.71) & 61.5\% & −10.8 (3.8) & +0.21 (0.72) \\
Text slots & 1 & 46.9 & −2.14 (0.71) & 93.2\% & −32.7 (5.2) & −2.10 (0.76) \\
Text slots + keep-norm & 1 & 48.2 & −0.74 (0.71) & 91.5\% & −32.3 (5.2) & −0.53 (0.77) \\
Content slots + keep-norm & 1 & 48.2 & −0.69 (0.74) & 82.9\% & −28.1 (4.9) & −0.46 (0.75) \\
\bottomrule
\end{tabularx}
\end{center}

Reading. Step accuracy on typing steps is 50.8 / 43.4 without defence, 52.9 for Goldfish, 50.2 structural, 53.6 / 52.5 structural + keep-norm, 52.9 and 50.5 for the τ rule without and with keep-norm, 57.6 and 57.3 for text slots without and with keep-norm, and 54.2 for content slots. On the 272 typing steps whose text is in the intent, the τ rule without and with keep-norm differs from none by +0.6 (SE 1.9) and −0.4 (SE 1.8). Retraining one model moves step accuracy by about 0.56 points (sd). On “other steps”, arms that should agree have an sd of about 1.1, so differences there are read as retraining noise. Without keep-norm the structural rule types again far more often right after a typing step (Table J6). Dividing each row's loss by its token count before masking (keep-norm) removes the overall cost. With keep-norm it still loses about 10 points on the steps right after a typing step, 3.5\% of the steps, so about 0.35 points overall. Text slots hide whether typing is complete (73 of 104 slotted validation episodes type more than once), so they keep typing even with keep-norm. Content slots, with oracle spans (Appendix J.1), keep the secrets at control level (Table J5). With keep-norm they lose 28.1 points on the steps right after a typing step, about 1 point of overall step accuracy. Overruns (typing the whole phrase where the person typed a fragment) occur on 12–20\% of typing steps in every arm without slots, so leaving the closing bracket out of the loss does not cause them on FingerTip.

\textbf{The two τ runs.} Without keep-norm, typing again costs 20.1 points on the 117 steps right after a typing step, about 0.7 points overall. The rest is on other steps (−2.60), mostly a shift from clicks to scrolls. By gold type against none, clicks are −8.4 and scrolls +10.8. With keep-norm (same rows, seed and order, with only the 316 masked rows' loss rescaled) the overall difference is −0.11, re-typing is 61.5\% and other steps are +0.21. By gold type, clicks are −0.9, scrolls +18.7 and waits −6.6. The two runs agree on the action type on 86.6\% of steps, while none and its second seed agree on 87.2\%. A small change to training thus redistributes ordinary steps among clicks, scrolls and waits. We read the τ rule's −2.60 there as retraining spread at the large end, not as a cost of the rule.

\end{document}